\documentclass[
notitlepage,
floatfix,
aps,pra,
reprint,
twocolumn,
superscriptaddress
]{revtex4-2}
\usepackage[lmargin=.7in,rmargin=.7in,tmargin=.6in,bmargin=0.8in]{geometry}
\makeatletter
\def\input@path{{../../}}
\makeatother
\usepackage{tikz}
\usetikzlibrary{quantikz2}
\usepackage{graphicx} 
\usepackage{hyperref}
\usepackage{amsfonts}
\usepackage{float}
\usepackage{amsthm}
\usepackage{mathtools}
\usepackage{xcolor}
\usepackage[english]{babel}
\usepackage{csquotes}
\usepackage{comment}
\usepackage{dcolumn}
\usepackage{bm}
\usepackage{booktabs,tabularx,array}

\newtheorem{corollary}{Corollary}
\newtheorem{definition}{Definition}[section]
\usepackage{thmtools,thm-restate}

\newtheorem{lemma}{Lemma}

\newtheorem{prop}{Proposition}

\newcommand{\HS}{\mathrm{HS}}

\newcommand{\Tr}{{\rm Tr}}

\newcommand{\Var}{{\rm Var}}

\newcommand{\E}{\mathbb{E}}
\newcommand{\norm}[1]{\left\lVert #1\right\rVert}
\newcommand{\rv}{\bm r_{R|X_{1:k}}}
\newcommand{\w}{\mathbf{w}}
\newcommand{\eopt}{\epsilon^*_{\mathrm{ideal}}(W)}
\newcommand{\eprac}{\epsilon^*_{\mathrm{prac}}(W)}
\newcommand{\cy}{\bm c_Y}
\newcommand{\AQ}{A_Q}
\newcommand{\meanstate}{\bar\rho_R}
\newcommand{\rav}{\bar{\bm r}_R}
\newcommand{\state}{\rho_{R|X_{1:k}}}

\renewcommand{\geq}{\geqslant}
\renewcommand{\leq}{\leqslant}

\providecommand{\Tr}{\operatorname{Tr}}
\providecommand{\E}{\mathbb{E}}
\providecommand{\Var}{\operatorname{Var}}

\providecommand{\R}{\mathbb{R}}

\DeclareMathOperator*{\argmin}{arg\,min}

\usepackage[bottom]{footmisc}

\usepackage{graphicx}
\usepackage{mathtools,amssymb}
\usepackage{tikz}
\usetikzlibrary{arrows.meta,shadows}
\definecolor{chartnavy}{HTML}{112D55}
\definecolor{chartblue}{HTML}{549BFF}
\definecolor{chipblue}{HTML}{A3B5FB}
\definecolor{chipgreen}{HTML}{20CC8C}
\definecolor{chipgreenshade}{HTML}{1BB560}
\definecolor{chipyellow}{HTML}{FBE869}
\definecolor{sunyellow}{HTML}{FDD020}
\definecolor{cloudblue}{HTML}{A3D4F7}
\definecolor{panelwash}{HTML}{EDEEF6}
\definecolor{regressionwash}{HTML}{F5F5F5}
\definecolor{quantityorange}{HTML}{F44105}
\definecolor{quantitywash}{HTML}{F4EFEC}
\definecolor{quantitypink}{HTML}{F5D7D4}
\definecolor{quantitytitle}{HTML}{F33B28}
\definecolor{resultorange}{HTML}{F1A00B}
\definecolor{resultwash}{HTML}{F6F0E4}
\definecolor{noisepurple}{HTML}{7C3AB2}
\tikzset{
  panel/.style={draw=chipblue,fill=panelwash,line width=.8pt},
  labeltext/.style={anchor=north west,align=left},
  flow/.style={draw=black,line width=1pt,
    -{Triangle[length=3pt,width=3pt]}},
  quantity/.style={draw=quantityorange,fill=quantitypink,
    line width=.55pt,rounded corners=5pt},
  result/.style={draw=resultorange,fill=resultwash,
    line width=.9pt,rounded corners=9pt},
  pics/quantumchip/.style={code={
    \path[draw=black,fill=chipblue,line width=.8pt,
      rounded corners=7pt] (-46,-44) rectangle (46,44);
    \foreach \p in {-13,0,13}{
      \path[draw=black,fill=chipyellow,line width=.85pt,
        rounded corners=1.5pt]
        ({\p-3},-33) rectangle ({\p+3},-22)
        ({\p-3},22) rectangle ({\p+3},33)
        (-33,{\p-3}) rectangle (-22,{\p+3})
        (22,{\p-3}) rectangle (33,{\p+3});
    }
    \path[fill=chipgreen,rounded corners=4pt]
      (-24,-24) rectangle (24,24);
    \begin{scope}
      \clip[rounded corners=4pt] (-24,-24) rectangle (24,24);
      \fill[chipgreenshade] (-24,-24) rectangle (-14,24);
    \end{scope}
    \draw[black,line width=.9pt,rounded corners=4pt]
      (-24,-24) rectangle (24,24);
    \foreach \a in {0,60,120}{
      \draw[black,line width=.9pt,rotate=\a]
        (0,0) ellipse[x radius=8,y radius=17];
    }
    \path[draw=black,fill=chipyellow,line width=.8pt]
      (0,0) circle[radius=3.5];
  }},
  pics/trashcan/.style={code={
    \path[draw=black,fill=regressionwash,line width=.65pt,
      rounded corners=1pt] (-10,-8)--(-8,11)--(8,11)--(10,-8)--cycle;
    \draw[black,line width=.8pt,line cap=round]
      (-13,-10)--(13,-10) (-4,-10)--(-4,-14)--(4,-14)--(4,-10);
    \draw[black,line width=.55pt] (-4,-4)--(-3,7)
      (4,-4)--(3,7);
  }},
  pics/targetmark/.style={code={
    \fill[white] (0,0) circle[radius=20];
    \draw[chartblue,line width=1pt] (0,0) circle[radius=20];
    \draw[chartblue,line width=.8pt] (0,0) circle[radius=12];
    \fill[quantityorange] (0,0) circle[radius=5];
  }}
}

\definecolor{AppendixTOCPink}{HTML}{ED3BB4}

\newcommand{\StartAppendixEntries}{%
  \let\contentsline\SavedContentsLine
}

\makeatletter
\newcommand{\AppendixTableOfContents}{%
  \begingroup
    \normalfont\fontsize{11}{14}\selectfont
    \color{black}
    \parindent=0pt
    \parskip=0pt
    \parfillskip=0pt plus 1fil
    \c@tocdepth=2\relax

    \hypersetup{hidelinks,linktoc=section}

    \let\SavedContentsLine\contentsline
    \renewcommand{\contentsline}[4]{}%

    \let\toc@pre\@empty
    \let\toc@post\@empty
    \let\appendix\@empty
    \let\tocdepth@munge\@empty
    \let\tocdepth@restore\@empty
    \def\@pnumwidth{2em}%
    \def\@tocrmarg{3em}%
    \def\@dotsep{5}%
    \def\numberline##1{\hb@xt@\@tempdima{##1\hfil}}%

    \renewcommand{\l@section}[2]{%
      \par\addpenalty{-\@highpenalty}\addvspace{10pt}%
      \begingroup
        \bfseries
        \@tempdima=1.6em
        \leftskip=\@tempdima
        \rightskip=\@tocrmarg
        \parfillskip=-\rightskip
        \interlinepenalty=\@M
        \leavevmode\hskip-\leftskip
        \textcolor{AppendixTOCPink}{##1}\nobreak\hskip1em plus 1fill
        \nobreak\hb@xt@\@pnumwidth{\hfil##2}\par
      \endgroup
      \nobreak
    }%

    \renewcommand{\l@subsection}[2]{%
      \@dottedtocline{2}{1.6em}{2.5em}%
        {\textcolor{AppendixTOCPink}{##1}}{##2}%
    }%
    \let\l@subsubsection\@gobbletwo
    \let\l@paragraph\@gobbletwo
    \let\l@subparagraph\@gobbletwo

    {\fontsize{24}{29}\selectfont\bfseries Appendices\par}%
    \vspace{1.5cm}
    {\fontsize{16}{20}\selectfont\bfseries Table of Contents\par}%
    \nobreak\vspace{3pt}%
    \hrule height 0.6pt
    \nobreak
    \@starttoc{toc}%
    \par\nobreak\vspace{10pt}%
    \hrule height 0.6pt
    \clearpage
  \endgroup
}
\makeatother

\begin{document}
\pagestyle{myheadings}
\preprint{APS/123-QED}

\title{Learning capacity of noisy quantum temporal processors}

\author{Haochen Jay Li}
\email{haochen007@e.ntu.edu.sg}
\affiliation{Nanyang Quantum Hub, School of Physical and Mathematical Sciences, Nanyang Technological University, Singapore}
\affiliation{Centre for Quantum Technologies, Nanyang Technological University, Singapore}

\author{Weijie Xiong}
\affiliation{Institute of Physics, Ecole Polytechnique Fédérale de Lausanne (EPFL), Lausanne, Switzerland}
\affiliation{Centre for Quantum Science and Engineering, Ecole Polytechnique Fédérale de Lausanne (EPFL), Lausanne, Switzerland}

\author{Thiparat Chotibut}
\affiliation{School of Physical and Mathematical Sciences, Nanyang Technological University,  Singapore}

\author{Supanut Thanasilp}
\affiliation{Chula Intelligent and Complex Systems Lab, Department of Physics,
Faculty of Science, Chulalongkorn University, Bangkok, Thailand}

\author{Graeme D. Berk}
\affiliation{Nanyang Quantum Hub, School of Physical and Mathematical Sciences, Nanyang Technological University, Singapore}
\affiliation{Centre for Quantum Technologies, Nanyang Technological University, Singapore}

\author{Francesco Tacchino}
\affiliation{Dipartimento di Fisica ``A.\ Volta'', Universit\`a di Pavia, via Bassi 6, 27100 Pavia, Italy}

\author{Jayne Thompson}
\email{thompson.jayne2@gmail.com}
\affiliation{Nanyang Quantum Hub, School of Physical and Mathematical Sciences, Nanyang Technological University, Singapore}
\affiliation{Centre for Quantum Technologies, Nanyang Technological University,  Singapore}
\affiliation{College of Computing and Data Sciences, Nanyang Technological University,  Singapore}

\author{Mile Gu\,}
\email{mgu@quantumcomplexity.org}
\affiliation{Nanyang Quantum Hub, School of Physical and Mathematical Sciences, Nanyang Technological University, Singapore}
\affiliation{Centre for Quantum Technologies, Nanyang Technological University, Singapore}

\author{Yudai Suzuki\,}
\email{yudai.suzuki@epfl.ch}
\affiliation{Institute of Physics, Ecole Polytechnique Fédérale de Lausanne (EPFL), Lausanne, Switzerland}
\affiliation{Centre for Quantum Science and Engineering, Ecole Polytechnique Fédérale de Lausanne (EPFL), Lausanne, Switzerland}

\date{\today}

\begin{abstract}
Quantum temporal processors offer a promising platform for solving time-series tasks. 
However, efficiently assessing whether these systems can reliably learn a given task on actual hardware remains a challenge. In particular, hardware noise and finite-shot measurement can impair their computational accuracy. Moreover, existing evaluation approaches often involve computationally expensive procedures such as classical post-processing and model training.
In this work, we introduce two computationally efficient, training-free quantities that rigorously bound the learning capacity of noisy quantum temporal processors. 
The first, \textit{target-state alignment}, establishes conditions under which a processor can learn a specific target function, in the presence of circuit, measurement and sampling noise.
The second, \textit{quadratic Holevo quantity}, builds on the first to bound the total learning capacity of a processor.
Both quantities can be measured efficiently on quantum hardware via destructive SWAP tests, requiring small classical memory and post-processing computations. 
This framework, grounded in geometric and information-theoretic perspectives, provides an efficient approach to assess learning capacity of noisy quantum temporal processors, with potential applications in pre-screening processors to rule out unsuitable candidates before training.
\end{abstract}

\maketitle

\section{Introduction}
\begin{figure*}[htbp]
\centering
\begingroup
\definecolor{qsumblue}{HTML}{9CAFFF}
\definecolor{qsumwash}{HTML}{ffffff}
\definecolor{qsumframe}{HTML}{5b5b5b}
\definecolor{qsumprocessor}{HTML}{ffffff}
\definecolor{qsumprocessorborder}{HTML}{5479CC}
\definecolor{qsumgray}{HTML}{F5F5F5}
\definecolor{qsumnavy}{HTML}{103A60}
\definecolor{qsumchart}{HTML}{369AF5}
\definecolor{qsumgreen}{HTML}{00C985}
\definecolor{qsumyellow}{HTML}{FFD21A}
\definecolor{qsumcloud}{HTML}{91D7F8}
\definecolor{qsumpurple}{HTML}{8656AA}
\definecolor{qsumorange}{HTML}{F6A000}
\definecolor{qsumresult}{HTML}{ffffff}
\definecolor{qsumresultborder}{HTML}{5b5b5b}
\definecolor{qsumred}{HTML}{D7624A}
\definecolor{qsumredtext}{HTML}{9F3829}
\definecolor{qsumpink}{HTML}{FFE4D9}
\definecolor{qsumquantity}{HTML}{ffffff}
\def\qsumfont{\fontsize{12}{14}\selectfont}
\resizebox{\linewidth}{!}{%
\begin{tikzpicture}[
  x=.5pt,y=-.5pt,font=\qsumfont,
  every node/.style={inner sep=0pt},line join=round,
  qsum panel/.style={
    draw=qsumframe,fill=qsumwash,line width=1.5pt,
    rounded corners=18pt,
    drop shadow={shadow xshift=.5pt,shadow yshift=-1pt,opacity=.18}
  },
  qsum flow/.style={
    draw=black,line width=1.6pt,
    -{Triangle[length=5pt,width=5.5pt]}
  },
  qsum data/.style={
    draw=black,fill=qsumblue,line width=.35pt
  },
  qsum noise/.style={
    draw=qsumpurple,fill=qsumpurple,fill opacity=.08,
    line width=.8pt,rounded corners=5pt
  },
  qsum noise label/.style={
    text=qsumpurple,font=\qsumfont\bfseries,align=center
  },
  qsum result/.style={
    draw=qsumresultborder,fill=qsumresult,line width=1.5pt,
    rounded corners=9pt,
    drop shadow={shadow xshift=.5pt,shadow yshift=-1pt,opacity=.18}
  },
  qsum quantity/.style={
    draw=qsumred,fill=qsumpink,line width=1.8pt,
    rounded corners=6pt,align=center,
    minimum width=240pt,minimum height=43pt,
    text width=228pt,inner xsep=6pt,inner ysep=5pt
  },
  pics/qsum inputarrow/.style={code={
    \path[qsum data]
      (-78.5,-72)--(-69.5,-72)--(-69.5,-49)
      .. controls (-69.5,-43.5) and (-63.5,-40.5) .. (-58,-40.5)
      --(-58,-46.5)--(-44,-36)--(-58,-25.5)--(-58,-31.5)
      --(-61,-31.5)
      .. controls (-73,-31.5) and (-78.5,-38) .. (-78.5,-50)--cycle;
  }},
  pics/qsum discardarrow/.style={code={
    \path[qsum data]
      (44,-40.5)--(59,-40.5)
      .. controls (66.5,-40.5) and (70.5,-46.5) .. (70.5,-54)
      --(70.5,-62)--(64.5,-62)--(75,-76)--(85.5,-62)--(79.5,-62)
      --(79.5,-52)
      .. controls (79.5,-38.5) and (72.5,-31.5) .. (59,-31.5)
      --(44,-31.5)--cycle;
  }},
  pics/qsum quantumchip/.style={code={
    \path[draw=black,fill=qsumblue,line width=.85pt,
      rounded corners=9pt] (-44,-44) rectangle (44,44);
    \foreach \p in {-14,0,14}{
      \path[draw=black,fill=qsumyellow,line width=.8pt,
        rounded corners=1.7pt] (\p-3,-34) rectangle (\p+3,34);
      \path[draw=black,fill=qsumyellow,line width=.8pt,
        rounded corners=1.7pt] (-34,\p-3) rectangle (34,\p+3);
    }
    \path[draw=black,fill=qsumgreen,line width=1pt,
      rounded corners=5pt] (-25,-25) rectangle (25,25);
    \foreach \a in {0,60,120}{
      \draw[black,line width=.95pt,rotate=\a]
        (0,0) ellipse[x radius=8,y radius=18];
    }
    \fill[black] (0,0) circle[radius=3];
  }},
  pics/qsum trashcan/.style={code={
    \path[draw=black,fill=qsumgray,line width=1pt,
      rounded corners=1.5pt] (-9,-8) rectangle (9,12);
    \draw[black,line width=1.1pt,line cap=round]
      (-12,-11)--(12,-11)
      (-4,-11)--(-4,-15)--(4,-15)--(4,-11)
      (-3,-3)--(-3,6) (3,-3)--(3,6);
  }}
]
\path[use as bounding box] (0,0) rectangle (1614,694);
\node[font=\qsumfont\bfseries] at (450,20) {Problem Setting};
\node[font=\qsumfont\bfseries] at (1340,20) {Our Results};

\path[qsum panel] (10,62) rectangle (700,260);
\node[anchor=west,font=\qsumfont\bfseries]
  at (32,87) {Time-series data};
\node[anchor=west] at (170,124)
  {Inputs: $X_{1:k}\coloneqq(X_1,X_2,\ldots,X_k)$};
\node[anchor=west] at (170,158)
  {Target: $Y\coloneqq f(X_{k-\tau+1},\ldots,X_k)$};
\node at (143,220) {Finance};
\draw[qsumnavy,line width=1.5pt,line cap=round,rounded corners=1.5pt]
  (220,193)--(220,239)--(267,239);
\draw[qsumchart,line width=1.55pt,line cap=round]
  (227,229)--(235,218)--(243,223)--(252,208)--(260,214)--(267,201);
\node at (433,220) {Weather / climate};
\begin{scope}[shift={(579,210)}]
  \foreach \a in {0,45,...,315}{
    \draw[qsumyellow,line width=.85pt,line cap=round]
      (\a:17)--(\a:22);
  }
  \fill[qsumyellow] (0,0) circle[radius=14];
  \path[fill=qsumcloud]
    (-21,29)--(11,29)
    .. controls (24,29) and (23,10) .. (12,10)
    .. controls (10,-5) and (-11,-6) .. (-14,11)
    .. controls (-28,11) and (-30,29) .. (-21,29)--cycle;
\end{scope}
\draw[qsum flow] (340,267)--(340,343);
\node[anchor=east] at (319,306) {Encoding};

\path[qsum panel,draw=qsumprocessorborder,fill=qsumprocessor,line width=2.2pt]
  (10,350)--(530,350)
  [rounded corners=0pt] --(530,446)--(900,446)
  [rounded corners=18pt] --(900,678)--(10,678)--cycle;
\node[anchor=west,text=qsumnavy,font=\qsumfont\bfseries]
  at (34,380) {Quantum Temporal Processor};
\path[qsum noise] (142,490) rectangle (486,614);
\node[qsum noise label] at (312,588) {Circuit\\noise};
\node[align=center] at (66,550) {Quantum\\state};
\draw[line width=1.1pt] (126,550)--(151,550);
\draw[line width=1.1pt] (239,550)--(284,550);
\draw[line width=1.1pt] (340,550)--(386,550);
\node at (312,550) {$\cdots$};

\node at (143,455) {Input $X_1$};
\node at (378,455) {Input $X_k$};
\pic at (195,550) {qsum inputarrow};
\pic at (195,550) {qsum discardarrow};
\pic at (430,550) {qsum inputarrow};
\pic at (430,550) {qsum discardarrow};
\pic at (270,454) {qsum trashcan};
\pic at (505,454) {qsum trashcan};
\pic at (195,550) {qsum quantumchip};
\pic at (430,550) {qsum quantumchip};
\node[align=center] (readoutstate) at (706,550)
  {Readout state\\$\rho_{R\mid X_{1:k}}$};
\coordinate (readoutarrowend) at ([xshift=-9pt]readoutstate.west);
\path[qsum data]
  (480,545.5)--([xshift=-7pt,yshift=2.25pt]readoutarrowend)
  --([xshift=-7pt,yshift=5.25pt]readoutarrowend)--(readoutarrowend)
  --([xshift=-7pt,yshift=-5.25pt]readoutarrowend)
  --([xshift=-7pt,yshift=-2.25pt]readoutarrowend)--(480,554.5)--cycle;
\draw[qsum flow] (151,650)--(490,650);
\node[anchor=west] at (505,650) {Time};

\coordinate (measurementstart) at ([yshift=5pt]readoutstate.north);
\path[qsum data]
  ([xshift=-2.25pt]measurementstart)--(701.5,451)--(695.5,451)
  --(706,437)--(716.5,451)--(710.5,451)
  --([xshift=2.25pt]measurementstart)--cycle;
\node[align=center] at (806,483)
  {Measurement\\\textcolor{qsumpurple}{\textbf{(with noise)}}};

\path[draw=qsumframe,fill=qsumwash,line width=1.5pt,rounded corners=12pt,
  drop shadow={shadow xshift=.5pt,shadow yshift=-1pt,opacity=.18}]
  (540,270) rectangle (900,430);
\node[anchor=west,font=\qsumfont\bfseries]
  at (559,295) {Linear regression};
\begin{scope}[shift={(595,348)}]
  \path[qsum noise] (-36,-29) rectangle (36,29);
  \path[draw=qsumnavy,fill=qsumwash,line width=.8pt,rounded corners=4pt]
    (-29,-22) rectangle (29,21);
  \draw[qsumnavy,line width=.9pt,line cap=round]
    (-20,12).. controls (-20,-14) and (20,-14) .. (20,12);
  \draw[qsumnavy!65,line width=.6pt,line cap=round]
    (-16,-3)--(-13,1) (0,-9)--(0,-5) (15,-3)--(12,1);
  \draw[qsumnavy,line width=1pt,-{Triangle[length=3pt,width=2.5pt]}]
    (0,13)--(14,-14);
  \fill[qsumnavy] (0,13) circle[radius=2.2];
\end{scope}
\begin{scope}[shift={(710,348)}]
  \draw[qsumnavy,line width=.85pt,line cap=round]
    (-27,-21)--(-27,20)--(26,20);
  \draw[qsumchart,line width=1.5pt,line cap=round]
    (-22,14)--(21,-17);
  \foreach \x/\y in {-20/9,-12/12,-4/-5,5/0,13/-14,20/-10}{
    \fill[qsumgreen!75!black] (\x,\y) circle[radius=2.2];
  }
\end{scope}
\path[draw=qsumnavy,fill=qsumgreen!18!white,line width=1pt]
  (845,348) circle[radius=20];
\draw[qsumnavy!30,line width=.5pt] (845,348) circle[radius=16.5];
\node[text=qsumnavy] at (845,348) {$\widehat{Y}$};
\draw[qsum flow,line width=1pt] (640,348)--(674,348);
\draw[qsum flow,line width=1pt] (749,348)--(815,348);
\node at (595,401) {Features};
\node at (710,401) {Fit};
\node at (845,401) {Estimate};

\path[qsum result] (1080,62) rectangle (1600,168);
\node[align=center,text width=240pt] at (1340,115)
  {\textbf{Specific target $\boldsymbol{Y}$}\\[4pt]
   (Theorems \ref{thm:necessary}, \ref{thm:sufficient})};
\path[draw=qsumred,fill=qsumquantity,line width=2.2pt,rounded corners=18pt,
  drop shadow={shadow xshift=.5pt,shadow yshift=-1pt,opacity=.18}]
  (1080,219) rectangle (1600,489);
\node[text=qsumredtext,font=\qsumfont\bfseries]
  at (1340,246) {Proposed quantities};
\node[qsum quantity] (alignment) at (1340,314)
  {\mbox{\textbf{Target-state alignment} $\boldsymbol{A_Q(Y:R)}$}\\[3pt]
   (Definition \ref{def: target-state-alignment})};
\node[qsum quantity] (holevo) at (1340,424)
  {\mbox{\textbf{Quadratic Holevo quantity} $\boldsymbol{\chi_Q(Z:R)}$}\\[3pt]
   (Definition \ref{def:quadra_holevo})};

\draw[qsum flow] (1073,350)--(907,350);
\node[align=center,anchor=south,font=\qsumfont\bfseries]
  at (990,333) {Bounds\\performance};
\draw[qsum flow] (1555,265)--(1555,177);
\node[anchor=east] at (1533,193.5) {
};
\path[qsum result] (1080,572) rectangle (1600,678);
\node[align=center,text width=240pt] at (1340,625)
  {\textbf{Family of targets $\boldsymbol{\Phi=\{\phi_{\alpha}(Z)\}}_{\alpha}$}\\[4pt]
   (Theorem \ref{thm:qh_bounded_norm_capacity})};
\draw[qsum flow] (1555,475)--(1555,563);
\node[anchor=east] at (1533,530.5) {
};
\end{tikzpicture}%
}
\endgroup
\caption{\textbf{Summary of our results.}
\textbf{(Left) Problem setting.}
Time-series tasks aim to estimate a target $Y=f(M)$ from a recent input window $M\coloneqq(X_{k-\tau+1},\ldots,X_k)$ of the full time series $X_{1:k}\coloneqq(X_1,\ldots,X_k)$.
A quantum temporal processor sequentially encodes the inputs through potentially noisy quantum operations. After processing the full input history, the readout subsystem $R$, described by the conditional state $\rho_{R\mid X_{1:k}}$, is measured with finite shots to estimate a fixed set of observable expectation values. 
These expectation values form the feature vector for a linear regression model, which produces the target estimate $\widehat{Y}$.
\textbf{(Right) Our results.}
We introduce two efficiently estimable quantities that characterize learning performance. The first, the target-state alignment $A_Q(Y:R)$ yields a necessary and a sufficient condition for accurate and robust estimation (Theorems~\ref{thm:necessary} and~\ref{thm:sufficient}).
The second, the quadratic Holevo quantity $\chi_Q(Z:R)$ characterizes the total learning capacity by bounding the number of estimable orthogonal functions in a set $\Phi=\{\phi_{\alpha}(Z)\}_{\alpha}$. Here $Z$ denotes a recent input window $M=(X_{k-\tau+1},\dots, X_k)$ with $\tau \in \{1,\ldots,k \}$.}
\label{fig:summary}
\end{figure*}
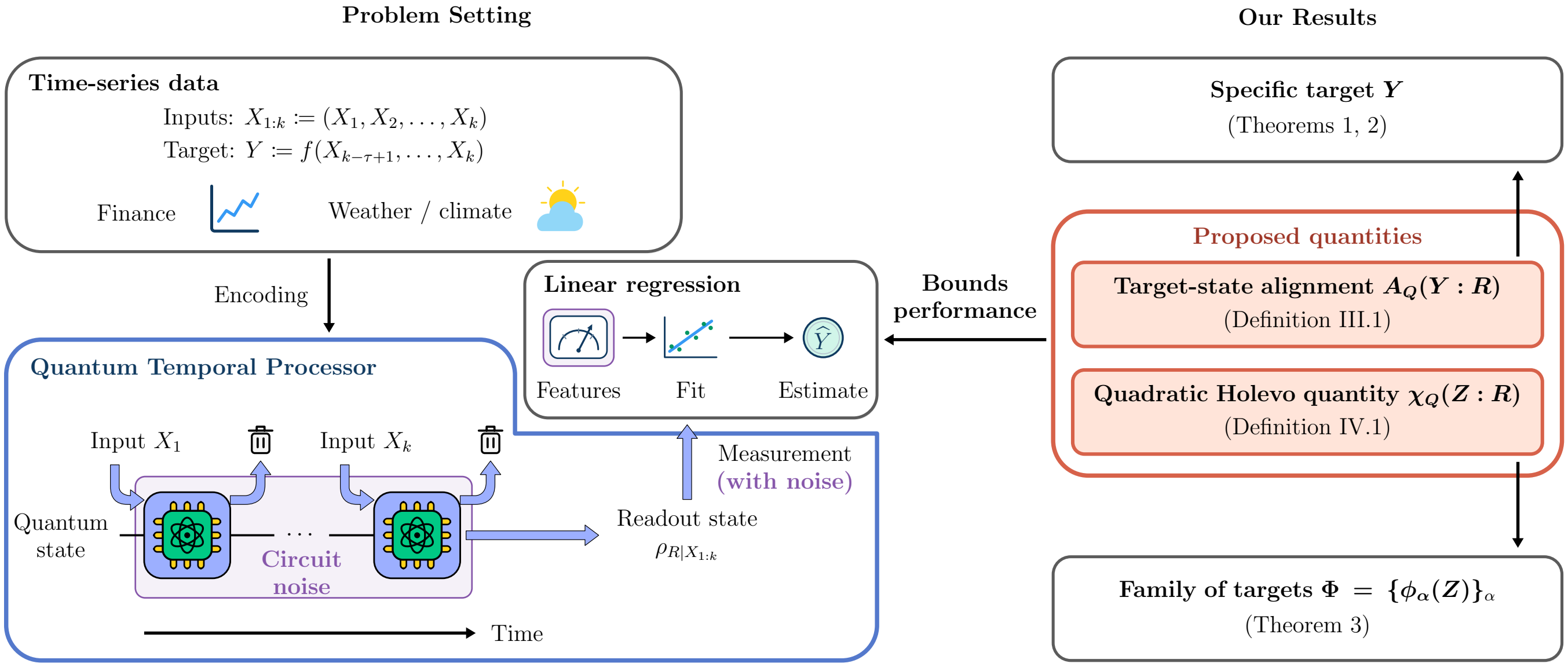

Time-series tasks are essential and ubiquitous across a wide range of applications, including weather forecasting~\cite{price2025probabilistic, bodnar2025foundation} and real-time planning in autonomous driving~\cite{chen2024end}. 
To successfully perform these tasks, it is necessary to identify relevant patterns and extract useful information from time-series data.

Quantum temporal processors have attracted increasing interest as potential computational platforms for such time-series processing~\cite{fujii2017harnessing, ahmed2024prediction}. 
In this model, classical or quantum inputs are sequentially fed into a quantum temporal processor at each time step, embedding input information into a quantum readout state. 
The relevant information is then extracted through expectation-value measurements on this final quantum readout state. 
Recent studies have highlighted the potential of quantum temporal processors to capture complex temporal patterns~\cite{fujii2017harnessing} and have provided heuristic evidence of dimensionality advantages over classical counterparts~\cite{ahmed2024prediction}.

However, assessing the practical utility of quantum temporal processors remains a challenge. 
Specifically, determining whether the extracted information is useful for a given time-series task without actually performing the task is important but nontrivial~\cite{xiong2025role, scala2026towards}.
This raises a fundamental question: how can we efficiently evaluate the ability of quantum temporal processors to estimate target functions accurately and robustly? We refer to this ability as the learning capacity of quantum temporal processors.
Here, accurate estimation refers to achieving a sufficiently small error under a given error metric, whereas robust estimation refers to maintaining estimation performance in the presence of noise, including quantum circuit noise and finite-shot measurement effects.
A clear understanding of learning capacity can facilitate the practical application of quantum temporal processors to time-series tasks.

In this work, we address this challenge by introducing two quantities, target-state alignment $A_Q$ and the quadratic Holevo quantity $\chi_Q$~\cite{coles2011nonnegativediscordstrengthenssubadditivity}, that are efficiently computable and theoretically bound the noisy quantum temporal processor's learning capacity with a linear regression readout.
Specifically, we prove that $A_Q$ provides conditions for accurate and robust estimation of a given target function on classical time-series inputs. 
We further introduce $\chi_Q$ to quantify the overall learning capacity of quantum temporal processors across a family of targets and establish a basis-independent bound on how many distinct targets a processor can simultaneously estimate accurately.

Importantly, both $A_Q$ and $\chi_Q$ can be estimated directly on quantum hardware using destructive SWAP tests \cite{cincio2018learning}. 
In contrast to existing methods, such as  memory capacity (MC)~\cite{ballarin2025memory, gonon2020memory}, information processing capacity (IPC)~\cite{dambre2012information}, resolvable expressive capacity (REC)~\cite{hu2023tackling} and the von Neumann Holevo quantity~\cite{holevo1973bounds}, our framework requires neither costly classical post-processing nor model training.
Consequently, both quantities serve as efficient, training-free pre-screening diagnostics for candidate quantum temporal processors.
An overview of this work is provided in Fig.~\ref{fig:summary}.

The remainder of this paper is structured as follows. Section~\ref{sec:preliminary} describes the setting of the time-series task, quantum temporal processors and linear regression readouts.
We also introduce learning capacity and total learning capacity of a quantum temporal processor.
In Sections~\ref{sec:target_state_alignment} and~\ref{sec:quadratic_holevo_quantity}, we elaborate on the target-state alignment $A_Q$ and the quadratic Holevo quantity $\chi_Q$, respectively.
Concretely, Section~\ref{sec:target_state_alignment} derives a necessary bound and a sufficient learning bound for individual target functions through $A_Q$ , whereas we prove the orthogonal basis decomposition of $\chi_Q$ to characterize total multi-target capacity in Section~\ref{sec:quadratic_holevo_quantity}. 
Subsequently, Section \ref{sec:computational_complexity} analyzes the computational costs of estimating these quantities through destructive SWAP tests in comparison to existing metrics. 
We conclude by discussing the implications of our findings and outlining directions for future research in Section~\ref{sec:discussion}. 

\section{Framework}\label{sec:preliminary}
\begin{figure*}[htp]
    \centering
    \includegraphics[width=\linewidth]{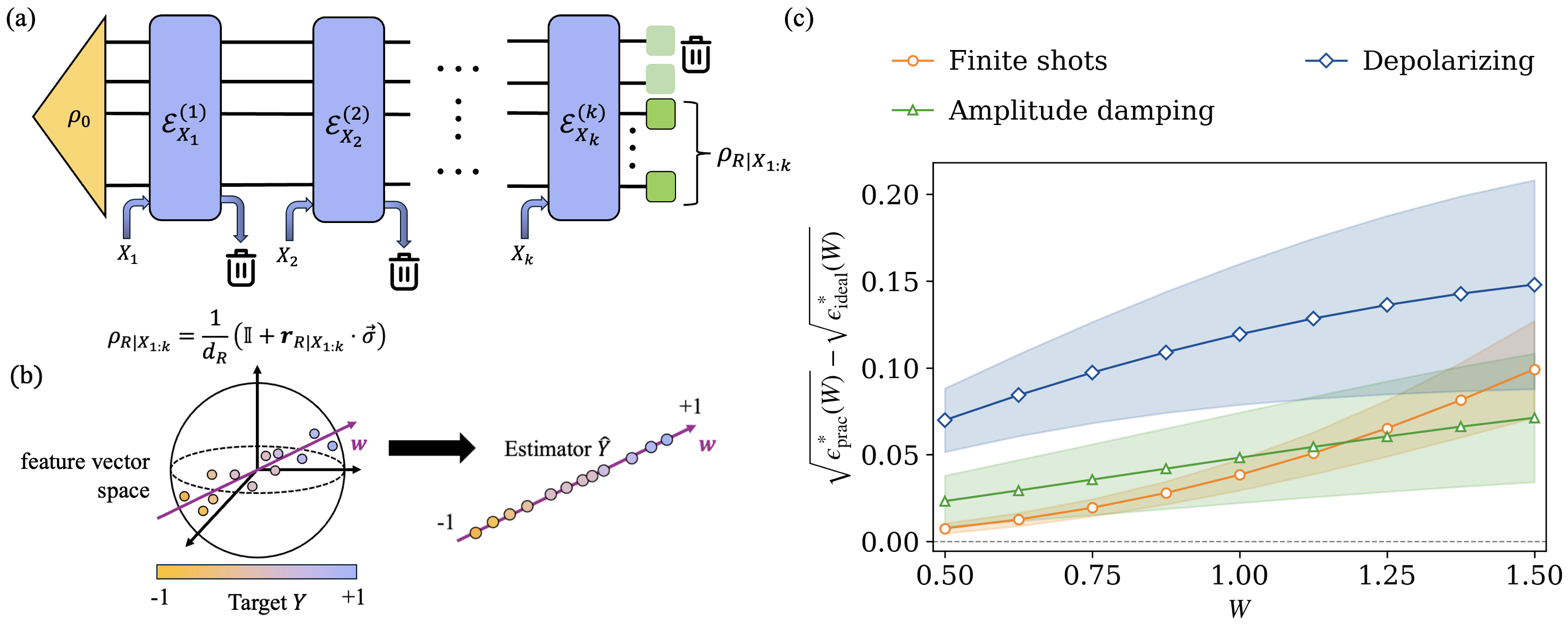}
    \caption{\textbf{Noisy quantum temporal processor with linear regression readout.}
    (a) A quantum temporal processor sequentially encodes classical time-series inputs through input-dependent CPTP maps. The readout subsystem $R$ retains information about the input history, while information may leak into the environment.
    (b)  The readout state $\rho_{R|x_{1:k}}$ is measured using a set of traceless Hermitian observables to construct the feature vector $\mathbf{r}_{R|x_{1:k}}$.  These features are used in a linear regression readout to estimate the target $Y$.
    (c) The difference between the empirical practical and ideal population errors, \(\sqrt{\epsilon^{*}_{\mathrm{prac}}(W)}-\sqrt{\epsilon^{*}_{\mathrm{ideal}}(W)}\) (see Eq.~\ref{eq:upperbound_prac_err}), is shown as a function of the regression-norm bound $W$ for a five-qubit Heisenberg model with a tomographically complete Pauli readout on three qubits. Orange circles, green triangles, and blue diamonds denote finite-shot readout (16 shots per observable), local amplitude damping, and depolarizing noise, respectively.
    We observe that the gap increases with the regression-norm bound in the benchmark we evaluated  (see main text). }
    \label{fig:QTP}
\end{figure*}

In what follows, we define the setting of the learning task and the quantum temporal processors used throughout this manuscript. We also provide details on the readout mechanism for estimating the target.

\subsubsection{Time-series task}\label{sec:time-series_task}

Let $X_{1:k} \coloneq (X_1, \dots, X_k) \in \mathbb{R}^k$ denote a sequence of real-valued inputs drawn from an arbitrary joint distribution.
The task is to estimate a real-valued target $Y_k$ at step $k$ determined by these inputs. 
When $Y_k$ is binary-valued, the task is referred to as a classification problem, whereas a continuous-valued $Y_k$ corresponds to a regression problem.
In general, the input $X_k$ need not be scalar-valued, and the target may also be a sequence of values, $Y_1,\ldots,Y_k$. However, since we focus on estimating the target at step $k$ in this manuscript, we omit the subscript $k$ for the target hereafter, i.e., $Y$.

Generally for time-series tasks, a processor does not receive the complete sequence $X_{1:k}$ all at once; instead, the temporal processor receives only the current input \(X_t\) at step $t$ and updates its internal state \(S_t\) through the mapping
\begin{equation}
    S_t=\Psi^{(t)}_{X_t}(S_{t-1}),
    \qquad t=1,\ldots,k,
\end{equation}
where \(\Psi^{(t)}_{X_t}\) denotes an input-dependent map at step $t$. 
Namely, information previously fed into the system is stored solely in its internal state $S_t$.
After the last input of the sequence, the final state \(S_k\) is used to estimate the target variable \(Y\).

In this work, we will consider targets that depend only on the most recent $\tau \in \{1,2,\cdots,k\}$ inputs. 
Finite-input windows are common in real-world applications, such as weather forecasting and financial fluctuations. These recent inputs are further theoretically justified by the result that any time-invariant continuous target function with \textit{fading memory}, i.e., the influence of increasingly distant past inputs on the function vanishes, can be approximated using a finite input window \cite{1085649, gonon2025reservoir}.

We thus define the most recent input window $M$ and target $Y$ as:
\begin{align}
    M &\coloneq (X_{k-\tau+1}, ..., X_k) \\
    Y &\coloneq f(M), \label{eq:target}
\end{align}
where $f$ is a real-valued target function of the recent input window $M$.
In other words, the task considered here assumes that the target can always be expressed as a function $f(M)$ of $M$.

Furthermore, we require the target to have finite, non-zero variance to exclude trivial cases. 
Unless otherwise stated, the target is taken to be standardised, i.e., 
\begin{equation}\label{eq:standardised_target}
    \mathbb{E}_M[Y] = 0, \quad \Var_M[Y]=1,
\end{equation}
where the expectation is taken over an arbitrary distribution of $M$. For simplicity, we omit the subscript whenever it is clear from the context.

\subsubsection{Quantum temporal processor and linear regression}\label{sec:quantum_temporal_processor}
Next, we formalize quantum temporal processors used in the manuscript. 
A quantum temporal processor is a model that updates its internal quantum state in response to input at every time step.
Given an initial state $\rho_0$, the update dynamics of the quantum temporal processor are described by
\begin{equation} \label{eq:qtp_update}
    \rho_t = \mathcal{E}_{X_t}^{(t)}(\rho_{t-1}), \quad t \in \{1, ..., k\}, 
\end{equation}
where each $\mathcal{E}_{X_t}^{(t)}$ is a completely positive, trace-preserving (CPTP) map.  
In our setting, a subsystem $R$ of the internal system $S$ is measured to estimate the target, after the last input has been processed.

The $n_R$-qubit state in the subsystem $R$ after injecting the entire input sequence $X_{1:k}$ is
given by
\begin{equation}
    \rho_{R|X_{1:k}} = \Tr_{S\setminus R}\left[(\mathcal{E}_{X_k}^{(k)} \circ \cdots \circ \mathcal{E}_{X_1}^{(1)})(\rho_0)\right], \label{eq: readout_state}
\end{equation}
where $\Tr_{S\setminus R}[\cdot]$ is the partial trace over the subsystem complementary to the readout subsystem $R$, as shown in Fig. \ref{fig:QTP}(a). 
As described in the next subsection \ref{sec:linear_readout}, information is extracted from the quantum temporal processors by measuring the expectation values of certain observables with respect to the state $\rho_{R|X_{1:k}}$.

We remark that the quantum temporal processors should exhibit dynamics that are independent of the initial state or inputs from distant past. 
More concretely, given two different initial states or inputs of distant past, the system should converge to the same state after a sufficient number of update steps. 
This requirement ensures the reproducibility of the dynamics and motivates the assumption that the target depends only on a recent input window.
Mathematically, this property is guaranteed by the CPTP maps in Eq.~\eqref{eq:qtp_update}, which depend continuously on inputs from a compact domain and are uniformly strictly contractive with respect to the state \cite{martinez2023quantum}. 
Such contractive dynamics guarantee the Echo State Property (ESP) and the Fading Memory Property (FMP)~\cite{martinez2023quantum}.
Importantly, the FMP has been utilized to show the universality of temporal sequence mapping~\cite{chen2020temporal, chen2019learning}.

Once the time-series inputs are encoded into the readout state, target information is typically extracted by measuring the expectation values of selected observables on the readout state. 
Specifically, after the input-driven dynamics, the final readout state $\rho_{R\vert{}X_{1:k}}$ in Eq.~\eqref{eq: readout_state} is measured to estimate the target function.
Then, classical linear regression is applied to the expectation values of a predetermined set of observables to produce the estimated output.

Let $\mathcal{F}=\{O_i\}_{i=1}^{N_{\mathrm{obs}}}$ be a
fixed family of Hermitian observables. 
In the ideal scenario, where the circuit is noiseless and an infinite number of measurement shots are available, the exact expectation values can be obtained. 
We call the vector comprising these exact expectation values as the ideal feature vector, defined as follows:
\begin{align}
    r_{R|X_{1:k}}^{(i)}
    &=
    \Tr[O_i\rho_{R|X_{1:k}}],
    \nonumber\\
    \mathbf r_{R|X_{1:k}}
    &=
    \bigl(
        r_{R|X_{1:k}}^{(1)},\ldots,
        r_{R|X_{1:k}}^{(N_{\mathrm{obs}})}
    \bigr)^T.
    \label{eq: feature_vec}
\end{align}
Given this feature vector, a linear regression readout estimates the target as 
\begin{equation}
\label{eq:ideal_readout}
    \hat Y_{\mathrm{ideal}}
    \coloneq
    w_0+\mathbf w^T\mathbf r_{R|X_{1:k}},
\end{equation}
where $w_0\in\mathbb{R}$ is the intercept and
$\mathbf w\in\mathbb{R}^{N_{\mathrm{obs}}}$ is the
regression vector. 
Indeed, by defining the observable as  $O_{w_0,\w}=\sum_{i=0}^{N_{\mathrm{obs}}} w_{i} O_i$ with $O_{0}=\mathbb{I}$, the output in Eq.~\eqref{eq:ideal_readout} can be expressed as $$\hat Y_{\mathrm{ideal}} =\Tr[O_{w_0, \w}\rho_{R|X_{1:k}}],$$ indicating that $O_{w_0, \w}$ is a tunable observable to estimate a target $Y$.
Thus, the regression procedure amounts to finding the optimal observable in the restricted ideal feature space, as shown in Fig. \ref{fig:QTP}(b).
Such classical linear regression readouts are standard in near-term, hardware-friendly architectures such as quantum reservoir computing (QRC)~\cite{fujii2017harnessing}, as they require only  classical optimization. 

\subsubsection{Learning Capacity and linear regression norm}
\label{sec:linear_readout}

We now introduce the learning capacity of quantum temporal processors. 
In essence, this capacity characterizes the ability of a processor with a linear regression readout to estimate target functions accurately and robustly. Here, accuracy refers to achieving a small mean-squared error, as defined below, while robustness refers to the extent to which circuit noise and finite-shot sampling noise affect the estimation error, rather than the expectation values of individual observables.


In Eq.~\eqref{eq:ideal_readout}, information is ideally extracted from noiseless quantum temporal processors with infinite-shot observable measurement. However, in practice, quantum temporal processors are subject to noise arising from imperfect state preparation, evolution, measurement and finite-shot sampling noise. 
As a result, the expectation values of the same observables may differ from those obtained in the ideal setting.
We denote the resulting noise-induced feature perturbation by $\boldsymbol{\zeta}$; see Appendix~\ref{app:noise_on_features} for details. 
The feature vector and the corresponding linear regression readout in practice are then given by
\begin{align}
\hat{\mathbf r}_{R|X_{1:k}}
    &\coloneq
    \mathbf r_{R|X_{1:k}} + \boldsymbol{\zeta} \label{eq:noisy_features},\\
    \hat Y_{\mathrm{prac}}
    &\coloneq
    w_0+\mathbf w^T\hat{\mathbf r}_{R|X_{1:k}}.
    \label{eq:noisy_readout}
\end{align}

To quantify the error of the model, our theoretical
analysis concerns the population mean-squared error \cite{dambre2012information, fujii2017harnessing} defined as
\begin{equation}
\label{eq:ideal_error}
    \epsilon_{\mathrm{ideal}}(w_0,\mathbf w)
    \coloneq
    \mathbb{E}_{X_{1:k}}
    \left[
        \left(
            Y-\hat{Y}_{\mathrm{ideal}}
        \right)^2
    \right].
\end{equation}
Similarly, the population mean-squared error for the estimator in Eq.~\eqref{eq:noisy_readout} is defined as 
\begin{equation}
    \epsilon_{\mathrm{prac}}(w_0,\mathbf w)
    \coloneq
    \mathbb{E}_{X_{1:k},\boldsymbol{\zeta}}
    \left[(Y-\hat Y_{\mathrm{prac}})^2\right].
    \label{eq:practical_error}
\end{equation}

We note that the norm of the linear regression vector $\w$ plays an important role in characterizing the error measured by the metric in Eq.~\eqref{eq:practical_error}.
In particular, the regression norm $\|\w\|_2$ can serve as a multiplicative factor that controls the upper bound on the discrepancy between the practical and ideal estimators.
The absolute difference between the two estimators satisfies
\begin{equation}
|\hat Y_{\mathrm{prac}}-\hat Y_{\mathrm{ideal}}|
=|\mathbf w^{ T}\boldsymbol\zeta|
\le \|\mathbf w\|_2\|\boldsymbol\zeta\|_2 \le W \|\boldsymbol\zeta\|_2 \label{eq:discrepancy_W},
\end{equation}
where $W$ is an upper bound on the regression norm, i.e., $\|\w\|_2\le W$. 
Thus, for a given perturbation magnitude $\|\boldsymbol\zeta\|_2$, a smaller value of $W$ yields a tighter upper bound on the gap between the two estimators. 

This further suggests that the practical population error depends not only on the magnitude of the feature perturbations, but also on the regression norm. 
We hence seek to determine whether a given quantum temporal processor can admit a favourable regime where the estimation error remains small under a bounded regression norm.  To quantify this trade-off explicitly, we define the minimum achievable ideal population error for a given upper bound $W$ on the regression norm:
\begin{equation}
\label{eq:bounded_norm_error}
    \epsilon_{\mathrm{ideal}}^*(W)
    \coloneq
    \min_{\substack{
        w_0\in\mathbb{R},\;\mathbf{w}\in\mathbb{R}^{N_{\mathrm{obs}}}\\
        \|\mathbf{w}\|_2\le W
    }}
    \epsilon_{\mathrm{ideal}}(w_0,\mathbf{w}).
\end{equation}
Then, the minimum achievable practical population error under the same norm bound is expressed as
\begin{equation}
    \epsilon_{\mathrm{prac}}^*(W) \coloneq \min_{\substack{
        w_0\in\mathbb{R},\;\mathbf{w}\in\mathbb{R}^{N_{\mathrm{obs}}}\\
        \|\mathbf{w}\|_2\le W
    }}
    \epsilon_{\mathrm{prac}}(w_0, \mathbf{w}), \label{eq:prac_error}
\end{equation}
and we have
\begin{align}
\left|\sqrt{\epsilon_{\mathrm{prac}}^*(W)} - \sqrt{\epsilon_{\mathrm{ideal}}^*(W)}\right| \le W\sqrt{\mathbb{E}[\|\boldsymbol{\zeta}\|_2^2]}. \label{eq:upperbound_prac_err}
\end{align}
The derivation of this upper bound is provided in Appendix~\ref{app:noise}. 
This bound explicitly shows how the bound $W$ on the regression norm affects the upper bound on the difference between practical population error and the ideal population error. Consequently, a smaller value of $W$ ensures the processor's practical performance remains robustly close to its theoretical ideal by bounding the noise-induced increase in target-estimation error. Operationally, experimentalists can leverage the knowledge about processor design to bound the value of $\E[\|\bm \zeta\|_2^2]$ and thus pick a suitable value of $W$.  We thus refer to the processor's ability to achieve a small bounded-norm population error in Eq.~\eqref{eq:bounded_norm_error} as its learning capacity.

Let us remark that Eq.~\eqref{eq:upperbound_prac_err} does not preclude the possibility that the practical error is smaller than the ideal error.
Indeed, previous studies have shown that certain types of noise can improve estimation accuracy in some settings~\cite{sannia2024dissipation, suzuki2022natural, kubota2023temporal, domingo2023taking}.
Nevertheless, a larger regression norm in many settings can adversely affect practical estimation performance.
One example is unbiased finite-shot sampling noise in the estimation of observable expectation values \cite{hu2023tackling, palacios2024role}. In this situation, a large regression norm can amplify such statistical fluctuations, potentially requiring an impractically large number of measurement shots to achieve a desired estimation accuracy.

To investigate this effect, we perform numerical simulations using a five-qubit Heisenberg model described by the Hamiltonian
\begin{align}
H &= J\sum_{j=0}^{3} \left(\sigma_j^{(x)}\sigma_{j+1}^{(x)} + \sigma_j^{(y)}\sigma_{j+1}^{(y)} + \sigma_j^{(z)}\sigma_{j+1}^{(z)}\right) \nonumber \\
&\qquad + B_x \sum_{j=0}^{4} \sigma_j^{(x)} + B_z \sum_{j=0}^{4} \sigma_j^{(z)}, \label{eq:hamiltonian}
\end{align}
with tunable coupling parameters $J$ and magnetic field strengths $B_x$ and $B_z$. 
We use a tomographically complete Pauli measurement on a three-qubit readout subsystem and impose the regression-norm bound $W\in\{0.50, 0.625, 0.75, 0.875, 1.00, 
1.125, 1.25, 1.375 ,1.50\}$. 
Local noise is applied to every qubit separately after every  Hamiltonian evolution. As noise models, we consider the following four conditions: ideal noiseless evolution with exact observable expectation values, finite-shot sampling with  $N_{\mathrm{shot}} = 16$ shots, local amplitude damping 
\begin{equation}
\mathcal{N}_{\mathrm{ad}} \left(\begin{bmatrix}
    \rho_{00}, &\rho_{01}\\
    \rho_{10}, & \rho_{11}
\end{bmatrix}\right) = \begin{bmatrix}
    \rho_{00}+\gamma{\rho}_{11}, & \sqrt{1-\gamma}\rho_{01} \\
    \sqrt{1-\gamma}\rho_{10}, &(1-\gamma)\rho_{11}
\end{bmatrix}\end{equation} with probability $\gamma = 0.1$, and local depolarizing noise \begin{equation}\mathcal{N}_{\mathrm{dp}}(\rho) = (1-p)\rho + p\frac{\mathbb{I}_2}{2}\end{equation} with probability $p =0.1$.
Across 144 Hamiltonian settings with the aforementioned noise conditions, we independently optimize the linear regression readout and evaluate the resulting population target-estimation error.
Further simulation details are given in Appendix~\ref{app:numerics}.

Fig.~\ref{fig:QTP}(c) shows that $\sqrt{\epsilon_{\mathrm{prac}}^{*}(W)}-\sqrt{\epsilon_{\mathrm{ideal}}^{*}(W)}$ grows as the regression-norm bound $W$ increases over the parameter range considered. 
This result illustrates how a larger regression norm can amplify the adverse effects of noise on practical estimation. These observations motivate the use of the bounded-norm estimation error 
$\epsilon_{\mathrm{ideal}}^*(W)$ in Eq.~\eqref{eq:bounded_norm_error} as a metric for characterizing the estimation performance of quantum temporal processors in terms of both accuracy and robustness against noise.

\section{Target-state Alignment and Learning Bounds}\label{sec:target_state_alignment}
\begin{figure}
    \centering
    \includegraphics[width=\linewidth]{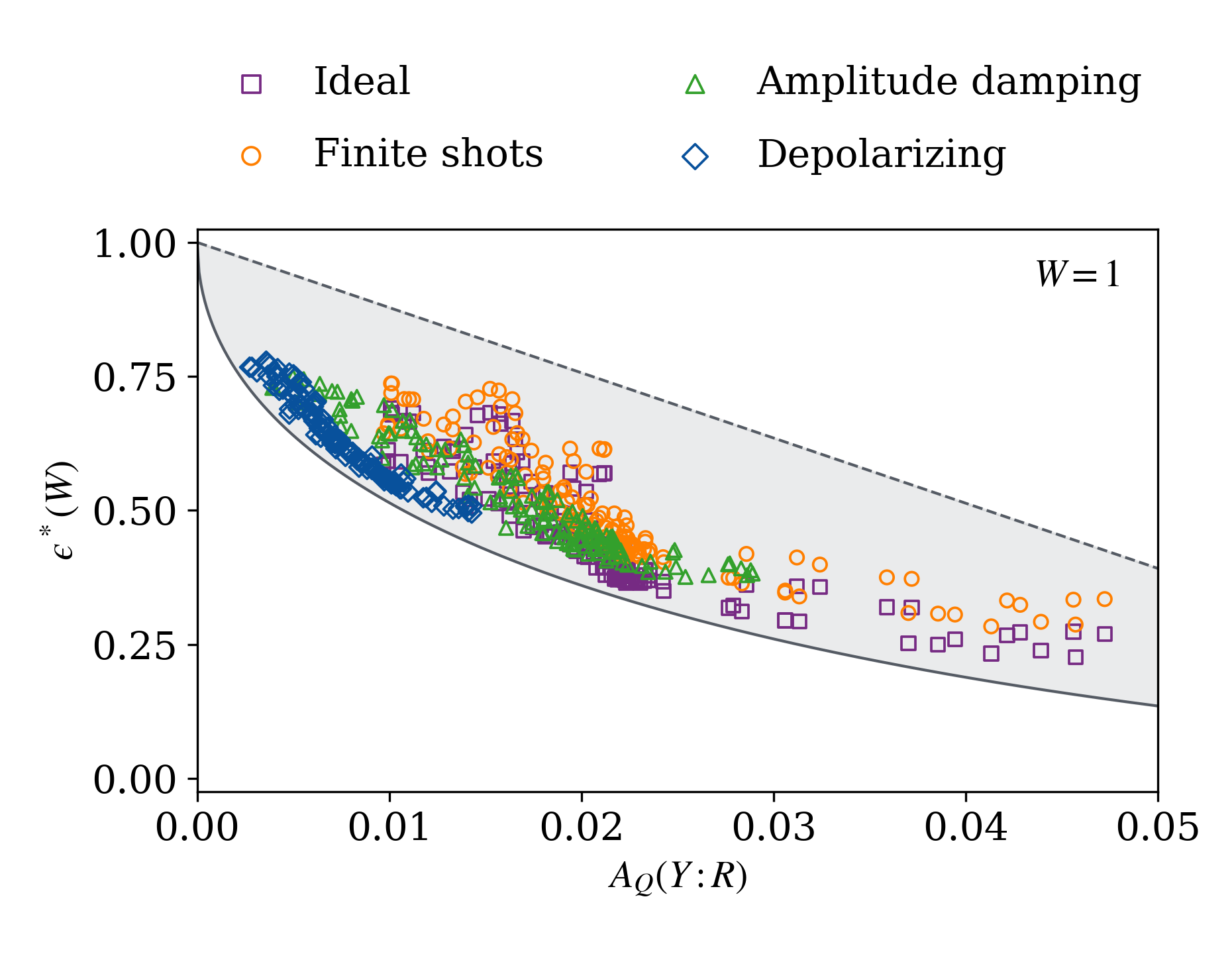}
    \caption{\textbf{Numerical illustration of the necessary and sufficient alignment bounds.} 
    The empirical minimum population mean-squared errors for the ideal readouts $\epsilon^*_{\mathrm{ideal}}(W)$ and noisy readouts $\epsilon^*_{\mathrm{prac}}(W)$ are shown as functions of the target-state alignment $A_Q(Y:R)$, with $W=1$. 
    Here, four noise conditions are considered: noiseless evolution, finite-shot estimation, amplitude damping, and depolarizing noise. 
    Each point corresponds to a different Hamiltonian setting of a five-qubit Heisenberg model with a tomographically complete Pauli readout on three qubits. The numerical results are consistent with the lower and upper bounds established in Theorem~\ref{thm:necessary} and Theorem~\ref{thm:sufficient}, respectively.}
    \label{fig:numerical_result}
\end{figure}

Building on the setting described above, we introduce a quantity termed \textit{target-state alignment} $A_Q(Y:R)$, which characterizes the geometric alignment between the target and the readout state.
We then derive a necessary condition and a sufficient condition for $A_Q(Y:R)$ to ensure an estimation error no greater than $\epsilon$, in terms of the norm-bounded ideal population error in Eq.~\eqref{eq:bounded_norm_error}.

We begin with formally defining the target-state alignment.

\begin{definition}[Target-state alignment]
\label{def: target-state-alignment}
Consider the standardized target $Y=f(M)$ in Eq.~\eqref{eq:target}, which satisfies the conditions of Eq.~\eqref{eq:standardised_target}, namely, $\mathbb{E}[Y]=0$ and $\mathbb{E}[Y^2]=1$.
Define the average readout state as
\begin{equation}
\label{eq:alignment_average_state}
    \bar{\rho}_R
    \coloneq
    \mathbb{E}_{X_{1:k}}[\rho_{R|X_{1:k}}],
\end{equation}
where $\rho_{R|X_{1:k}}$ is the readout state in Eq.~\eqref{eq: readout_state}.
Then, the target-state alignment is defined as
\begin{align}
    A_Q(Y:R)
    &\coloneq
    \left\|
        C_{YR}
    \right\|_{\mathrm{HS}}^2,
    \label{eq:target_state_alignment}
\end{align}
where  
\begin{equation}
    C_{YR}:= \mathbb{E}_{X_{1:k}}
        \left[
            Y(\rho_{R|X_{1:k}}-\bar{\rho}_R)
        \right]
\end{equation}
is the target–state covariance operator, $Y$ is the target associated with $X_{1:k}$ and $\|A\|_{\mathrm{HS}}=\sqrt{\Tr(A^\dagger A)}$ denotes the Hilbert-Schmidt norm.
The expectation is taken over the joint distribution of the input history and target. 

\end{definition}
We refer to $A_Q(Y:R)$ as the target-state alignment. More precisely, $A_Q(Y:R)$ can take values in the interval $\left[0, 1/2\right]$ (see Appendix \ref{app:alignment}), and as shown below, it characterizes the maximum covariance between the target and the estimation, without explicitly specifying a set of observables $\{O_i\}_{i=1}^{N_{\mathrm{obs}}}$ or regression coefficients $\{w_{0},\w\}$. 

To clarify this interpretation, consider the tomographically complete family of traceless Hermitian observables
\begin{equation}
\label{eq:alignment_observable_basis}
    \mathcal{F}_{\mathrm{full}}
    =\{O_i\}_{i=1}^{d_R^2-1},
    \, \, \,
    \Tr(O_i)=0,
    \, \, \,
    \Tr(O_iO_j)=d_R\delta_{ij}
\end{equation}
with $d_{R}=2^{n_{R}}$. Moreover, the ideal target estimation $\hat{Y}_{\mathrm{ideal}}$ of Eq.~\eqref{eq:ideal_readout} can be expressed in a different form: 
\begin{align}
     \hat Y_{\mathrm{ideal}} = \tilde{w_{0}} + \mathbf w^T  \mathbf{\tilde{r}},
\end{align}
where $\mathbf{\tilde{r}}= \mathbf{r}_{R|X_{1:k}}- \bar{\mathbf r}_R$ is the centered feature vector with
\begin{equation}
\label{eq:alignment_average_features}
    \bar{\mathbf r}_R
    \coloneq
    \mathbb{E}_{X_{1:k}}
    [\mathbf r_{R|X_{1:k}}],
\end{equation}
and $\tilde{w_{0}}=w_{0} + \mathbf w^T  \bar{\mathbf r}_R$.
Since the target $Y$ is standardized and the features are centered, the optimal intercept in this representation is $\tilde{w}_{0}=0$.
Then, the covariance between the target and the ideal prediction can be expressed as

\begin{align} \label{eq;cov_tar-pred}
    \mathbb{E}_{X_{1:k}}[Y \hat{Y}_{\mathrm{ideal}}] &=  \mathbb{E}_{X_{1:k}}[ Y(\mathbf{w}^{T}\mathbf{\tilde{r}})] = \Tr\left[O_{\w} C_{YR} \right]
\end{align}
with $O_{\w}=\sum_{i=1}^{d_R^2-1} w_{i}O_{i}$.
Eq.~\eqref{eq;cov_tar-pred} shows that the operator $C_{YR}$ determines the covariance between the target and any optimized linear regression readout of the quantum state. In particular, applying the Cauchy-Schwarz inequality gives
\begin{align}
    \mathbb{E}_{X_{1:k}}[Y \hat{Y}_{\mathrm{ideal}}] &\le \|O_{\w}\|_{\mathrm{HS}} \|C_{YR}\|_{\mathrm{HS}}\\& = \sqrt{d_{R} } \|\w\|_2 \sqrt{ A_Q(Y:R)},
\end{align}
where we use $\|O_{\w}\|_{\mathrm{HS}}=\sqrt{d_{R}}\|\w\|_2$.
Consequently, since $\|\w\|_2 \le W$ by definition, we obtain
\begin{equation}
    \max_{\|\w\|_2 \le W} \left| \mathbb{E}_{X_{1:k}}[Y \hat{Y}_{\mathrm{ideal}}]\right| = W \sqrt{d_{R} A_Q(Y:R)}.
\end{equation}
Overall, $A_Q(Y:R)$ quantifies the maximum target-estimation covariance attainable through a linear readout of the quantum state, up to the factor $d_{R}$ and the regression-norm bound $W$.
This provides an observable basis-independent characterization of the alignment between the target and the quantum readout state.

Additionally, the covariance between the target and the target-estimation directly contributes to the ideal population error. In particular, for the optimal intercept $w_0^*$, Eq.~\eqref{eq:ideal_error} can be rewritten as
\begin{align} 
    \epsilon_{\mathrm{ideal}}(w_0^*, \mathbf w) &=   \mathbb{E}_{X_{1:k}}
    \left[(Y-\hat Y_{\mathrm{ideal}})^2\right]\\
    &= 1 + \mathbf w^T \Sigma \mathbf w - 2 \mathbb{E}_{X_{1:k}}[Y \hat{Y}_{\mathrm{ideal}}], \label{eq:rewrite_ideal_error}
\end{align}
where $\mathbb{E}_{X_{1:k}}[Y^2]=1$ due to the standardization and we define the feature covariance matrix as
\begin{equation}
\label{eq: feature_cov}
    \Sigma
    \coloneq
    \mathbb{E}_{X_{1:k}}
    \left[
        (\mathbf r_{R|X_{1:k}}-\bar{\mathbf r}_R)
        (\mathbf r_{R|X_{1:k}}-\bar{\mathbf r}_R)^T
    \right].
\end{equation}
This immediately suggests that the target-state alignment can be used as a measure to characterize the performance accuracy for the quantum temporal processors with linear regression. When conditionally unbiased finite-shot sampling with $N_{\mathrm{shot}}$ shots is considered, the practical population error retains the same form as Eq.~\eqref{eq:rewrite_ideal_error} with $\Sigma$ replaced by $\Sigma + \Gamma_{\mathrm{avg}} / N_{\mathrm{shot}}$, where $\Gamma_{\mathrm{avg}}$ denotes the average single-shot noise covariance matrix (see Appendix~\ref{app:noise}).

Specifically, we consider the bounded-norm population estimation error
defined in Eq.~\eqref{eq:bounded_norm_error}. 
Our first main result is to establish that the target-state alignment $A_Q(Y:R)$ sets a minimal alignment requirement for linear regression with a bounded norm $W$, to achieve a small estimation error; see Appendix~\ref{app:alignment} for the proofs.

\begin{restatable}[Necessary alignment condition for accurate bounded-norm estimation]{theorem}{necessary}
    \label{thm:necessary}
Let $Y$ be the standardized target in
Eq.~\eqref{eq:standardised_target}. 
Let the features in Eq.~\eqref{eq: feature_vec} be obtained from the $d_R$-dimensional readout states in Eq.~\eqref{eq: readout_state} using the complete observable basis satisfying Eq.~\eqref{eq:alignment_observable_basis}. 
Then, for the target-state alignment $A_Q(Y:R)$ in Eq.~\eqref{eq:target_state_alignment} and the
bounded-norm ideal error $\epsilon_{\mathrm{ideal}}^*(W)$ of
Eq.~\eqref{eq:bounded_norm_error}, the following inequality holds for any $W>0$:
\begin{equation}
\label{eq:necessary-risk}\epsilon_{\mathrm{ideal}}^*(W)
    \ge
    \left[
        \max\left\{
            0,\,
            1-W\sqrt{d_RA_Q(Y:R)}
        \right\}
    \right]^2.
\end{equation}
Thus, for $0\le\epsilon<1$, achieving $\epsilon_{\mathrm{ideal}}^*(W)\le\epsilon$ necessarily requires
\begin{equation}
\label{eq:necessary-alignment}
        A_Q(Y:R)
        \ge
        \frac{(1-\sqrt{\epsilon})^2}{d_RW^2}.
\end{equation}
\end{restatable}

Theorem~\ref{thm:necessary} establishes a necessary condition on the target-state alignment for a quantum temporal processor using linear regression to achieve accurate estimation with bounded regression norm. In general, a smaller value of $\epsilon$ indicates that the estimation of the processor is theoretically more accurate and a smaller value of $W$ guarantees greater robustness against a given feature perturbation magnitude $\E[\|\bm \zeta\|_2^2]$. 

We further investigate a sufficient condition for accurate estimation. 
In contrast to the necessary condition,  the sufficient condition involves the feature covariance matrix, which contributes to the ideal population error, as shown in Eq.~\eqref{eq:rewrite_ideal_error}.
This additional condition ensures that a high target-state alignment translates into a low mean-squared error under the regression-norm bound $W$. 
See the proofs in Appendix~\ref{app:alignment}.

\begin{restatable}[Sufficient alignment condition for accurate bounded-norm estimation]{theorem}{sufficient}
    \label{thm:sufficient}
Consider the same setting as in Theorem~\ref{thm:necessary}. Suppose the largest eigenvalue of the feature covariance $\Sigma$ defined in Eq.~\eqref{eq: feature_cov} is bounded by
\begin{equation}
\label{eq:alignment_covariance_bound}
    \lambda_{\max}(\Sigma)\le \Lambda
\end{equation}
for some $\Lambda>0$.

For $W>0$, define
\begin{equation}
\label{eq:sufficient_readout_norm}
    \xi
    \coloneq
    \min\left\{
        W,\,
        \frac{\sqrt{d_RA_Q(Y:R)}}{\Lambda}
    \right\}.
\end{equation}
Then
\begin{equation}
\label{eq:sufficient-risk}
    \epsilon_{\mathrm{ideal}}^*(W)
    \le
    1-2\xi\sqrt{d_RA_Q(Y:R)}+\Lambda\xi^2.
\end{equation}

Thus, for $0\le\epsilon<1$ and $W_\epsilon=\sqrt{(1-\epsilon)/\Lambda}$, the condition
\begin{equation}
\label{eq:sufficient-alignment}
    A_Q(Y:R)
    \ge
    \frac{1}{d_R}
    \begin{cases}
        \displaystyle
        \left(
            \frac{1-\epsilon+\Lambda W^2}{2W}
        \right)^2,
        & W<W_\epsilon,\\[1.2em]
        \Lambda(1-\epsilon),
        & W\ge W_\epsilon
    \end{cases}
\end{equation}
is sufficient for
$\epsilon_{\mathrm{ideal}}^*(W)\le\epsilon$.
\end{restatable}

Theorem~\ref{thm:sufficient} suggests that the sufficient condition requires not only a large value of target-state alignment~$A_Q$, but also a feature covariance with bounded eigenvalues. This is consistent with Eq.~\eqref{eq:rewrite_ideal_error}, which shows that the feature covariance matrix $\Sigma$ also contributes to the ideal population error. The significance of this result is that it explicitly identifies how target-state alignment and feature covariance jointly affect the sufficient condition for accurate prediction. 
Although $\Lambda$ may be difficult to evaluate analytically, it can be estimated empirically from readout feature vectors. 
Thus, the theoretical result can still provide a practical guideline for assessing and selecting quantum temporal processors.
In particular, the necessary condition in Theorem~\ref{thm:necessary} can be used to screen out processors whose target-state alignment $A_Q(Y:R)$ is insufficient for accurate target-estimation under a given regression-norm bound. 
Therefore, $A_Q(Y:R)$ alone can serve as a useful prescreening metric for identifying potentially unsuitable quantum temporal processors.

We perform numerical simulations to examine the theoretical results established in Theorems~\ref{thm:necessary} and~\ref{thm:sufficient}.
Specifically, we compare the necessary bound and the sufficient bound in Eqs.~\eqref{eq:necessary-risk} and~\eqref{eq:sufficient-risk} to the actual relation between $A_Q(Y:R)$ and the target-estimation error after linear regression optimization across different Hamiltonian settings.
We use the same setup as in Fig.~\ref{fig:QTP}(c): a five-qubit Heisenberg model described by Eq.~\eqref{eq:hamiltonian} with tomographically complete Pauli measurements on a three-qubit readout subsystem under four noise conditions (See Appendix~\ref{app:numerics} for details).
Fig.~\ref{fig:numerical_result} shows that the numerical results satisfy both bounds and there is a clear negative correlation between the target-estimation error and $A_Q(Y:R)$ in the benchmark we evaluated. Specifically, amplitude damping and depolarizing noise reduce the target-state alignment $A_Q(Y:R)$, indicating that information loss to the environment can impair estimation performance.

Lastly, we note that $A_Q$ is closely related to quantum metric learning \cite{lloyd2020quantumembeddingsmachinelearning} and kernel-target alignment~\cite{cortes2012algorithms} which have been used to assess the suitability of kernel functions for predicting specific tasks using kernel methods \cite{scholkopf2001learning}.
Our contribution, however, goes beyond applying this existing measure to time-series data. 
We establish its role in characterizing the target-estimation capabilities of quantum temporal processors by deriving a necessary condition and a sufficient condition for accurate bounded-norm estimation.
Furthermore, we show that the same alignment measure remains relevant in the presence of noise, extending the analysis to practical quantum temporal processors. 

\section{Quadratic Holevo Quantity and Total Capacity}\label{sec:quadratic_holevo_quantity}

The target--state alignment $A_Q$ characterizes the information encoded in the readout states that is relevant to predicting a specific target $Y$.
Complementarily, it is also important to characterize the overall learning capacity of a quantum temporal processor across different target tasks. To this end, we introduce the quadratic Holevo quantity $\chi_Q$, which aggregates the target-state alignment over a complete orthonormal family of targets. 
Together, these two quantities provide complementary perspectives on the learning capacity of quantum temporal processors. 
The quadratic Holevo quantity is defined as follows.

\begin{definition}[Quadratic Holevo quantity
\cite{coles2011nonnegativediscordstrengthenssubadditivity}]
\label{def:quadra_holevo}
Let $\rho_{R|X_{1:k}}$ be the $d_R$-dimensional
readout state in Eq.~\eqref{eq: readout_state}.
Let $Z$ be a classical variable that takes one of the following two forms: an input window $M=X_{k-\tau+1:k}$, where $\tau\in\{1,\ldots,k\}$, or a target variable $Y=f(M)$.
Define the conditional and unconditional mean
readout states by
\begin{align}
    \bar\rho_{R|z}
    &\coloneq
    \mathbb E[\rho_{R|X_{1:k}}\mid Z=z],
    \label{eq:qh_conditional_state}\\
    \bar\rho_R
    &\coloneq
    \mathbb E_Z[\bar\rho_{R|Z}]
    =
    \mathbb E_{X_{1:k}}[\rho_{R|X_{1:k}}].
    \label{eq:qh_mean_state}
\end{align}
Then, the quadratic Holevo quantity is defined as
\begin{align}
    \chi_Q(Z:R)
    &\coloneq
    S_Q(\bar\rho_R)
    -
    \mathbb E_Z[S_Q(\bar\rho_{R|Z})]
    \notag\\
    &=
    \mathbb E_Z
    \left[\Tr(\bar\rho_{R|Z}^{\,2})\right]
    -
    \Tr(\bar\rho_R^{\,2}), 
    \label{eq:qh_definition}
\end{align}
where 
\begin{equation}
\label{eq:qh_quadratic_entropy}
    S_Q(\rho)\coloneq 1-\Tr(\rho^2)
\end{equation}
is the quadratic entropy.
\end{definition}

Recall that the conditional mean readout state $\bar\rho_{R|z}$ in Eq.~\eqref{eq:qh_conditional_state} represents the average readout state over all input histories associated with a given value $z$, whereas the unconditional mean readout state $\bar\rho_R$ in Eq.~\eqref{eq:qh_mean_state} represents the average readout state over all input histories, irrespective of $Z$.
Thus, the quadratic Holevo quantity $\chi_Q(Z:R)$ in Eq.~\eqref{eq:qh_definition} measures how the conditional average readout state varies with the value of $Z$.
Concretely, a large value of $\chi_Q(Z:R)$ indicates that the readout states retain more information about $Z$ at the level of their conditional means. 

To facilitate the subsequent analysis, we also derive equivalent expressions for the quadratic Holevo quantity.

\begin{restatable}[State-space and feature-space representations of the quadratic Holevo quantity]{lemma}{featurespacerep}
\label{lem:quadratic_holevo_features}
Consider the conditional states and quadratic
Holevo quantity in
Eqs.~\eqref{eq:qh_conditional_state}--\eqref{eq:qh_definition}.
Let $\{O_i\}_{i=1}^{d_R^2-1}$ be a complete basis
of traceless Hermitian observables in Eq.~\eqref{eq:alignment_observable_basis}.
For the feature vector in
Eq.~\eqref{eq: feature_vec}, define
\begin{align}
    \bar{\mathbf r}_{R|z}
    &\coloneq
    \mathbb E[\mathbf r_{R|X_{1:k}}\mid Z=z]
    =
    \bigl(\Tr[O_i\bar\rho_{R|z}]\bigr)_{i=1}^{d_R^2-1},
    \notag\\
    \bar{\mathbf r}_R
    &\coloneq
    \mathbb E_Z[\bar{\mathbf r}_{R|Z}]
    =
    \bigl(\Tr[O_i\bar\rho_R]\bigr)_{i=1}^{d_R^2-1}.
    \label{eq:qh_conditional_features}
\end{align}
Then
\begin{align}
    \chi_Q(Z:R)
    &=
    \mathbb E_Z
    \left[
        \|\bar\rho_{R|Z}-\bar\rho_R\|_{\mathrm{HS}}^2
    \right]
    \notag\\
    &=
    \frac{1}{d_R}
    \mathbb E_Z
    \left[
        \|\bar{\mathbf r}_{R|Z}-\bar{\mathbf r}_R\|_2^2
    \right]. 
    \label{eq:qh_state_feature_variance}
\end{align}
\end{restatable}

Lemma~\ref{lem:quadratic_holevo_features} provides a useful interpretation of the quadratic Holevo quantity: $\chi_Q(Z:R)=0$ if and only if the conditional and the unconditional mean readout state are equal, i.e., $\bar\rho_{R|Z}=\bar\rho_R$.
Namely, if the conditional mean readout state does not depend on $Z$, the readout state carries no information at the level of its mean state.

We are now in a position to establish how the state variation quantified by $\chi_Q(Z:R)$ relates to estimation tasks beyond a specific target $Y$. 
The key idea behind extending the framework from a specific target to a broader class of functions is to identify which orthonormal basis functions of $Z$ can be estimated using the readout state, or equivalently the readout feature vectors.
We show that $\chi_Q(Z:R)$ quantifies a class of estimable functions and is related to the target-state alignment.
The details of the proofs are provided in Appendix~\ref{app:holevo}.

\begin{restatable}[The quadratic Holevo quantity as a sum of target-state alignment]{lemma}{orthodecomp}
\label{lem:quadratic_holevo_decomposition}
Let $Z$, $\bar\rho_{R|Z}$, and $\chi_Q(Z:R)$ be
defined as in Definition~\ref{def:quadra_holevo}.
Let
$\Phi=\{\phi_\alpha\}_{\alpha\in\mathcal I}$
be a finite or countable complete orthonormal basis for the real-valued square-integrable functions of $Z$ satisfying
\begin{equation}
\label{eq:qh_target_basis}
    \phi_0(Z)=1,
    \qquad
    \mathbb E_Z[\phi_\alpha(Z)\phi_\beta(Z)]
    =
    \delta_{\alpha\beta}.
\end{equation}
Denote by $\mathcal I_*=\mathcal I\setminus\{0\}$ the index set excluding the constant basis function.
For each $\alpha\in\mathcal I_*$, the function $\phi_\alpha(Z)$ defines a standardized target 
$Y_\alpha=\phi_\alpha(Z)$. We further define the corresponding operator-valued coefficient
\begin{equation}
\label{eq:qh_spectral_coefficient}
    F_\alpha
    \coloneq
    \mathbb E_Z
    \left[
        \phi_\alpha(Z)
        (\bar\rho_{R|Z}-\bar\rho_R)
    \right].
\end{equation}
By the definition of the target-state alignment in Eq.~\eqref{eq:target_state_alignment}, we have
\begin{equation}
\label{eq:qh_spectral_alignment}
    A_Q(\phi_\alpha(Z):R)
    =
    \|F_\alpha\|_{\mathrm{HS}}^2.
\end{equation}
Then, the quadratic Holevo quantity can be expressed as
\begin{equation}
\label{eq:qh_spectral_decomposition}
        \chi_Q(Z:R)
        =
        \sum_{\alpha\in\mathcal I_*}
        A_Q(\phi_\alpha(Z):R).
\end{equation}
\end{restatable}

Lemma~\ref{lem:quadratic_holevo_decomposition} shows that the quadratic Holevo quantity can be decomposed into the target-state alignments associated with the non-constant basis functions in the set~$\Phi$.
Namely, $\chi_Q(Z:R)$ quantifies the total capacity of the readout state to estimate the basis functions of $Z$.

To further elucidate the estimation performance for each basis function, we extend Eq.~\eqref{eq:bounded_norm_error} to the target $Y_\alpha=\phi_\alpha(Z)$ and consider the corresponding target-specific estimation error:
\begin{equation}
\label{eq:qh_task_risk}
    \epsilon_{\alpha,\mathrm{ideal}}^*(W)
    \coloneq
    \min_{\substack{
        w_0\in\mathbb R\\
        \|\mathbf w\|_2\le W
    }}
    \mathbb E
    \left[
        \left(
            \phi_\alpha(Z)
            -w_0
            -\mathbf w^T\mathbf r_{R|X_{1:k}}
        \right)^2
    \right].
\end{equation}
We then define 
\begin{equation}
\label{eq:qh_task_count}
    \mathcal N_{\epsilon,W}
    \coloneq
    \#\left\{
        \alpha\in\mathcal I_*:
        \epsilon_{\alpha,\mathrm{ideal}}^*(W)
        \le\epsilon
    \right\}
\end{equation}
as the number of nonconstant basis functions in any orthonormal basis $\Phi$ that can be estimated with an ideal population mean-squared error of at most $\epsilon$.
Here, the estimation is performed separately for each target, with the linear regression readout optimized subject to $\|\mathbf w\|_2\le W$.
The following theorem establishes a relationship between $\mathcal N_{\epsilon,W}$ in Eq.~\eqref{eq:qh_task_count} and the quadratic Holevo quantity.
The proof is provided in Appendix~\ref{app:holevo}.

\begin{restatable}[Upper bound on the total learning capacity via the quadratic Holevo quantity]{theorem}{totalcapacity}
    \label{thm:qh_bounded_norm_capacity}
Let $Z$ and the $d_R$-dimensional readout states
be as in Definition~\ref{def:quadra_holevo}.
Let $\Phi$ be a complete orthonormal target
basis satisfying Eq.~\eqref{eq:qh_target_basis}.
Use the feature vector in
Eq.~\eqref{eq: feature_vec}, constructed from a
complete traceless Hermitian observable basis
in  Eq.~\eqref{eq:alignment_observable_basis}.

Then the number of basis functions $\mathcal{N}_{\epsilon,W}$ of Eq.~\eqref{eq:qh_task_count}, which can be estimated with an ideal population mean-squared error no greater than $\epsilon \in [0, 1)$, under the regression-norm bound $W\ge\|\w\|_2>0$, satisfies the following bound:
\begin{equation}
\label{eq:qh_capacity_bound} 
        \chi_Q(Z:R)
        \ge
        \frac{(1-\sqrt{\epsilon})^2}{d_RW^2}
        \mathcal N_{\epsilon,W}
    .
\end{equation}
\end{restatable}

Theorem~\ref{thm:qh_bounded_norm_capacity} suggests a link between the total learning capacity and the quadratic Holevo quantity: estimating a larger number of orthonormal targets $\phi_\alpha(Z)$ for fixed estimation accuracy $\epsilon$ and regression-norm bound $W$ necessarily requires a larger value of the quadratic Holevo quantity.
However, $\chi_Q(Z:R)$ does not reveal how the total alignment is distributed among individual targets; that is, a large quadratic Holevo quantity does not necessarily guarantee accurate estimation of a specific prescribed target family. 
Such guarantees require examining the individual target-state alignments, as established in Theorems~\ref{thm:necessary}
and ~\ref{thm:sufficient}.
In this sense, the target-state alignment and the quadratic Holevo quantity provide complementary characterizations of the learning capacity of quantum temporal processors.

We also note that the quantities $A_Q(Y:R)$, $\chi_Q(Y:R)$, $\chi_Q(M:R)$ and $\chi_Q(X_{1:k}:R)$, where $M=X_{k-\tau+1:k}$, satisfy the following hierarchy:
\begin{equation}
A_Q(Y:R)\le \chi_Q(Y:R)\le \chi_Q(M:R)\le \chi_Q(X_{1:k}:R).
\end{equation}
These inequalities have several implications on the performance of quantum temporal processors. 
Specifically, these inequalities characterize (1) the extent to which nonlinear functions of $Y$ are represented in the readout state, (2) the memory profile encoded in the readout state with respect to the recent input history, and (3) how the recent input is reflected in the readout state. Details are provided in Appendix~\ref{app:hierarchy}.

\section{Computational Complexity}
We analyze the computational costs of estimating the target-state alignment $A_Q$ and the quadratic Holevo quantity $\chi_Q$, and compare them with existing measures, including memory capacity (MC)~\cite{ballarin2025memory}, information processing capacity (IPC)~\cite{dambre2012information}, and resolvable expressive capacity (REC)~\cite{hu2023tackling}.

\label{sec:computational_complexity}
\begin{table*}[t]
\centering
\small
\setlength{\tabcolsep}{4pt}
\caption{ \textbf{ Summary of computational cost for estimating
$A_Q$ and $\chi_Q$ via destructive SWAP tests.}
We compare their cost with existing quantities including MC~\cite{ballarin2025memory},
IPC~\cite{dambre2012information}, and REC~\cite{hu2023tackling}.
Here, $N_{\mathrm{obs}}=4^{n_R}-1$ for complete readout and
$N_{\mathrm{obs}}=(4^q-1)n_R/q$ for disjoint $q$-body readout.
For the baselines, we assume
$N_{\mathrm{data}}=\Theta(N_{\mathrm{obs}})$ input histories
and $N_{\mathrm{shot}}=\Theta(N_{\mathrm{obs}})$ shots per
observable to maintain a fixed expected total squared feature
error $\mathbb{E}[\norm{\bm\zeta}_2^2]$.  The complexities for $\chi_Q$ and $\chi_Q^{(q)}$ assume the ability to sample independent input histories conditioned on the same value of $Z$. This table assumes the number of targets  is fixed for $\chi_Q$, $\chi_Q^{(q)}$, MC, and IPC. See Appendix~\ref{app:computational_complexity} for more details.}
\label{tab:main_complexity_summary}

\begin{tabular}{@{}lccc@{}}
\hline\hline
\textbf{Resource metric}
& \shortstack{\textbf{$A_Q,\chi_Q$}\\\textbf{Complete}}
& \shortstack{\textbf{$A_Q^{(q)},\chi_Q^{(q)}$}\\
              \textbf{Disjoint $q$-body}}
& \shortstack{\textbf{Baselines}\\\textbf{MC \cite{ballarin2025memory}, IPC\cite{dambre2012information}, REC\cite{hu2023tackling}}} \\
\hline

State preparations ($N_{\mathrm{state}}$)
& $O(N_{\mathrm{obs}})$
& $O(N_{\mathrm{obs}}^2)$
& $\begin{cases}
   \Theta(N_{\mathrm{obs}}^{2 + \log_43}),
     & \text{complete},\\
   \Theta(N_{\mathrm{obs}}^2),
     & \text{disjoint }q\text{-body}
   \end{cases}$ \\[6pt]

Classical post-processing
& $O(N_{\mathrm{obs}}\log N_{\mathrm{obs}})$
& $O(N_{\mathrm{obs}}^2)$
& $\Theta(N_{\mathrm{obs}}^3)$ \\[4pt]

End-to-end runtime
& $O(N_{\mathrm{obs}}T_{\mathrm{prep}}
     +N_{\mathrm{obs}}\log N_{\mathrm{obs}})$
& $O(N_{\mathrm{obs}}^2T_{\mathrm{prep}}
     +N_{\mathrm{obs}}^2)$
& $N_{\mathrm{state}}T_{\mathrm{prep}}
     +\Theta(N_{\mathrm{obs}}^3)$ \\[4pt]

Classical working memory
& $O(1)$
& $O(1)$
& $\Theta(N_{\mathrm{obs}}^2)$ \\

\hline\hline
\end{tabular}
\end{table*}
The computation of both  $A_Q$ in Definition~\ref{def: target-state-alignment} and $\chi_Q$ in Definition~\ref{def:quadra_holevo} involves estimating the Hilbert-Schmidt norm of differences between quantum states. This can be reduced to estimating the Hilbert-Schmidt inner product $\Tr(\rho_1\rho_2)$ between two quantum states.
For example, the target-state alignment $A_Q(Y:R)$ in Eq.~\eqref{eq:target_state_alignment} is obtained by setting $\rho_1=\rho_{R|X_{1:k}}$ and $\rho_2=\rho_{R|X'_{1:k}}$, and then averaging the weighted overlap $\E[YY'\Tr(\rho_1\rho_2)]$ over independently sampled input--target pairs $(X_{1:k},Y)$ and $(X'_{1:k},Y')$.
Indeed, the inner product can be estimated on quantum hardware using destructive SWAP tests~\cite{cincio2018learning}: see the details of implementation in Appendix~\ref{app:computational_complexity}.
Therefore, the computational cost of estimating these quantities is determined primarily by the cost of implementing the destructive SWAP test.

Moreover, we consider two measurement strategies for the estimation using destructive SWAP tests:
\begin{enumerate}
    \item \textbf{Tomographically complete readout:} This approach uses all $N_{\mathrm{obs}} = 4^{n_R}-1$ traceless observables. This corresponds to the setting considered in the theoretical analysis above.
    \item \textbf{Disjoint $q$-body readout:} This approach partitions the readout subsystem $R$ into $L = n_R/q$ disjoint $q$-qubit blocks $R_1,\dots,R_L$ (for fixed $q$), and measures a complete set of traceless observables on each block. This requires a total of $N_{\mathrm{obs}} = (4^q-1)n_R/q$ observables and provides a more practical measurement strategy. In this setting, rather than estimating the full quantities in Eqs.~\eqref{eq:target_state_alignment} and \eqref{eq:qh_state_feature_variance}, we estimate
    \begin{equation}
        A_Q^{(q)}(Y:R) = \sum_{i=1}^L A_Q(Y:R_i),
    \end{equation}
    \begin{equation}
        \chi_Q^{(q)}(Z:R) = \sum_{i=1}^L \chi_Q(Z:R_i).\label{eq:q-body_holevo}
    \end{equation}
     Alternatively, $A_Q^{(q)}$ and $\chi_Q^{(q)}$ can also be estimated via classical shadows \cite{huang2020predicting}.
\end{enumerate}

We note that the disjoint $q$-body readout strategy also satisfies results in Theorems \ref{thm:necessary}, \ref{thm:sufficient} and \ref{thm:qh_bounded_norm_capacity}, as shown in Appendix \ref{app:computational_complexity}.

Under these strategies, we evaluate the computational resources required to estimate  $A_Q$ and $\chi_Q$ using destructive SWAP tests.
Specifically, we consider an estimation error criterion relative to a theoretical lower bound, where the estimation error is required to be at most a fixed fraction $\epsilon_r \in (0, 1)$  of the corresponding lower bound $\beta$:
\begin{equation} \label{eq:relative_error}
    \frac{|\hat{A}_Q - A_Q|}{\beta} \le \epsilon_r.
\end{equation}
Here, $\hat{A}_Q$ denotes the empirical estimate of $A_Q$. 
For the target-state alignment, Eq.~\eqref{eq:necessary-alignment} in the necessary condition of Theorem~\ref{thm:necessary} yields the lower bound $\beta=(1-\sqrt{\epsilon})^2/d_RW^2$.
Consequently, $\beta_{\mathrm{com}} = (1-\sqrt{\epsilon})^2 / (2^{n_R}W^2)$ for the tomographically complete readout ($N_{\mathrm{obs}} = 4^{n_R}-1$), whereas $\beta_q = (1-\sqrt{\epsilon})^2 / (2^q W^2)$ for the disjoint $q$-body readout since $N_{\mathrm{obs}} = (4^q-1)n_R/q$.
We employ this criterion because a fixed additive error can be too coarse to determine reliably whether a processor lies above or below the necessary thresholds in Theorem~\ref{thm:necessary} or Theorem~\ref{thm:qh_bounded_norm_capacity}, particularly when $A_Q$ and $\chi_Q$ are close to the corresponding lower bound. An analogous criterion applies to $\chi_Q$; the corresponding theoretical bounds follow from Eq. \eqref{eq:qh_capacity_bound} of Theorem \ref{thm:qh_bounded_norm_capacity} and hence $\beta_{\mathrm{com}} = (1-\sqrt{\epsilon})^2/(d_RW^2)\mathcal{N}_{\epsilon, W}$ and $\beta_q = (1-\sqrt{\epsilon})^2/(2^qW^2)\mathcal{N}_{\epsilon, W}$. 

To achieve the relative precision in Eq.~\eqref{eq:relative_error}, the total numbers of quantum state preparations required for the SWAP tests are given by
\begin{align}
    N_{\mathrm{state}}^{\mathrm{com}} &= O\!\left(4^{n_R}W^4 \epsilon_{r}^{-2}(1-\sqrt{\epsilon})^{-4}\right) = O(N_{\mathrm{obs}}), \\
    N_{\mathrm{state}}^{q\text{-}\mathrm{body}} &= O\!\left((n_R/q)^2 4^q W^4 \epsilon_{r}^{-2}(1-\sqrt{\epsilon})^{-4}\right) = O(N_{\mathrm{obs}}^2).
\end{align}
Recall that $W$ is the norm-bound and $\epsilon$ is the precision for the population error $\mathbb{E}_{X_{1:k}}[(Y-\hat{Y}_{\mathrm{ideal}})^2] \le \epsilon$.

These query complexities reveal different scaling behaviors for the two readout strategies. The tomographically complete readout requires exponentially many state preparations in the number of readout qubits $n_R$, but scales linearly with the number of observables $N_{\mathrm{obs}}$.
In contrast, the disjoint $q$-body readout exhibits quadratic scaling in $n_R$, while requiring a number of state preparations that scales quadratically with $N_{\mathrm{obs}}$ with a fixed $q$.
Although the disjoint $q$-body readout appears promising in terms of computational complexity, this analysis assumes that the $q$-local features are sufficiently expressive to estimate a target. In practice, the expressivity of the readout is limited by the choice of $q$, and thus, the locality $q$ determines the trade-off between computational complexity and expressivity.

This analysis also reveals the dependence on the regression-norm bound $W$ and the error precision $\epsilon$ for the population error. 
Specifically, a larger $W$ or an $\epsilon$ closer to one increases the required number of state preparations. 
While the dependence on $\epsilon$ may seem counterintuitive, it follows from the necessary condition in Eq.~\eqref{eq:necessary-alignment}. 
As $\epsilon$ approaches one, the required lower bound on the target-state alignment becomes smaller; consequently, assessing whether a processor satisfies this condition requires resolving potentially smaller alignment values, which demands more measurements.
Intuitively, processors with strong target-state alignment can be identified with fewer measurements, whereas assessing processors with weak alignment requires greater measurement precision.
This explains why a looser error threshold can increase the measurement cost.

We further compare the computational efficiency of our quantities with that of existing methods across four resource categories: the number of quantum state preparations, classical post-processing, end-to-end runtime, and classical working memory. 

Table~\ref{tab:main_complexity_summary} summarizes the resource requirements of $A_Q$ and $\chi_Q$ alongside those of existing quantities, including MC~\cite{ballarin2025memory}, IPC~\cite{dambre2012information}, and REC~\cite{hu2023tackling}.  More detailed comparisons are provided in Appendix~\ref{app:computational_complexity}.
Remarkably, our method with tomographically complete readouts achieves more favourable scaling compared to the existing approaches across all four resource categories. 
In particular, the classical working memory required by our methods is only $\mathcal{O}(1)$ with respect to $N_{\mathrm{obs}}$, compared with $\Theta(N_{\mathrm{obs}}^2)$ for the existing methods. 
The disjoint $q$-body readout strategy can also achieve better scaling in most categories, with the same asymptotic scaling in state preparation.
These advantages stem from the fact that our quantities can be evaluated using destructive SWAP tests, without requiring matrix inversions or eigendecompositions. 
Although our analysis assumes noiseless SWAP tests, correcting quantum noise, such as independent sign flips, introduces additional overhead; yet, similar correction costs would also apply to existing methods under quantum noise and hence the potential efficiency advantage of our approach may still remain; see Appendix~\ref{app:error_correction}. Additionally, the reported complexity for $\chi_Q$ and $\chi_Q^{(q)}$ assumes access to conditional sampling of independent input histories given $Z$; see Appendix~\ref{app:empirical_chi_Q} for empirical estimation from a fixed dataset. 

We note that MC, IPC, and REC also have an advantage: they provide a more direct assessment of the performance of a specific model, whereas our quantities characterize the potential learning performance without explicitly determining the regression vector or training the readout.
Thus, the two approaches can be used complementarily. 
When the performance of a processor is not yet known, our framework can serve as a prescreening tool.
Once a specific model is selected, MC, IPC, and REC can provide a more detailed assessment of its performance. Overall, these results highlight the computational efficiency of our approach and its usefulness for prescreening quantum temporal processors.

\section{Discussion}\label{sec:discussion}
 In the context of quantum temporal processors with linear regression readouts, we introduce two efficiently computable quantities, the target-state alignment $A_Q$ and the quadratic Holevo quantity $\chi_Q$, which provide theoretical guarantees on the learning capacity of the noisy quantum temporal processors. 
The target-state alignment establishes a necessary condition and a sufficient condition for the learning capacity of a specific target function, while the quadratic Holevo quantity bounds the total learning capacity through a sum of target-state alignments over a complete orthonormal function basis. 

In practice, our results enable practitioners to prescreen candidate quantum temporal processors without training. First, given prior knowledge of the noise strength $\mathbb{E}[\|\boldsymbol{\zeta}\|_2^2]$ (see Appendix \ref{app:noise_on_features} for more details), specify a tolerable noise-induced error deviation $\Delta > 0$ and select a regression-norm bound $W \le \Delta / \sqrt{\mathbb{E}[\|\boldsymbol{\zeta}\|_2^2]}$. By Eq.~\eqref{eq:upperbound_prac_err}, this guarantees $\left|\sqrt{\epsilon_{\mathrm{prac}}^*(W)} - \sqrt{\epsilon_{\mathrm{ideal}}^*(W)}\right| \le \Delta$, ensuring the practical error remains close to the ideal error with the given noise. Next, to check whether a bounded-norm linear regression with this $W$ norm bound can still achieve a desired ideal error $\epsilon_{\mathrm{ideal}}^*(W) \le \epsilon \in [0,1)$, and consequently $\epsilon_{\mathrm{prac}}^*(W) \le (\sqrt{\epsilon} + \Delta)^2$, estimate $A_Q(Y:R)$ via destructive SWAP tests and apply Theorem~\ref{thm:necessary} to rule out incapable processors for a specific target $Y$. Alternatively, when assessing multi-target performance, estimate $\chi_Q(Z:R)$ to bound the total learning capacity via Theorem~\ref{thm:qh_bounded_norm_capacity}. This workflow avoids costly classical post-processing and regression training on unsuitable processors.

One promising direction for future work is to investigate whether $A_Q$ and $\chi_Q$ can help establish a connection between the physical properties of quantum dynamics and their learning capacity. 
Previous studies have demonstrated improved learning performance near thermalisation transitions and at boundaries between integrable and chaotic dynamics in specific models~\cite{martinez2021dynamical,kobayashi2026edge}.
Although recent work has provided an initial theory for this phenomenon in specific models \cite{cao2026theory}, a general characterization of the underlying mechanisms remains to be further explored. 
Since these quantities provide complementary geometric characterizations of the readout states and learning capacity, their dependence on Hamiltonian parameters may help explain how the physical properties of the underlying dynamics influence performance.

It is also worth investigating the generality of our framework across different input-encoding and measurement protocols. 
Recent works have demonstrated promising feedback-driven recurrent quantum neural networks with linear regression readouts~\cite{gonon2026feedback,kobayashi2024feedback}, alongside other approaches involving mid-circuit measurements~\cite{yasuda2023quantum,franceschetto2026harnessing,mujal2023time}. 
Our framework could complement these developments by using $A_Q$ and $\chi_Q$ to compare how different protocols affect target-specific alignment and the broader function-representation capacity of quantum temporal processors~\cite{schütte2026expressivityquantumreservoircomputers}. 
Such comparisons may help identify protocols that enhance the learning capacity of desired target functions while keeping the required regression-vector norm, and hence the sensitivity to noise, under control.

Furthermore, we are aware that information-theoretic approaches have recently attracted growing interest in characterizing the capacity and limitations of quantum learning systems, including Fisher-information analyses of temporal prediction~\cite{peng2026task}, Holevo-based descriptions of information storage and scrambling~\cite{keenan2026storagescramblinglossinformation}, thermodynamic constraints on temporal processing~\cite{ding2026thermodynamicsquantumreservoircomputing}, and mutual-information bounds on generalization~\cite{banchi2102generalization}. 
Our work complements these approaches by relating the training-free quantities $A_Q$ and $\chi_Q$ to practical estimation accuracy and total learning capacity in the presence of noise. 
An interesting direction for future work is to investigate whether these quantities can also characterize the memory resources of noisy quantum temporal processors to perform computational tasks.
Although quantum memory advantages at specific computational tasks have been demonstrated~\cite{zhao2026exponentialquantumadvantageprocessing,ambainis19981wayquantumfiniteautomata,ng2026single,ahmed2024prediction}, the conditions for such advantages in noisy physical processors remain poorly understood.
Our framework may help identify processor architectures and tasks that can robustly demonstrate quantum memory advantages.

\medskip
\medskip
\emph{{Acknowledgments.}---} This work is supported by the National Research Foundation through the NRF Investigatorship on Quantum-Enhanced Agents (Grant No. NRF-NRFI09-0010), the NRF AI-for-Science (AI4S) Catalytic Grant NRF-AI4SCT-2025-0005, the Singapore Ministry of Education Tier 1 Grant RT4/23 and RG91/25, and the National Quantum Office, hosted in A*STAR, under its Advanced Quantum Algorithms and Solutions Funding Initiative (S25Q9DA001 and S25Q9DA002) and its Centre for Quantum Technologies Funding Initiative (S24Q2d0009). HJL acknowledges insightful discussions with Zo\"e Holmes, Ximing Wang, Derek Chang, Yuxuan Qu, Juan-Pablo Ortega, Rodrigo Martínez-Peña, Lukas Gonon, Timothée Dao and Ege Yilmaz.
\bibliography{reference}

@misc{lloyd2020quantumembeddingsmachinelearning,
      title={Quantum embeddings for machine learning}, 
      author={Seth Lloyd and Maria Schuld and Aroosa Ijaz and Josh Izaac and Nathan Killoran},
      year={2020},
      eprint={2001.03622},
      archivePrefix={arXiv},
      primaryClass={quant-ph},
      url={https://arxiv.org/abs/2001.03622}, 
}

@article{dambre2012information,
  title={Information processing capacity of dynamical systems},
  author={Dambre, Joni and Verstraeten, David and Schrauwen, Benjamin and Massar, Serge},
  journal={Scientific reports},
  volume={2},
  number={1},
  pages={514},
  year={2012},
  publisher={Nature Publishing Group UK London}
}

@article{cincio2018learning,
  title={Learning the quantum algorithm for state overlap},
  author={Cincio, Lukasz and Suba{\c{s}}{\i}, Yi{\u{g}}it and Sornborger, Andrew T and Coles, Patrick J},
  journal={New Journal of Physics},
  volume={20},
  number={11},
  pages={113022},
  year={2018},
  publisher={IOP Publishing}
}

@misc{coles2011nonnegativediscordstrengthenssubadditivity,
      title={Non-negative discord strengthens the subadditivity of quantum entropy functions}, 
      author={Patrick J. Coles},
      year={2011},
      eprint={1101.1717},
      archivePrefix={arXiv},
      primaryClass={quant-ph},
      url={https://arxiv.org/abs/1101.1717}, 
}

@article{holevo1973bounds,
  title={Bounds for the quantity of information transmitted by a quantum communication channel},
  author={Holevo, Alexander Semenovich},
  journal={Problemy Peredachi Informatsii},
  volume={9},
  number={3},
  pages={3--11},
  year={1973},
  publisher={Russian Academy of Sciences, Branch of Informatics, Computer Equipment and~…}
}

@article{martinez2021dynamical,
  title={Dynamical phase transitions in quantum reservoir computing},
  author={Mart{\'\i}nez-Pe{\~n}a, Rodrigo and Giorgi, Gian Luca and Nokkala, Johannes and Soriano, Miguel C and Zambrini, Roberta},
  journal={Physical Review Letters},
  volume={127},
  number={10},
  pages={100502},
  year={2021},
  publisher={APS}
}

@article{fujii2017harnessing,
  title={Harnessing disordered-ensemble quantum dynamics for machine learning},
  author={Fujii, Keisuke and Nakajima, Kohei},
  journal={Physical Review Applied},
  volume={8},
  number={2},
  pages={024030},
  year={2017},
  publisher={APS}
}

@inproceedings{ballarin2025memory,
  title={Memory capacity of nonlinear recurrent networks: Is it informative?},
  author={Ballarin, Giovanni and Grigoryeva, Lyudmila and Ortega, Juan-Pablo},
  booktitle={International Conference on Geometric Science of Information},
  pages={53--64},
  year={2025},
  organization={Springer}
}

@article{xiong2025role,
  title={Role of scrambling and noise in temporal information processing with quantum systems},
  author={Xiong, Weijie and Holmes, Zo{\"e} and Angrisani, Armando and Suzuki, Yudai and Chotibut, Thiparat and Thanasilp, Supanut},
  journal={arXiv preprint arXiv:2505.10080},
  year={2025}
}

@article{kobayashi2026edge,
  title={Edge of Many-Body Quantum Chaos in Quantum Reservoir Computing},
  author={Kobayashi, Kaito and Motome, Yukitoshi},
  journal={Physical Review Letters},
  volume={136},
  number={4},
  pages={040602},
  year={2026},
  publisher={APS}
}

@misc{zhao2026exponentialquantumadvantageprocessing,
      title={Exponential quantum advantage in processing massive classical data}, 
      author={Haimeng Zhao and Alexander Zlokapa and Hartmut Neven and Ryan Babbush and John Preskill and Jarrod R. McClean and Hsin-Yuan Huang},
      year={2026},
      eprint={2604.07639},
      archivePrefix={arXiv},
      primaryClass={quant-ph},
      url={https://arxiv.org/abs/2604.07639}, 
}

@article{banchi2102generalization,
  title={Generalization in quantum machine learning: a quantum information perspective (2021)},
  author={Banchi, L and Pereira, J and Pirandola, S},
  journal={arXiv preprint arXiv:2102.08991}
}

@article{hu2023tackling,
  title={Tackling sampling noise in physical systems for machine learning applications: Fundamental limits and eigentasks},
  author={Hu, Fangjun and Angelatos, Gerasimos and Khan, Saeed A and Vives, Marti and T{\"u}reci, Esin and Bello, Leon and Rowlands, Graham E and Ribeill, Guilhem J and T{\"u}reci, Hakan E},
  journal={Physical Review X},
  volume={13},
  number={4},
  pages={041020},
  year={2023},
  publisher={APS}
}

@misc{ambainis19981wayquantumfiniteautomata,
      title={1-way quantum finite automata: strengths, weaknesses and generalizations}, 
      author={A. Ambainis and R. Freivalds},
      year={1998},
      eprint={quant-ph/9802062},
      archivePrefix={arXiv},
      primaryClass={quant-ph},
      url={https://arxiv.org/abs/quant-ph/9802062}, 
}

@misc{ding2026thermodynamicsquantumreservoircomputing,
      title={Thermodynamics of Quantum Reservoir Computing}, 
      author={Lixiang Ding and Xingze Qiu},
      year={2026},
      eprint={2607.02157},
      archivePrefix={arXiv},
      primaryClass={quant-ph},
      url={https://arxiv.org/abs/2607.02157}, 
}

@article{martinez2023quantum,
  title={Quantum reservoir computing in finite dimensions},
  author={Mart{\'\i}nez-Pe{\~n}a, Rodrigo and Ortega, Juan-Pablo},
  journal={Physical Review E},
  volume={107},
  number={3},
  pages={035306},
  year={2023},
  publisher={APS}
}

@misc{keenan2026storagescramblinglossinformation,
      title={Storage, Scrambling, and Loss of Information in the Quantum Reservoir Computing Paradigm}, 
      author={Nathan Keenan and Roberta Zambrini},
      year={2026},
      eprint={2608.07677},
      archivePrefix={arXiv},
      primaryClass={quant-ph},
      url={https://arxiv.org/abs/2608.07677}, 
}

@article{ng2026single,
  title={Single-shot online sequence classification with unbounded quantum memory advantage},
  author={Ng, Keith K and Li, Haochen Jay and Gu, Mile and Thompson, Jayne},
  journal={arXiv preprint arXiv:2608.23669},
  year={2026}
}

@article{cortes2012algorithms,
  title={Algorithms for learning kernels based on centered alignment},
  author={Cortes, Corinna and Mohri, Mehryar and Rostamizadeh, Afshin},
  journal={The Journal of Machine Learning Research},
  volume={13},
  pages={795--828},
  year={2012},
  publisher={JMLR. org}
}

@article{kobayashi2024feedback,
  title={Feedback-driven quantum reservoir computing for time-series analysis},
  author={Kobayashi, Kaito and Fujii, Keisuke and Yamamoto, Naoki},
  journal={PRX quantum},
  volume={5},
  number={4},
  pages={040325},
  year={2024},
  publisher={APS}
}

@inproceedings{gonon2026feedback,
  title={Feedback-driven recurrent quantum neural network universality},
  author={Gonon, Lukas and Mart{\'\i}nez-Pe{\~n}a, Rodrigo and Ortega, Juan-Pablo},
  booktitle={International Conference on Learning Representations},
  volume={2026},
  pages={98886--98913},
  year={2026}
}

@article{yasuda2023quantum,
  title={Quantum reservoir computing with repeated measurements on superconducting devices},
  author={Yasuda, Toshiki and Suzuki, Yudai and Kubota, Tomoyuki and Nakajima, Kohei and Gao, Qi and Zhang, Wenlong and Shimono, Satoshi and Nurdin, Hendra I and Yamamoto, Naoki},
  journal={arXiv preprint arXiv:2310.06706},
  year={2023}
}

@article{franceschetto2026harnessing,
  title={Harnessing quantum backaction for time-series processing},
  author={Franceschetto, Giacomo and P{\l}odzie{\'n}, Marcin and Lewenstein, Maciej and Ac{\'\i}n, Antonio and Mujal, Pere},
  journal={Physical Review X},
  volume={16},
  number={2},
  pages={021002},
  year={2026},
  publisher={APS}
}

@misc{schütte2026expressivityquantumreservoircomputers,
      title={Expressivity of Quantum Reservoir Computers}, 
      author={Nils-Erik Schütte and Niclas Götting and Hauke Müntinga and Meike List and Daniel Brunner and Christopher Gies},
      year={2026},
      eprint={2501.15528},
      archivePrefix={arXiv},
      primaryClass={quant-ph},
      url={https://arxiv.org/abs/2501.15528}, 
}

@article{mujal2023time,
  title={Time-series quantum reservoir computing with weak and projective measurements},
  author={Mujal, Pere and Mart{\'\i}nez-Pe{\~n}a, Rodrigo and Giorgi, Gian Luca and Soriano, Miguel C and Zambrini, Roberta},
  journal={npj Quantum Information},
  volume={9},
  number={1},
  pages={16},
  year={2023},
  publisher={Nature Publishing Group UK London}
}

@ARTICLE{1085649,
  author={Boyd, S. and Chua, L.},
  journal={IEEE Transactions on Circuits and Systems}, 
  title={Fading memory and the problem of approximating nonlinear operators with Volterra series}, 
  year={1985},
  volume={32},
  number={11},
  pages={1150-1161},
  doi={10.1109/TCS.1985.1085649}}

@article{ahmed2024prediction,
  title={Prediction of chaotic dynamics and extreme events: A recurrence-free quantum reservoir computing approach},
  author={Ahmed, Osama and Tennie, Felix and Magri, Luca},
  journal={Physical Review Research},
  volume={6},
  number={4},
  pages={043082},
  year={2024},
  publisher={APS}
}

@article{suzuki2022natural,
  title={Natural quantum reservoir computing for temporal information processing},
  author={Suzuki, Yudai and Gao, Qi and Pradel, Ken C and Yasuoka, Kenji and Yamamoto, Naoki},
  journal={Scientific reports},
  volume={12},
  number={1},
  pages={1353},
  year={2022},
  publisher={Nature Publishing Group UK, London}
}

@article{kubota2023temporal,
  title={Temporal information processing induced by quantum noise},
  author={Kubota, Tomoyuki and Suzuki, Yudai and Kobayashi, Shumpei and Tran, Quoc Hoan and Yamamoto, Naoki and Nakajima, Kohei},
  journal={Physical Review Research},
  volume={5},
  number={2},
  pages={023057},
  year={2023},
  publisher={APS}
}

@article{scala2026towards,
  title={Towards practical quantum neural network diagnostics with neural tangent kernels},
  author={Scala, Francesco and Zoufal, Christa and Gerace, Dario and Tacchino, Francesco},
  journal={npj Quantum Information},
  year={2026},
  publisher={Nature Publishing Group}
}

@article{domingo2023taking,
  title={Taking advantage of noise in quantum reservoir computing},
  author={Domingo, Laia and Carlo, Gabriel and Borondo, Florentino},
  journal={Scientific Reports},
  volume={13},
  number={1},
  pages={8790},
  year={2023},
  publisher={Nature Publishing Group UK, London}
}

@article{palacios2024role,
  title={Role of coherence in many-body quantum reservoir computing},
  author={Palacios, Ana and Mart{\'\i}nez-Pe{\~n}a, Rodrigo and Soriano, Miguel C and Giorgi, Gian Luca and Zambrini, Roberta},
  journal={Communications Physics},
  volume={7},
  number={1},
  pages={369},
  year={2024},
  publisher={Nature Publishing Group UK, London}
}

@article{huang2020predicting,
  title={Predicting many properties of a quantum system from very few measurements},
  author={Huang, Hsin-Yuan and Kueng, Richard and Preskill, John},
  journal={Nature Physics},
  volume={16},
  number={10},
  pages={1050--1057},
  year={2020},
  publisher={Nature Publishing Group UK, London}
}

@article{price2025probabilistic,
  title={Probabilistic weather forecasting with machine learning},
  author={Price, Ilan and Sanchez-Gonzalez, Alvaro and Alet, Ferran and Andersson, Tom R and El-Kadi, Andrew and Masters, Dominic and Ewalds, Timo and Stott, Jacklynn and Mohamed, Shakir and Battaglia, Peter and others},
  journal={Nature},
  volume={637},
  number={8044},
  pages={84--90},
  year={2025},
  publisher={Nature Publishing Group UK, London}
}

@article{bodnar2025foundation,
  title={A foundation model for the Earth system},
  author={Bodnar, Cristian and Bruinsma, Wessel P and Lucic, Ana and Stanley, Megan and Allen, Anna and Brandstetter, Johannes and Garvan, Patrick and Riechert, Maik and Weyn, Jonathan A and Dong, Haiyu and others},
  journal={Nature},
  volume={641},
  number={8065},
  pages={1180--1187},
  year={2025},
  publisher={Nature Publishing Group UK, London}
}

@article{chen2024end,
  title={End-to-end autonomous driving: Challenges and frontiers},
  author={Chen, Li and Wu, Penghao and Chitta, Kashyap and Jaeger, Bernhard and Geiger, Andreas and Li, Hongyang},
  journal={IEEE Transactions on Pattern Analysis and Machine Intelligence},
  volume={46},
  number={12},
  pages={10164--10183},
  year={2024},
  publisher={IEEE}
}

@article{sannia2024dissipation,
  title={Dissipation as a resource for quantum reservoir computing},
  author={Sannia, Antonio and Mart{\'\i}nez-Pe{\~n}a, Rodrigo and Soriano, Miguel C and Giorgi, Gian Luca and Zambrini, Roberta},
  journal={Quantum},
  volume={8},
  pages={1291},
  year={2024},
  publisher={Verein zur F{\"o}rderung des Open Access Publizierens in den Quantenwissenschaften}
}

@article{li2026quantum,
  title={Quantum reservoir computing for predicting and characterizing chaotic maps},
  author={Li, Qingyu and Mukhopadhyay, Chiranjib and Minati, Ludovico and Bayat, Abolfazl},
  journal={Physical Review Research},
  volume={8},
  number={1},
  pages={013304},
  year={2026},
  publisher={APS}
}

@article{gonon2025reservoir,
  title={Reservoir kernels and Volterra series},
  author={Gonon, Lukas and Grigoryeva, Lyudmila and Ortega, Juan-Pablo},
  journal={IEEE Transactions on Neural Networks and Learning Systems},
  year={2025},
  publisher={IEEE}
}

@article{gonon2020memory,
  title={Memory and forecasting capacities of nonlinear recurrent networks},
  author={Gonon, Lukas and Grigoryeva, Lyudmila and Ortega, Juan-Pablo},
  journal={Physica D: Nonlinear Phenomena},
  volume={414},
  pages={132721},
  year={2020},
  publisher={Elsevier}
}

@article{chen2020temporal,
  title={Temporal information processing on noisy quantum computers},
  author={Chen, Jiayin and Nurdin, Hendra I and Yamamoto, Naoki},
  journal={Physical Review Applied},
  volume={14},
  number={2},
  pages={024065},
  year={2020},
  publisher={APS}
}

@article{chen2019learning,
  title={Learning nonlinear input--output maps with dissipative quantum systems},
  author={Chen, Jiayin and Nurdin, Hendra I},
  journal={Quantum Information Processing},
  volume={18},
  number={7},
  pages={198},
  year={2019},
  publisher={Springer}
}

@book{scholkopf2001learning,
  title={Learning with kernels: support vector machines, regularization, optimization, and beyond},
  author={Sch{\"o}lkopf, Bernhard and Smola, Alexander J},
  year={2001},
  publisher={the MIT Press}
}

@article{peng2026task,
  title={Task-Resolved Fisher Spectroscopy for Quantum Reservoir Computing},
  author={Peng, Yang},
  journal={arXiv preprint arXiv:2609.29570},
  year={2026}
}

@article{cao2026theory,
  title={Theory of the Edge-of-Chaos Advantage in Quantum Reservoir Computing},
  author={Cao, Shuaifan and Xia, Wei and Li, Xiaopeng},
  journal={arXiv preprint arXiv:2610.05213},
  year={2026}
}
\clearpage
\onecolumngrid
\appendix

\addtocontents{toc}{\protect\StartAppendixEntries}
\AppendixTableOfContents

\bigskip
\newpage
\section{Noise on Features and Perturbation Vector}\label{app:noise_on_features}

Generally, the effect of noise on the observable expectation, arising from sources such as imperfect state preparation, evolution or measurement, or finite-shot sampling, can be written as an additive perturbation vector shown as:
\begin{prop}[Additive feature-perturbation decomposition under general circuit and sampling noise]
\label{prop:noise_decomposition}
Let $X_{1:k} = (X_1, \dots, X_k)$ be an input history processed by a quantum temporal processor on a Hilbert space $\mathcal{H}_S$ with readout subsystem $R$ of dimension $d_R$. Let $\{P_j\}_{j=0}^{d_R^2-1}$ be an operator basis on $\mathcal{H}_R$ (with $P_0 = \mathbb{I}_R$). 

\begin{enumerate}
    \item \textbf{Ideal vs.\ Noisy State Evolution:} Let $\rho_0$ and $\hat{\rho}_0$ denote the ideal and noisy initial states on $\mathcal{H}_S$, respectively. At each time step $t \in \{1, \dots, k\}$, let $\mathcal{E}_{X_t}^{(t)}$ be the ideal input-dependent CPTP state-update map, and let $\mathcal{N}^{(t)}$ be a CPTP noise channel acting after $\mathcal{E}_{X_t}^{(t)}$, such that the noisy internal state updates via
    \begin{align}
        \hat{\rho}_t &= (\mathcal{N}^{(t)} \circ \mathcal{E}_{X_t}^{(t)})(\hat{\rho}_{t-1}), \\
        \hat{\rho}_{R|X_{1:k}} &= \operatorname{Tr}_{S \setminus R}\!\left[ (\mathcal{N}^{(k)} \circ \mathcal{E}_{X_k}^{(k)} \circ \cdots \circ \mathcal{N}^{(1)} \circ \mathcal{E}_{X_1}^{(1)})(\hat{\rho}_0) \right],
    \end{align}
    while the ideal readout state is $\rho_{R|X_{1:k}} = \operatorname{Tr}_{S \setminus R}\!\left[ (\mathcal{E}_{X_k}^{(k)} \circ \cdots \circ \mathcal{E}_{X_1}^{(1)})(\rho_0) \right]$.

    \item \textbf{Ideal vs.\ Imperfect Observables:} Let $\mathcal{F} = \{O_i\}_{i=1}^{N_{\mathrm{obs}}}$ be the ideal target observables, and let $\hat{\mathcal{F}} = \{\hat{O}_i\}_{i=1}^{N_{\mathrm{obs}}}$ be the effective noisy observables actually implemented due to measurement imperfections, expanded in $\{P_j\}$ as
    \begin{align}
        O_i &= \sum_{j} a_{ij} P_j, \qquad \hat{O}_i = \sum_{j} \hat{a}_{ij} P_j, \qquad i = 1, \dots, N_{\mathrm{obs}}.
    \end{align}

    \item \textbf{Finite-Shot Sampling:} For each $i \in \{1, \dots, N_{\mathrm{obs}}\}$, let the practical feature $\hat{r}_{R|X_{1:k}}^{(i)}$ be obtained from finite-shot measurements of $\hat{O}_i$ on $\hat{\rho}_{R|X_{1:k}}$ with statistical sampling fluctuation $\zeta_{\mathrm{shot}}^{(i)} := \hat{r}_{R|X_{1:k}}^{(i)} - \operatorname{Tr}(\hat{O}_i \hat{\rho}_{R|X_{1:k}})$.
\end{enumerate}

Define the state perturbation operator $\Delta\rho_{R|X_{1:k}} := \hat{\rho}_{R|X_{1:k}} - \rho_{R|X_{1:k}}$ and the observable perturbation operators $\Delta O_i := \hat{O}_i - O_i = \sum_j (\hat{a}_{ij} - a_{ij}) P_j$. Then the practical feature vector $\hat{\mathbf{r}}_{R|X_{1:k}} = (\hat{r}_{R|X_{1:k}}^{(1)}, \dots, \hat{r}_{R|X_{1:k}}^{(N_{\mathrm{obs}})})^T$ admits the exact additive perturbation representation
\begin{equation}
\hat{\mathbf{r}}_{R|X_{1:k}} = \mathbf{r}_{R|X_{1:k}} + \bm \zeta, \qquad \bm \zeta = \bm \zeta_{\mathrm{sys}}(X_{1:k}) + \bm \zeta_{\mathrm{shot}},
\end{equation}
where each component of the systematic hardware perturbation $\bm \zeta_{\mathrm{sys}}(X_{1:k})$ is given by
\begin{align} \zeta_{\mathrm{sys}}^{(i)}(X_{1:k}) &= \operatorname{Tr}(\hat{O}_i \hat{\rho}_{R|X_{1:k}}) - \operatorname{Tr}(O_i \rho_{R|X_{1:k}}) \nonumber \\
    &= \underbrace{\operatorname{Tr}(O_i \Delta\rho_{R|X_{1:k}})}_{\text{circuit \& prep.\ noise}} + \underbrace{\operatorname{Tr}(\Delta O_i \rho_{R|X_{1:k}})}_{\text{measurement bias}} + \underbrace{\operatorname{Tr}(\Delta O_i \Delta\rho_{R|X_{1:k}})}_{\text{cross-noise interaction}} \\
    &= \sum_{j} a_{ij} \operatorname{Tr}(P_j \Delta\rho_{R|X_{1:k}}) + \sum_{j} (\hat{a}_{ij} - a_{ij}) \operatorname{Tr}(P_j \hat{\rho}_{R|X_{1:k}}).
\end{align}
Moreover, if the basis operators satisfy $\max_j \|P_j\|_{\infty} \le 1$, then for all input histories $X_{1:k}$,
\begin{equation}
    \left| \zeta_{\mathrm{sys}}^{(i)}(X_{1:k})\right| \le \|O_i\|_{\infty} \|\hat{\rho}_{R|X_{1:k}} - \rho_{R|X_{1:k}}\|_1 + \sum_j |\hat{a}_{ij} - a_{ij}|.
\end{equation}
\end{prop}

\begin{proof}
For each observable index $i \in \{1, \dots, N_{\mathrm{obs}}\}$, the exact expectation value of the imperfect observable $\hat{O}_i$ on the noisy readout state $\hat{\rho}_{R|X_{1:k}}$ is $\operatorname{Tr}(\hat{O}_i \hat{\rho}_{R|X_{1:k}})$. Adding and subtracting $\operatorname{Tr}(\hat{O}_i \hat{\rho}_{R|X_{1:k}})$ to the experimentally estimated feature $\hat{r}_{R|X_{1:k}}^{(i)}$ yields
\begin{align}
    \hat{r}_{R|X_{1:k}}^{(i)} &= \operatorname{Tr}(O_i \rho_{R|X_{1:k}}) + \left[ \operatorname{Tr}(\hat{O}_i \hat{\rho}_{R|X_{1:k}}) - \operatorname{Tr}(O_i \rho_{R|X_{1:k}}) \right] + \left[ \hat{r}_{R|X_{1:k}}^{(i)} - \operatorname{Tr}(\hat{O}_i \hat{\rho}_{R|X_{1:k}}) \right] \nonumber \\
    &= r_{R|X_{1:k}}^{(i)} + \zeta_{\mathrm{sys}}^{(i)}(X_{1:k}) + \zeta_{\mathrm{shot}}^{(i)}.
\end{align}

To expand the systematic term $\zeta_{\mathrm{sys}}^{(i)}(X_{1:k})$, substitute $\hat{\rho}_{R|X_{1:k}} = \rho_{R|X_{1:k}} + \Delta\rho_{R|X_{1:k}}$ and $\hat{O}_i = O_i + \Delta O_i$ into $\operatorname{Tr}(\hat{O}_i \hat{\rho}_{R|X_{1:k}})$. By linearity of the trace,
\begin{align}
    \operatorname{Tr}(\hat{O}_i \hat{\rho}_{R|X_{1:k}}) &= \operatorname{Tr}\!\left[(O_i + \Delta O_i)(\rho_{R|X_{1:k}} + \Delta\rho_{R|X_{1:k}})\right] \nonumber \\
    &= \operatorname{Tr}(O_i \rho_{R|X_{1:k}}) + \operatorname{Tr}(O_i \Delta\rho_{R|X_{1:k}}) + \operatorname{Tr}(\Delta O_i \rho_{R|X_{1:k}}) + \operatorname{Tr}(\Delta O_i \Delta\rho_{R|X_{1:k}}).
\end{align}
Subtracting $\operatorname{Tr}(O_i \rho_{R|X_{1:k}})$ gives the three-term operator decomposition. Equivalently, grouping the last two terms via $\rho_{R|X_{1:k}} + \Delta\rho_{R|X_{1:k}} = \hat{\rho}_{R|X_{1:k}}$ and substituting the basis expansions $O_i = \sum_j a_{ij} P_j$ and $\Delta O_i = \sum_j (\hat{a}_{ij} - a_{ij}) P_j$ yields
\begin{align}
    \operatorname{Tr}(\hat{O}_i \hat{\rho}_{R|X_{1:k}}) - \operatorname{Tr}(O_i \rho_{R|X_{1:k}}) &= \operatorname{Tr}(O_i \Delta\rho_{R|X_{1:k}}) + \operatorname{Tr}(\Delta O_i \hat{\rho}_{R|X_{1:k}}) \nonumber \\
    &= \sum_{j} a_{ij} \operatorname{Tr}(P_j \Delta\rho_{R|X_{1:k}}) + \sum_{j} (\hat{a}_{ij} - a_{ij}) \operatorname{Tr}(P_j \hat{\rho}_{R|X_{1:k}}).
\end{align}

Finally, we bound the magnitude of the systematic perturbation $\zeta_{\mathrm{sys}}^{(i)}(X_{1:k})$. Starting from the decomposition
\begin{equation}
    \zeta_{\mathrm{sys}}^{(i)}(X_{1:k}) = \operatorname{Tr}(O_i \Delta\rho_{R|X_{1:k}}) + \operatorname{Tr}(\Delta O_i \hat{\rho}_{R|X_{1:k}}),
\end{equation}
we first apply the standard triangle inequality for real scalars ($|x + y| \le |x| + |y|$) to obtain
\begin{equation}
    \left|\zeta_{\mathrm{sys}}^{(i)}(X_{1:k})\right| = \left|\operatorname{Tr}(O_i \Delta\rho_{R|X_{1:k}}) + \operatorname{Tr}(\Delta O_i \hat{\rho}_{R|X_{1:k}})\right| \le \left|\operatorname{Tr}(O_i \Delta\rho_{R|X_{1:k}})\right| + \left|\operatorname{Tr}(\Delta O_i \hat{\rho}_{R|X_{1:k}})\right|.
\end{equation}
Next, recall Hölder's inequality for Schatten $p$-norms on finite-dimensional Hilbert spaces: for any linear operators $A$ and $B$ and conjugate exponents $p, q \in [1, \infty]$ satisfying $\frac{1}{p} + \frac{1}{q} = 1$,
\begin{equation}
    \left|\operatorname{Tr}(A^\dagger B)\right| \le \|A\|_p \|B\|_q.
\end{equation}
Choosing $p = \infty$ (the spectral/operator norm) and $q = 1$ (the trace norm), and noting that $O_i$ and $\Delta O_i$ are Hermitian ($O_i^\dagger = O_i$, $\Delta O_i^\dagger = \Delta O_i$), we apply the $(p=\infty, q=1)$ Hölder inequality to each trace term separately:
\begin{align}
    \left|\operatorname{Tr}(O_i \Delta\rho_{R|X_{1:k}})\right| &\le \|O_i\|_{\infty} \|\Delta\rho_{R|X_{1:k}}\|_1 = \|O_i\|_{\infty} \|\hat{\rho}_{R|X_{1:k}} - \rho_{R|X_{1:k}}\|_1, \\
    \left|\operatorname{Tr}(\Delta O_i \hat{\rho}_{R|X_{1:k}})\right| &\le \|\Delta O_i\|_{\infty} \|\hat{\rho}_{R|X_{1:k}}\|_1.
\end{align}
Since $\hat{\rho}_{R|X_{1:k}}$ is a valid quantum density state (positive semidefinite with unit trace), its trace norm satisfies $\|\hat{\rho}_{R|X_{1:k}}\|_1 = \operatorname{Tr}(\hat{\rho}_{R|X_{1:k}}) = 1$. Furthermore, expanding $\Delta O_i = \sum_j (\hat{a}_{ij} - a_{ij}) P_j$ and applying the triangle inequality of the operator norm $\|\cdot\|_{\infty}$ yields
\begin{align}
    \|\Delta O_i\|_{\infty} &= \left\| \sum_j (\hat{a}_{ij} - a_{ij}) P_j \right\|_{\infty} \nonumber \\
    &\le \sum_j \left\| (\hat{a}_{ij} - a_{ij}) P_j \right\|_{\infty} \nonumber \\
    &= \sum_j |\hat{a}_{ij} - a_{ij}| \|P_j\|_{\infty} \nonumber \\
    &\le \sum_j |\hat{a}_{ij} - a_{ij}|,
\end{align}
where the final step uses the normalization bound $\max_j \|P_j\|_{\infty} \le 1$. Combining these inequalities gives
\begin{align}
    \left|\zeta_{\mathrm{sys}}^{(i)}(X_{1:k})\right| &\le \|O_i\|_{\infty} \|\Delta\rho_{R|X_{1:k}}\|_1 + \|\Delta O_i\|_{\infty} \|\hat{\rho}_{R|X_{1:k}}\|_1 \nonumber \\
    &\le \|O_i\|_{\infty} \|\hat{\rho}_{R|X_{1:k}} - \rho_{R|X_{1:k}}\|_1 + \sum_j |\hat{a}_{ij} - a_{ij}|,
\end{align}
completing the proof.
\end{proof}

\section{Bound for Practical Readout with Noise}
\label{app:noise}
This section establishes rigorous theoretical bounds on the estimation error of linear regression readouts operating under imperfect and noisy hardware conditions. The following proposition quantifies how feature perturbations, arising from systematic hardware imperfections or finite-shot statistical fluctuations, can potentially degrade the target estimation error. It first derives a general worst-case upper bound for arbitrary feature perturbations, demonstrating that the readout's sensitivity to noise is strictly controlled by the regression vector norm constraint $\norm\w\le W$. The analysis then specializes to the case of conditionally unbiased finite-shot sampling noise, proving that the practical error decomposes exactly into the ideal error plus a statistical variance penalty governed by the largest eigenvalue of the average sampling noise covariance matrix. Lastly, we also prove that the discrepancy between the optimal practical error and optimal ideal error is bounded by the regression norm constraint $W$ and the feature perturbation magnitude $\E[\|\bm \zeta\|_2^2]$. 
\begin{prop}[Practical error with general feature perturbations and unbiased sampling]
\label{prop:noise}
Let $X_{1:k}$ be a random input history, let $M=X_{k-\tau+1:k}$ for $1\le\tau\le k$, and let $Y=f(M)$ be a real-valued target with $\E[Y]=0$ and $\E[Y^2]=1$. For a finite number $N_{\mathrm{obs}}\ge1$ of observables, let $\rv\in\R^{N_{\mathrm{obs}}}$ be the ideal feature vector, determined by the input history, with $\E\norm{\rv}_2^2<\infty$. As in Eq.~\eqref{eq:noisy_features}, let the measured features in practice be
\begin{equation}
\hat{\bm r}_{R|X_{1:k}}=\rv+\bm\zeta,\qquad
\bigl(\E\norm{\bm\zeta}_2^2\bigr)^{1/2}<\infty.
\end{equation}
The perturbation $\bm\zeta$ may depend on the input history and need not have zero mean. 

For regression coefficients $w_0\in\R$ and $\w\in\R^{N_{\mathrm{obs}}}$, define
\begin{equation}
\begin{aligned}
\epsilon_{\mathrm{ideal}}(w_0,\w)&:=\E[(Y-w_0-\w^T\rv)^2],\\
\epsilon_{\mathrm{prac}}(w_0,\w)&:=\E[(Y-w_0-\w^T\hat{\bm r}_{R|X_{1:k}})^2].
\end{aligned}
\end{equation}
For a finite regression vector norm constraint $W\ge 0$, define the optimal ideal and practical errors as
\begin{equation}
\eopt:=\min_{w_0\in\R,\,\norm{\w}_2\le W}\epsilon_{\mathrm{ideal}}(w_0,\w),\qquad
\eprac:=\min_{w_0\in\R,\,\norm{\w}_2\le W}\epsilon_{\mathrm{prac}}(w_0,\w).
\end{equation}
Then every fixed readout $(w_0,\w)$ satisfies
\begin{equation}
\epsilon_{\mathrm{prac}}(w_0,\w)\le
\left(\sqrt{\epsilon_{\mathrm{ideal}}(w_0,\w)}+\norm{\w}_2\sqrt{\E\norm{\bm\zeta}_2^2}\right)^2.
\label{eq:noise-fixed}
\end{equation}
Furthermore, for any optimal ideal regression coefficients $(w_0^*,\w^*)\in\argmin_{w_0\in\R,\,\norm{\w}_2\le W}\epsilon_{\mathrm{ideal}}(w_0,\w)$, we have
\begin{equation}
\eprac\le\bigl(\sqrt{\eopt}+\norm{\w^*}_2\sqrt{\E\norm{\bm\zeta}_2^2}\bigr)^2
\le\bigl(\sqrt{\eopt}+W\sqrt{\E\norm{\bm\zeta}_2^2}\bigr)^2.
\label{eq:noise-opt}
\end{equation}

For the special case of finite-shot sampling noise, let $N_{\mathrm{shot}}\ge 1$ be the integer number of shots used to estimate each observable expectation, and assume
\begin{equation}
\begin{aligned}
\E_{\bm\zeta}[\bm\zeta\mid X_{1:k}] &= \bm 0,\\
\Gamma_{ij}(X_{1:k})
&:= N_{\mathrm{shot}}\,
\E_{\bm\zeta}[\zeta_i\zeta_j\mid X_{1:k}],\\
(\Gamma_{\mathrm{avg}})_{ij}
&:= \E_{X_{1:k}}[\Gamma_{ij}(X_{1:k})],
\qquad i,j=1,\ldots,N_{\mathrm{obs}},
\end{aligned}
\label{eq:sampling}
\end{equation}
where $\Gamma(X_{1:k})$ is a positive semidefinite matrix satisfying $\Tr(\Gamma_{\mathrm{avg}})<\infty$. The diagonal entries of $\Gamma(X_{1:k})/N_{\mathrm{shot}}$ are the conditional feature-estimation variances, while its off-diagonal entries capture correlated sampling noise between features. Under Eq.~\eqref{eq:sampling},
\begin{equation}
\begin{gathered}
\epsilon_{\mathrm{prac}}(w_0,\w)-\epsilon_{\mathrm{ideal}}(w_0,\w)
=\frac{\w^T\Gamma_{\mathrm{avg}}\w}{N_{\mathrm{shot}}},\\
\eopt\le\eprac\le\eopt+\frac{\lambda_{\max}(\Gamma_{\mathrm{avg}})W^2}{N_{\mathrm{shot}}},
\end{gathered}
\label{eq:noise-unbiased}
\end{equation}
where $\lambda_{\max}(\Gamma_{\mathrm{avg}})$ denotes the largest eigenvalue of $\Gamma_{\mathrm{avg}}$.
\end{prop}

\begin{proof}
Both the ideal and practical feature vectors have finite second moments; for the practical features, we have
\begin{align}
\E\norm{\hat{\bm r}_{R|X_{1:k}}}_2^2 
&= \E\norm{\rv+\bm\zeta}_2^2 \\
&=\E[\norm\rv_2^2+2\rv^T\bm\zeta + \norm{\bm\zeta}_2^2]\\
&\le \E[\norm\rv_2^2+2\norm\rv_2\norm{\bm\zeta}_2 + \norm{\bm\zeta}_2^2] \\ 
&\le \E[\norm\rv_2^2+\norm\rv_2^2 + \norm{\bm\zeta}_2^2 + \norm{\bm\zeta}_2^2]\\
&= 2\E\norm{\rv}_2^2 + 2\E\norm{\bm\zeta}_2^2 < \infty.
\end{align}
Thus, $\epsilon_{\mathrm{ideal}}(w_0,\w)$ and $\epsilon_{\mathrm{prac}}(w_0,\w)$ are finite for all $(w_0,\w)$. For any fixed $\w\in\R^{N_{\mathrm{obs}}}$, the ideal error is uniquely minimised over $w_0\in\R$ by the optimal intercept 
\begin{align}
    w_0^*&\coloneq \argmin_{w_0} \E[(Y-w_0-\w^T\rv)^2] 
\end{align}
which satisfies
\begin{align}
    \frac{\partial}{\partial w_0} \E[(Y-w_0-\w^T\rv)^2]&= 0 \\
    \E\left[\frac{\partial}{\partial w_0}(Y-w_0-\w^T\rv)^2\right] &= 0 \\
    \E[-2(Y-w_0 - \w^T\rv)] &= 0 \\
    w_0^*
    &= \E[Y-\w^T\rv] \\
    w_0^* &= \E[Y] - \E[\w^T\rv] \\
    w_0^* &= -\E[\w^T\rv]. \label{eq:optimal_w0}
\end{align}
This reduces the objective to the variance
\begin{align}
\min_{w_0\in\R}\epsilon_{\mathrm{ideal}}(w_0,\w) 
= \Var(Y-\w^T\rv),
\end{align}
which is a continuous quadratic function of $\w$. Since the constraint ball $\{\w\in\R^{N_{\mathrm{obs}}}:\norm{\w}_2\le W\}$ is compact in finite dimensions, this reduced objective attains its minimum at some $\w^*$. An identical argument replacing $\rv$ with $\hat{\bm r}_{R|X_{1:k}}$ guarantees the existence of a practical minimiser $(\hat{w}_0^*,\hat{\w}^*)$ attaining $\eprac$.

Next, we derive the general bounds of practical errors with noise-induced perturbations. Define the residual error of the target estimation as $\mathcal{R}_{\mathrm{ideal}} := Y - w_0 - \w^T\rv$. Using $\hat{\bm r}_{R|X_{1:k}}=\rv+\bm\zeta$, the practical residual can be written as
\begin{equation}
\mathcal{R}_{\mathrm{prac}} := Y - w_0 - \w^T\hat{\bm r}_{R|X_{1:k}} = \mathcal{R}_{\mathrm{ideal}} - \w^T\bm\zeta.
\end{equation}
Applying the triangle inequality with respect to the root-mean-square ($L^2$) norm $\norm{Z}_{L^2}:=\bigl(\E[Z^2]\bigr)^{1/2}$, followed by the Cauchy--Schwarz inequality $|\w^T\bm\zeta|\le\norm{\w}_2\norm{\bm\zeta}_2$, we obtain
\begin{equation}
\begin{aligned}
\sqrt{\epsilon_{\mathrm{prac}}(w_0,\w)} 
&= \norm{\mathcal{R}_{\mathrm{ideal}} - \w^T\bm\zeta}_{L^2} \\
&\le \norm{\mathcal{R}_{\mathrm{ideal}}}_{L^2} + \norm{\w^T\bm\zeta}_{L^2} \\
&= \sqrt{\epsilon_{\mathrm{ideal}}(w_0,\w)} + \sqrt{\E[(\w^T\bm\zeta)^2]} \\
&\le \sqrt{\epsilon_{\mathrm{ideal}}(w_0,\w)} + \norm{\w}_2\sqrt{\E\norm{\bm\zeta}_2^2}.
\end{aligned}
\end{equation}
Squaring both sides yields Eq.~\eqref{eq:noise-fixed}. 

To prove Eq.~\eqref{eq:noise-opt}, let $(w_0^*,\w^*)$ be an optimal pair for the ideal problem, so that $\epsilon_{\mathrm{ideal}}(w_0^*,\w^*)=\eopt$ and $\norm{\w^*}_2\le W$. Since $(w_0^*,\w^*)$ is also a feasible point for the practical minimisation problem (though not necessarily its minimiser), we have $\eprac \le \epsilon_{\mathrm{prac}}(w_0^*,\w^*)$. Evaluating Eq.~\eqref{eq:noise-fixed} at $(w_0^*,\w^*)$ therefore gives
\begin{equation}
\eprac \le \epsilon_{\mathrm{prac}}(w_0^*,\w^*) 
\le  \bigl(\sqrt{\eopt}+\norm{\w^*}_2\sqrt{\E\norm{\bm\zeta}_2^2}\bigr)^2 
\le \bigl(\sqrt{\eopt}+W\sqrt{\E\norm{\bm\zeta}_2^2}\bigr)^2.
\end{equation}

Lastly, we prove the practical estimation error bounds in the case of unbiased sampling noise. Now assume the finite-shot sampling conditions in Eq.~\eqref{eq:sampling}. Expanding the squared practical residual gives
\begin{equation}
\epsilon_{\mathrm{prac}}(w_0,\w) 
= \E\bigl[(\mathcal{R}_{\mathrm{ideal}} - \w^T\bm\zeta)^2\bigr] 
= \epsilon_{\mathrm{ideal}}(w_0,\w) - 2\E[\mathcal{R}_{\mathrm{ideal}}\,\w^T\bm\zeta] + \E[(\w^T\bm\zeta)^2].
\label{eq:prac-expansion}
\end{equation}
Since $Y=f(M)$ and $\rv$ are completely determined by the input history $X_{1:k}$ (and the initial state of the quantum temporal processor, which is omitted for brevity), by the law of total expectation and the conditional unbiasedness $\E_{\bm\zeta}[\bm\zeta\mid X_{1:k}]=\bm 0$, the cross term vanishes:
\begin{equation}
\E[\mathcal{R}_{\mathrm{ideal}}\,\w^T\bm\zeta] 
= \E_{X_{1:k}}\!\Bigl[\mathcal{R}_{\mathrm{ideal}}\,\w^T\E_{\bm\zeta}[\bm\zeta\mid X_{1:k}]\Bigr] 
= 0.
\end{equation}
For the quadratic noise term in Eq.~\eqref{eq:prac-expansion}, conditioning on $X_{1:k}$ yields
\begin{equation}
\E[(\w^T\bm\zeta)^2] 
= \E_{X_{1:k}}\!\Bigl[\w^T\E_{\bm\zeta}[\bm\zeta\bm\zeta^T\mid X_{1:k}]\w\Bigr] 
= \E_{X_{1:k}}\!\left[\frac{\w^T\Gamma(X_{1:k})\w}{N_{\mathrm{shot}}}\right] 
= \frac{\w^T\Gamma_{\mathrm{avg}}\w}{N_{\mathrm{shot}}}.
\end{equation}
Substituting these two expressions into Eq.~\eqref{eq:prac-expansion} establishes the exact identity
\begin{equation}
\epsilon_{\mathrm{prac}}(w_0,\w) 
= \epsilon_{\mathrm{ideal}}(w_0,\w) + \frac{\w^T\Gamma_{\mathrm{avg}}\w}{N_{\mathrm{shot}}}.
\label{eq:exact-unbiased-decomp}
\end{equation}

Finally, because $\Gamma(X_{1:k})\succeq 0$, its expectation $\Gamma_{\mathrm{avg}}$ is also positive semidefinite, implying $\w^T\Gamma_{\mathrm{avg}}\w\ge 0$ for all $\w\in\R^{N_{\mathrm{obs}}}$. Consequently, $\epsilon_{\mathrm{prac}}(w_0,\w)\ge \epsilon_{\mathrm{ideal}}(w_0,\w)$ pointwise, and minimising over $w_0\in\R$ and $\norm{\w}_2\le W$ yields $\eprac\ge\eopt$. For the upper bound, evaluating Eq.~\eqref{eq:exact-unbiased-decomp} at an ideal minimiser $(w_0^*,\w^*)$ and using the Rayleigh quotient bound $\w^{*T}\Gamma_{\mathrm{avg}}\w^*\le \lambda_{\max}(\Gamma_{\mathrm{avg}})\norm{\w^*}_2^2$ gives
\begin{equation}
\eprac \le \epsilon_{\mathrm{prac}}(w_0^*,\w^*) 
= \eopt + \frac{\w^{*T}\Gamma_{\mathrm{avg}}\w^*}{N_{\mathrm{shot}}} 
\le \eopt + \frac{\lambda_{\max}(\Gamma_{\mathrm{avg}})\norm{\w^*}_2^2}{N_{\mathrm{shot}}} 
\le \eopt + \frac{\lambda_{\max}(\Gamma_{\mathrm{avg}})W^2}{N_{\mathrm{shot}}}.
\end{equation}
This completes the proof of Eq.~\eqref{eq:noise-unbiased}.
\end{proof}

Next, we prove that the discrepancy between the optimal practical estimation error and the optimal ideal estimation error is bounded. The optimization is carried out independently for the practical and ideal settings. 
\begin{prop}[Stability of the optimal error under feature perturbations]
\label{prop:optimal_error_stability}
Under the general feature-perturbation assumptions of Proposition~\ref{prop:noise},
let
\begin{equation}
    \hat{\bm r}_{R|X_{1:k}}
    = \bm r_{R|X_{1:k}}+\bm\zeta,
    \qquad \sqrt{\E[\|\bm\zeta\|_2^2]} < \infty.
\end{equation}
For any finite $W\ge 0$, let $\epsilon_{\mathrm{ideal}}^*(W)$ and
$\epsilon_{\mathrm{prac}}^*(W)$ denote the ideal and practical
population mean-squared errors, respectively, each minimized
independently over the same feasible set
$w_0\in\mathbb R$ and $\|\mathbf w\|_2\le W$.
Then
\begin{equation}
\label{eq:optimal_error_stability}
    \left|
        \sqrt{\epsilon_{\mathrm{prac}}^*(W)}
        -\sqrt{\epsilon_{\mathrm{ideal}}^*(W)}
    \right|
    \le W\sqrt{\E[\|\bm\zeta\|_2^2]}.
\end{equation}
The optimal regression coefficients need not coincide, and the
perturbation need not be unbiased or independent of the input history.
\end{prop}

\begin{proof}
Write $\eta:=\sqrt{\E[\|\bm\zeta\|_2^2]}$.
For any fixed feasible readout $(w_0,\mathbf w)$, define
\begin{equation}
    \mathcal{R}_{\mathrm{ideal}}
    := Y-w_0-\mathbf w^T\bm r_{R|X_{1:k}},
    \qquad
    \mathcal{R}_{\mathrm{prac}}
    := \mathcal{R}_{\mathrm{ideal}}-\mathbf w^T\bm\zeta.
\end{equation}
The reverse triangle inequality for
$\|Z\|_{L^2}:=\sqrt{\E[Z^2]}$, followed by the
Cauchy--Schwarz inequality, gives
\begin{align}
    \left|
        \sqrt{\epsilon_{\mathrm{prac}}(w_0,\mathbf w)}
        -\sqrt{\epsilon_{\mathrm{ideal}}(w_0,\mathbf w)}
    \right|&= |\|\mathcal{R}_{\mathrm{prac}}\|_{L^2} - \|\mathcal{R}_{\mathrm{ideal}}\|_{L^2}|
    \\&\le
        \|\mathcal{R}_{\mathrm{prac}}
        -\mathcal{R}_{\mathrm{ideal}}\|_{L^2} \\
    &\le \|\mathbf w^T\bm\zeta\|_{L^2} \\
    &\le \|\mathbf w\|_2\,\eta
    \le W\eta.
\end{align}

Let $(w_{0}^*,\mathbf w^*)$ and
$(\hat{w}_{0}^*, \hat{\mathbf w}^*)$ be optimal
readouts for the ideal and practical estimation, respectively.
These coefficient pairs may differ, but both satisfy the same
norm constraint $\|\w\|_2 \le W$.

Evaluating the practical error at the ideal optimizer yields
\begin{align}
    \sqrt{\epsilon_{\mathrm{prac}}^*(W)}
    &\le
    \sqrt{\epsilon_{\mathrm{prac}}
        (w_{0}^*,\mathbf w^*)} \\
    &\le
    \sqrt{\epsilon_{\mathrm{ideal}}
        (w_{0}^*,\mathbf w^*)}
    +W\eta \\
    &= \sqrt{\epsilon_{\mathrm{ideal}}^*(W)}+W\eta.
\end{align}
Conversely, evaluating the ideal error at the practical optimizer
gives
\begin{align}
    \sqrt{\epsilon_{\mathrm{ideal}}^*(W)}
    &\le
    \sqrt{\epsilon_{\mathrm{ideal}}
        (\hat{w}_{0}^*, \hat{\mathbf w}^*)} \\
    &\le
    \sqrt{\epsilon_{\mathrm{prac}}
        (\hat{w}_{0}^*, \hat{\mathbf w}^*)}
    +W\eta \\
    &= \sqrt{\epsilon_{\mathrm{prac}}^*(W)}+W\eta.
\end{align}
In each chain, the first inequality follows from optimality,
while the second applies the same
non-negative term $W\eta$ on both sides.
Combining the two chains establishes
\begin{equation}
    \left|
        \sqrt{\epsilon_{\mathrm{prac}}^*(W)}
        -\sqrt{\epsilon_{\mathrm{ideal}}^*(W)}
    \right|
    \le W\eta
    = W\sqrt{\E[\|\bm\zeta\|_2^2]}
\end{equation}
which completes the proof.
\end{proof}
\section{Target--state Alignment and Learning Bounds}\label{app:alignment}
This section provides the full proofs for the single-target learning bounds presented in Sec.~\ref{sec:target_state_alignment} of the main text. Our objective is to relate the intrinsic geometry of the quantum readout states, captured by the target-state alignment $A_Q(Y:R)$, to the optimal estimation error $\epsilon_{\mathrm{ideal}}^*(W)$ achievable by a linear regression readout under a norm constraint $\|\w\|_2 \le W$. We begin by establishing the absolute theoretical limits of this alignment.

\begin{prop}[Bounds on target-state alignment]
\label{prop:alignment_bounds}
Let $Y$ be a real-valued target jointly distributed with $X_{1:k}$,
satisfying $\E[Y]=0$ and $\E[Y^2]=1$.
Let $\rho_{R|X_{1:k}}$ be density states on a
finite-dimensional readout system $R$, and let
$\bar{\rho}_R := \E[\rho_{R|X_{1:k}}]$.
Then the target-state alignment satisfies
\begin{equation}
    0 \le
    A_Q(Y:R)
    := \left\|
        \E\!\left[
            Y\bigl(\rho_{R|X_{1:k}}-\bar{\rho}_R\bigr)
        \right]
    \right\|_{\mathrm{HS}}^2
    \le \frac{1}{2}.
\end{equation}
\end{prop}
\begin{proof}
    By definition of $A_Q(Y:R)$ (Def \ref{def: target-state-alignment}), and using the standardization of the target ($\E[Y] = 0, \E[Y^2] = 1$),
    \begin{align}
        A_Q(Y:R) &\coloneq \|\E[Y(\rho_{R|X_{1:k}} - \bar{\rho}_R)]\|_{\mathrm{HS}}^2 \\
        &= \Tr\left[(\E[Y\rho_{R|X_{1:k}}] - \E [Y]\bar{\rho}_R)^2\right] \\
        &= \Tr\left[(\E[Y\rho_{R|X_{1:k}}])^2\right].
    \end{align}
    Since $\rho_{R|X_{1:k}}$ is a density matrix, $\E[Y\rho_{R|X_{1:k}}]$ is Hermitian. Furthermore, $\E[Y\rho_{R|X_{1:k}}]$ is traceless because $\Tr(\E[Y\rho_{R|X_{1:k}}]) = \E[Y \Tr(\rho_{R|X_{1:k}})] = \E[Y] = 0$. 

    For any traceless Hermitian matrix, the sum of its positive eigenvalues equals the sum of the absolute values of its negative eigenvalues; let this sum be $\kappa$. Its trace norm equals to the sum of the absolute values of its eigenvalues and is therefore $\|\E[Y\rho_{R|X_{1:k}}]\|_1 = 2\kappa$, and its Hilbert-Schmidt norm squared is  bounded by $\Tr(\E[Y\rho_{R|X_{1:k}}]^2) \le \kappa^2 + \kappa^2 = 2\kappa^2 = \frac{1}{2}\|\E[Y\rho_{R|X_{1:k}}\|_1^2$. 

    Applying this bound, followed by the triangle inequality  on the trace norm, we obtain:
    \begin{align}
        A_Q(Y:R) = \Tr(\E[Y\rho_{R|X_{1:k}}]^2) &\le \frac{1}{2} \|\E[Y\rho_{R|X_{1:k}}]\|_1^2 \\
        &\le \frac{1}{2} \left( \E \left[ |Y| \|\rho_{R|X_{1:k}}\|_1 \right] \right)^2.
    \end{align}
    Because every $\rho_{R|X_{1:k}}$ is a density matrix, $\|\rho_{R|X_{1:k}}\|_1 = 1$. Applying Cauchy-Schwarz to the random variable $|Y|$ gives $(\E[|Y|])^2 \le \E[|Y|^2] = \E[Y^2]$. Continuing the bound:
    \begin{align}
        A_Q(Y:R) &\le \frac{1}{2} (\E[|Y|])^2 \\
        &\le \frac{1}{2} \E[Y^2] \\
        &= \frac{1}{2}.
    \end{align}
    Because $A_Q(Y:R)$ is a squared norm, it is inherently non-negative, which establishes $0 \le A_Q(Y:R) \le \frac{1}{2}$.
\end{proof}

We next prove Lemma~\ref{lem:alginment_cy_relation}, which shows that $\AQ(Y:R)$ is directly proportional to the squared Euclidean norm of the target--feature covariance vector $\cy$ defined in Eq.~\eqref{eq:defintions_cy_sigma} over a tomographically complete observable basis.
\begin{lemma}[Relation of Target-state Alignment and Geometric Covariance]
\label{lem:alginment_cy_relation}
Let $X_{1:k}$ be a random input history and let $Y=f(M)$, where $M=X_{k-\tau+1:k}$ and $1\le\tau\le k$, be a real-valued target satisfying $\E[Y]=0$ and $\E[Y^2]=1$. Let $\state$ be a $d_R$-dimensional readout density state.

For fixed Hermitian observables $\{O_i\}_{i=1}^{N_{\mathrm{obs}}}$,
define the ideal features and their population moments by
\begin{equation}
(\rv)_i:=\Tr(O_i\state),\qquad
\rav:=\E[\rv],\qquad
\meanstate:=\E[\state], \label{eq:definitions_features}
\end{equation}
\begin{equation}
\cy:=\E\!\left[Y(\rv-\rav)\right],\qquad
\Sigma:=\E\!\left[(\rv-\rav)(\rv-\rav)^T\right]. \label{eq:defintions_cy_sigma}
\end{equation}
Here $\cy$ is the covariance of each feature with the target, $\Sigma$ is the feature covariance matrix, and all expectations are over the input-history distribution $X_{1:k}$.

Define the target--state alignment by
\begin{equation}
\AQ(Y:R)
:=\norm{\E\!\left[Y(\state-\meanstate)\right]}_{\HS}^2,
\end{equation}
where $\norm{\cdot}_{\HS}$ is the Hilbert--Schmidt norm.
If the observables form a complete basis of the traceless Hermitian matrices, with
\begin{equation}
N_{\mathrm{obs}}=d_R^2-1,\qquad
\Tr(O_i)=0,\qquad
\Tr(O_iO_j)=d_R\delta_{ij},
\end{equation}
then
\begin{equation}
\begin{aligned}
\norm{\cy}_2^2&=d_R\AQ(Y:R).
\end{aligned}
\label{eq:alignment}
\end{equation}
\end{lemma}

\begin{proof}
Let $\E\left[Y(\state-\meanstate)\right]$ be denoted by
\begin{equation}
A:=\E\left[Y(\state-\meanstate)\right].
\end{equation}
Since both
$\state$ and $\meanstate$ have trace one, $A$ is Hermitian and traceless. 
For a tomographically complete observable basis $\{O_i\}_{i=1}^{d_R^2-1}$, write $A=\sum_i a_iO_i$.
Taking the trace against $O_j$ gives
$\Tr(O_jA)=d_Ra_j$. Hence
\begin{equation}
A=\frac{1}{d_R}\sum_{i=1}^{d_R^2-1}\Tr(O_iA)O_i,
\qquad
\norm{A}_{\HS}^2 = \Tr[AA^{\dagger}]
=\frac{1}{d_R}\sum_{i=1}^{d_R^2-1}\Tr(O_iA)^2.
\label{eq:expansion}
\end{equation}
By the definitions of Eqs.~\eqref{eq:definitions_features} and \eqref{eq:defintions_cy_sigma},
\begin{equation}
\Tr(O_iA)
=\E\!\left[Y\Tr\!\left(O_i(\state-\meanstate)\right)\right]
=(\cy)_i.
\end{equation}
Substituting into Eq~\eqref{eq:expansion} proves
$\norm{\cy}_2^2=d_R\AQ(Y:R)$.
\end{proof}
Having established the exact correspondence between the target--state alignment $\AQ(Y:R)$ and the target--feature covariance norm $\norm{\cy}_2$ in Lemma \ref{lem:alginment_cy_relation}, we now apply this geometric identity to learning bounds on linear regression performance. The following theorem lower-bounds the ideal estimation error in terms of $\AQ(Y:R)$ and the regression norm constraint $W$. This gives a rigorous necessary condition for learning capacity: if a quantum temporal processor's alignment falls below a critical threshold, no linear regression with norm bound $W$ can achieve the desired estimation error $\epsilon$.
\necessary*
\begin{proof}
From Lemma~\ref{lem:alginment_cy_relation}, we have
\begin{equation}
A_Q(Y:R)
=\norm{A}_{\HS}^2
=\frac{1}{d_R}\sum_{i=1}^{d_R^2-1}(\cy)_i^2
=\frac{\norm{\cy}_2^2}{d_R}.
\end{equation}

Now fix any coefficients $w_0\in\R$ and
$\w\in\R^{d_R^2-1}$ satisfying $\norm{\w}_2\le W$,
and denote their residual error of the target estimation by
\begin{equation}
\mathcal{R}_{\mathrm{ideal}}:=Y-w_0-\w^T\rv.
\end{equation}
All quantities below have finite second moments because the
observables are fixed finite-dimensional matrices and
$\E[Y^2]=1$. Together with $\E[Y]=0$, we obtain
\begin{equation}
\E[Y\mathcal{R}_{\mathrm{ideal}}]
=\E[Y^2]-w_0\E[Y]-\w^T\E[Y\rv]
=1-\w^T\cy.
\end{equation}
The Cauchy--Schwarz inequality therefore implies
\begin{equation}
|1-\w^T\cy|
=|\E[Y\mathcal{R}_{\mathrm{ideal}}]|
\le \sqrt{\E[Y^2]\E[\mathcal{R}_{\mathrm{ideal}}^2]}
=\sqrt{\epsilon_{\mathrm{ideal}}(w_0,\w)}.
\end{equation}
Applying the same inequality to the vectors $\w$ and $\cy$, together with Lemma \ref{lem:alginment_cy_relation}, 
then yields
\begin{equation}
\begin{aligned}
\sqrt{\epsilon_{\mathrm{ideal}}(w_0,\w)}
&\ge |1-\w^T\cy|\\
&\ge 1-\w^T\cy\\
&\ge 1-\norm{\w}_2\norm{\cy}_2\\
&\ge 1-W\sqrt{d_RA_Q(Y:R)}.
\end{aligned}
\end{equation}
The left-hand side is always nonnegative. Hence
\begin{equation}
\sqrt{\epsilon_{\mathrm{ideal}}(w_0,\w)}
\ge
\max\left\{0,\,1-W\sqrt{d_RA_Q(Y:R)}\right\}.
\end{equation}
Both sides are nonnegative, so squaring preserves the inequality.
Since this bound holds for every feasible readout with any $(w_0, \w)$, minimising
over $w_0$ and $\w$ with $\norm\w \le W$ proves Eq.~\eqref{eq:necessary-risk}.

Finally, suppose that
$\epsilon_{\mathrm{ideal}}^*(W)\le\epsilon$ for
$0\le\epsilon<1$. By Eq.~\eqref{eq:necessary-risk},
\begin{equation}
\max\left\{0,\,1-W\sqrt{d_RA_Q(Y:R)}\right\}
\le\sqrt{\epsilon}.
\end{equation}
In particular,
\begin{equation}
W\sqrt{d_RA_Q(Y:R)}\ge1-\sqrt{\epsilon}.
\end{equation}
Because $W>0$ and $1-\sqrt{\epsilon}>0$, dividing by $W$
and squaring gives
\begin{equation}
A_Q(Y:R)\ge
\frac{(1-\sqrt{\epsilon})^2}{d_RW^2},
\end{equation}
which is Eq.~\eqref{eq:necessary-alignment}.
\end{proof}

While Theorem~\ref{thm:necessary} establishes a necessary alignment threshold to rule out incapable processors, a large target--state alignment alone does not guarantee low estimation error. To provide a rigorous certificate of learning capacity without explicit model training, the following theorem incorporates an upper bound $\lambda_{\max}(\Sigma) \le \Lambda$ on the largest eigenvalue of the feature covariance matrix. By constructing an explicit regression vector aligned with $\cy$, we derive an upper bound on the constrained ideal error $\epsilon_{\mathrm{ideal}}^*(W)$ and establish sufficient alignment conditions for accurate and robust estimation.

\sufficient*
\begin{proof}
By Eq.~\ref{eq:optimal_w0}, the optimal intercept for a given linear regression vector $\w$ is
$w_0=-\w^T\rav$. This gives
\begin{equation}\label{eq:ideal_error_decomp}
\epsilon_{\mathrm{ideal}}(-\w^T\rav,\w)
=1-2\w^T\cy+\w^T\Sigma\w, 
\end{equation}
where $\cy$ and $\Sigma$ are target-feature covariance vector and feature vector covariance matrix defined in Eq.~\eqref{eq:defintions_cy_sigma}. 

Since $\Sigma$ is a covariance matrix whose largest eigenvalue is bounded by
$\lambda_{\max}(\Sigma)\le\Lambda$, we have
\begin{equation}
\w^T\Sigma\w\le\Lambda\norm{\w}_2^2
\qquad\text{for every }\w.
\end{equation}

If $\norm{\cy}_2 = 0$, then $\xi = 0$ and choosing $\w = \bm 0$ trivially yields $\epsilon_{\mathrm{ideal}}^*(W) \le 1$, matching Eq.~\eqref{eq:sufficient-risk}. For $\norm{\cy}_2 > 0$, consider the feasible regression vector $\w = \xi \cy / \norm{\cy}_2$, which satisfies $\norm{\w}_2 = \xi \le W$. Evaluating Eq.~\eqref{eq:ideal_error_decomp} at this choice of $\w$ together with $\AQ(Y:R) = \norm\cy_2^2/d_R$ of Lemma \ref{lem:alginment_cy_relation} yields Eq.~\eqref{eq:sufficient-risk}:
\begin{equation}
\epsilon_{\mathrm{ideal}}^*(W) \le 1 - 2\xi\norm{\cy}_2 + \Lambda\xi^2 = 1 - 2\xi\sqrt{d_R\AQ(Y:R)} + \Lambda\xi^2.
\end{equation}

We next prove the sufficient alignment conditions.
Fix $0\le\epsilon<1$ and let
$W_\epsilon=\sqrt{(1-\epsilon)/\Lambda}$.

If $W<W_\epsilon$, the first condition in
Eq.~\eqref{eq:sufficient-alignment} gives
\begin{equation}
\norm{\cy}_2
=\sqrt{d_RA_Q(Y:R)}
\ge\frac{1-\epsilon+\Lambda W^2}{2W}.
\end{equation}
Since $W<W_\epsilon$ implies $\Lambda W^2<1-\epsilon$,
we obtain
\begin{equation}
\norm{\cy}_2
\ge\frac{1-\epsilon+\Lambda W^2}{2W}
>\frac{2\Lambda W^2}{2W}
=\Lambda W.
\end{equation}
Thus $\norm{\cy}_2/\Lambda>W$, and the definition of $\xi$
therefore gives
\begin{equation}
\xi=\min\left\{W,\frac{\norm{\cy}_2}{\Lambda}\right\}=W.
\end{equation}
Substituting into \eqref{eq:sufficient-risk} gives
\begin{equation}
\begin{aligned}
\epsilon_{\mathrm{ideal}}^*(W)
&\le1-2W\norm{\cy}_2+\Lambda W^2\\
&\le1-(1-\epsilon+\Lambda W^2)+\Lambda W^2\\
&=\epsilon.
\end{aligned}
\end{equation}

If $W\ge W_\epsilon$, the second condition in
Eq.~\eqref{eq:sufficient-alignment} gives
\begin{equation}
\norm{\cy}_2
\ge\sqrt{\Lambda(1-\epsilon)}
=\Lambda W_\epsilon.
\end{equation}
Both $W$ and $\norm{\cy}_2/\Lambda$ are therefore at least
$W_\epsilon$, so
\begin{equation}
\xi=\min\left\{W,\frac{\norm{\cy}_2}{\Lambda}\right\}
\ge W_\epsilon.
\end{equation}
The same definition also gives
$\Lambda\xi\le\norm{\cy}_2$.
Using these two inequalities in \eqref{eq:sufficient-risk},
we obtain
\begin{equation}
\begin{aligned}
\epsilon_{\mathrm{ideal}}^*(W)
&\le1-2\xi\norm{\cy}_2+\Lambda\xi^2\\
&\le1-\xi\norm{\cy}_2\\
&\le1-W_\epsilon(\Lambda W_\epsilon)\\
&=1-(1-\epsilon)\\
&=\epsilon.
\end{aligned}
\end{equation}
Here the second inequality uses
$\Lambda\xi^2\le\xi\norm{\cy}_2$, while the third uses
$\xi\ge W_\epsilon$ and
$\norm{\cy}_2\ge\Lambda W_\epsilon$.

Thus either branch of Eq. \eqref{eq:sufficient-alignment}
ensures $\epsilon_{\mathrm{ideal}}^*(W)\le\epsilon$.

For the finite-shot readout setting, we replace the bound on the largest eigenvalue of $\Sigma$ with the one of $\Sigma + \Gamma_{\mathrm{avg}}/N_{\mathrm{shot}}$ where $\Gamma_{\mathrm{avg}}$ denotes the average single-shot sampling noise covariance matrix and $N_{\mathrm{shot}}$ denotes the number of finite shots as shown in Eq.~\eqref{eq:noise-unbiased} of Proposition \ref{prop:noise}.  
\end{proof}

\section{Quadratic Holevo Quantity and Total Capacity}\label{app:holevo}
This section provides the full proofs for the multi-target capacity results presented in Sec.~\ref{sec:quadratic_holevo_quantity} of the main text. While the target-state alignment $A_Q(Y:R)$ characterizes the learning capacity of an individual target function, the quadratic Holevo quantity $\chi_Q(Z:R)$ extends this framework to families of targets by capturing the total basis-independent alignment capacity encoded in the quantum readout states. 

We begin with Lemma~\ref{lem:quadratic_holevo_features}, which establishes that $\chi_Q(Z:R)$ is equivalent to the expected squared Hilbert--Schmidt variance of the conditional mean readout states $\bar\rho_{R|Z}$, as well as the expected squared Euclidean variance of the corresponding conditional feature vectors $\bar{\mathbf r}_{R|Z}$ over a tomographically complete observable basis.
\featurespacerep*
\begin{proof}
By the definition of the conditional mean state $\bar\rho_{R|Z} = \E_{X_{1:K}|Z}[\rho_{R|X_{1:k}}]$ and the law of total expectation,
\begin{equation}
\mathbb E_Z[\bar\rho_{R|Z}]=\bar\rho_R.
\end{equation}
The definition of the quadratic Holevo quantity in Definition \ref{def:quadra_holevo} is
\begin{equation}
\chi_Q(Z:R)
=
\mathbb E_Z\!\left[\Tr(\bar\rho_{R|Z}^{\,2})\right]
-\Tr(\bar\rho_R^{\,2}).
\end{equation}

We first prove the state representation. Since
$\bar\rho_{R|Z}$ and $\bar\rho_R$ are Hermitian, expanding
the squared Hilbert--Schmidt norm $\norm B_{\HS}^2 = \Tr[B^{\dagger}B]$ and using the cyclicity
of the trace yields
\begin{equation}
\begin{aligned}
\mathbb E_Z\!\left[
    \|\bar\rho_{R|Z}-\bar\rho_R\|_{\mathrm{HS}}^2
\right]
&=
\mathbb E_Z\!\left[\Tr(\bar\rho_{R|Z}^{\,2})\right]
-2\Tr\!\left(
    \mathbb E_Z[\bar\rho_{R|Z}]\,\bar\rho_R
\right)
+\Tr(\bar\rho_R^{\,2})\\
&=
\mathbb E_Z\!\left[\Tr(\bar\rho_{R|Z}^{\,2})\right]
-\Tr(\bar\rho_R^{\,2})\\
&=\chi_Q(Z:R).
\end{aligned} \label{eq:state_rep}
\end{equation}
This proves the first equality in
Eq.~\eqref{eq:qh_state_feature_variance}.

For the feature representation, define
\begin{equation}
\tilde{\bar{\rho}}_{R|Z}:=\bar\rho_{R|Z}-\bar\rho_R.
\end{equation}
$\tilde{\bar{\rho}}_{R|Z}$ is Hermitian and traceless, because both states are Hermitian and have trace one. Completeness of the observable basis therefore gives an expansion $\tilde{\bar{\rho}}_{R|Z}=\sum_i a_i(Z)O_i$ with real coefficients. Taking the trace against $O_j$ and using $\Tr(O_iO_j) = d_R\delta_{ij}$, we obtain
\begin{equation}
\Tr(O_j\tilde{\bar{\rho}}_{R|Z})
=\sum_i a_i(Z)\Tr(O_jO_i)
=d_Ra_j(Z).
\end{equation}
Consequently,
\begin{equation}
\tilde{\bar{\rho}}_{R|Z}
=
\frac{1}{d_R}
\sum_{i=1}^{d_R^2-1}\Tr(O_i\tilde{\bar{\rho}}_{R|Z})\,O_i.
\end{equation}
By Eq.~\eqref{eq:qh_conditional_features}, these coefficients satisfy
\begin{equation}
\Tr(O_i\tilde{\bar{\rho}}_{R|Z})
=
(\bar{\mathbf r}_{R|Z}-\bar{\mathbf r}_R)_i.
\end{equation}
Orthogonality $\Tr(O_iO_j) =d_R\delta_{ij}$ gives
\begin{equation}
\begin{aligned}
\|\tilde{\bar{\rho}}_{R|Z}\|_{\mathrm{HS}}^2
&=
\frac{1}{d_R^2}
\sum_{i,j=1}^{d_R^2-1}
\Tr(O_i\tilde{\bar{\rho}}_{R|Z})\Tr(O_j\tilde{\bar{\rho}}_{R|Z})\Tr(O_iO_j)\\
&=
\frac{1}{d_R}
\sum_{i=1}^{d_R^2-1}\Tr(O_i\tilde{\bar{\rho}}_{R|Z})^2\\
&=
\frac{1}{d_R}
\|\bar{\mathbf r}_{R|Z}-\bar{\mathbf r}_R\|_2^2.
\end{aligned}
\end{equation}
Taking the expectation over the distribution of $Z$ and applying the state representation proved in Eq~\eqref{eq:state_rep} gives
\begin{equation}
\chi_Q(Z:R)
=
\frac{1}{d_R}
\mathbb E_Z\!\left[
    \|\bar{\mathbf r}_{R|Z}-\bar{\mathbf r}_R\|_2^2
\right],
\end{equation}
which proves the second equality.
\end{proof}

Next, we connect this $\chi_Q$ directly to multi-target estimation tasks. The following lemma proves that for any complete orthonormal basis of target functions of $Z$, the total quadratic Holevo quantity decomposes exactly into the sum of the individual target-state alignments $A_Q(\phi_\alpha(Z):R)$ across all non-constant basis functions.
\orthodecomp*
\begin{proof}
For every $\alpha\in\mathcal I_*$, orthonormality with $\phi_0(Z)=1$ gives $\mathbb E_Z[\phi_\alpha(Z)]=0$ and $\mathbb E_Z[\phi_\alpha(Z)^2]=1$, so $\phi_\alpha(Z)$ is a standardised target.

Define the centred conditional state $\tilde{\bar{\rho}}_{R|Z}:=\bar\rho_{R|Z}-\bar\rho_R$. Since $\bar\rho_{R|Z}$ and $\bar\rho_R$ are density matrices, $\tilde{\bar{\rho}}_{R|Z}$ is Hermitian and traceless with $\|\tilde{\bar{\rho}}_{R|Z}\|_{\mathrm{HS}}\le 2$, and the law of total expectation yields $\mathbb E_Z[\tilde{\bar{\rho}}_{R|Z}]=0$. Hence each coefficient $F_\alpha=\mathbb E_Z[\phi_\alpha(Z)\tilde{\bar{\rho}}_{R|Z}]$ is well defined (by Cauchy--Schwarz), Hermitian, and traceless (since $\phi_\alpha(Z)$ is real).

Additionally, we have
\begin{equation}
\mathbb E_{X_{1:k}}\!\left[\phi_\alpha(Z)(\rho_{R|X_{1:k}}-\bar\rho_R)\right]
=
\mathbb E_Z\!\left[\phi_\alpha(Z)\,\mathbb E\!\left[\rho_{R|X_{1:k}}-\bar\rho_R\mid Z\right]\right]
=
\mathbb E_Z\!\left[\phi_\alpha(Z)\tilde{\bar{\rho}}_{R|Z}\right]
=
F_\alpha.
\end{equation}
Taking the squared Hilbert--Schmidt norm gives
\begin{equation}
A_Q(\phi_\alpha(Z):R)=\|F_\alpha\|_{\mathrm{HS}}^2 \label{eq:A_Q_F_alpha}
\end{equation}
by Definition~\ref{def: target-state-alignment}.

Now let $\{O_i\}_{i=1}^{d_R^2-1}$ be the complete traceless Hermitian observable basis of Lemma~\ref{lem:quadratic_holevo_features}, satisfying $\Tr(O_iO_j)=d_R\delta_{ij}$. Since $\{O_i/\sqrt{d_R}\}_{i=1}^{d_R^2-1}$ is an orthonormal basis for the real Hilbert space of traceless Hermitian operators under the Hilbert--Schmidt inner product and $F_\alpha$ lies in this space,
\begin{equation}
\|F_\alpha\|_{\mathrm{HS}}^2
=
\frac{1}{d_R}\sum_{i=1}^{d_R^2-1}\bigl(\Tr[O_iF_\alpha]\bigr)^2. \label{eq:F_HS_decomp}
\end{equation}

For each component $i$, define $\tilde{\bar{\mathbf{r}}}_{R|Z}^{(i)}:=(\bar{ \mathbf{r}}_{R|Z}-\bar{\mathbf{r}}_R)_i=\Tr[O_i\tilde{\bar{\rho}}_{R|Z}]$. Moreover, $\mathbb E_Z[\tilde{\bar{\mathbf{r}}}_{R|Z}^{(i)}]=\Tr\!\bigl[O_i\,\mathbb E_Z[\tilde{\bar{\rho}}_{R|Z}]\bigr]=0$ (so its projection onto $\phi_0(Z)=1$ vanishes), while for every $\alpha\in\mathcal I_*$,
\begin{equation}
\mathbb E_Z[\phi_\alpha(Z)\tilde{\bar{\mathbf{r}}}_{R|Z}^{(i)}]
=
\Tr\!\bigl[O_i\,\mathbb E_Z[\phi_\alpha(Z)\tilde{\bar{\rho}}_{R|Z}]\bigr]
=
\Tr[O_iF_\alpha].
\end{equation}
By Parseval's identity in the complete orthonormal basis $\{\phi_\alpha\}_{\alpha\in\mathcal I}$,
\begin{equation}
\mathbb E_Z\!\left[(\tilde{\bar{\mathbf{r}}}_{R|Z}^{(i)})^2\right]
=
\sum_{\alpha\in\mathcal I_*}\bigl(\Tr[O_iF_\alpha]\bigr)^2. \label{eq:basis_func_decomp}
\end{equation}

Applying the feature-space representation of Lemma~\ref{lem:quadratic_holevo_features} together with Eqs.~\eqref{eq:basis_func_decomp}, \eqref{eq:F_HS_decomp}, and \eqref{eq:A_Q_F_alpha} gives
\begin{equation}
\begin{aligned}
\chi_Q(Z:R)
&=\frac{1}{d_R}\sum_{i=1}^{d_R^2-1}\mathbb E_Z\!\left[(\tilde{\bar{\mathbf{r}}}_{R|Z}^{(i)})^2\right]\\
&=\frac{1}{d_R}\sum_{i=1}^{d_R^2-1}\sum_{\alpha\in\mathcal I_*}\bigl(\Tr[O_iF_\alpha]\bigr)^2\\
&=\sum_{\alpha\in\mathcal I_*}\frac{1}{d_R}\sum_{i=1}^{d_R^2-1}\bigl(\Tr[O_iF_\alpha]\bigr)^2\\
&=\sum_{\alpha\in\mathcal I_*}\|F_\alpha\|_{\mathrm{HS}}^2
=\sum_{\alpha\in\mathcal I_*}A_Q(\phi_\alpha(Z):R),
\end{aligned}
\end{equation}
where interchanging the finite sum over $i$ and the series over $\alpha$ is justified since each inner series converges and all summands are nonnegative.
\end{proof}

Since $\chi_Q(Z:R)$ acts as a total alignment capacity across any orthonormal function family (Lemma~\ref{lem:quadratic_holevo_decomposition}) and each accurately learnable target requires a minimum alignment threshold (Theorem~\ref{thm:necessary}), we can directly bound the processor's multi-tasking capacity. The following theorem combines these two results to upper-bound the number of orthogonal targets $\mathcal N_{\epsilon,W}$ that can simultaneously achieve an ideal estimation error at most $\epsilon$ under a common regression norm constraint $\norm{\w}_2 \le W$. 
\totalcapacity*
\begin{proof}
Let $\mathcal J\subseteq\mathcal I_*$ be any finite
set of target indices counted by $\mathcal N_{\epsilon,W}$.
For each $\alpha\in\mathcal J$, the target $\phi_\alpha(Z)$ has optimal ideal estimation error at most $\epsilon$ with regression vector norm $\norm\w_2 \leq W$.

By Eq.~\eqref{eq:qh_target_basis}, each nonconstant
basis target has zero mean and unit variance.
The necessary alignment condition in
Theorem~\ref{thm:necessary} therefore applies separately
to every $\alpha\in\mathcal J$ and gives
\begin{equation}
A_Q(\phi_\alpha(Z):R)
\geq
\frac{(1-\sqrt{\epsilon})^2}{d_RW^2}.
\end{equation}
Hence every target counted by $\mathcal N_{\epsilon,W}$
requires at least this amount of alignment.

By Lemma~\ref{lem:quadratic_holevo_decomposition},
the total alignment over the complete target basis
equals $\chi_Q(Z:R)$. Since each alignment is nonnegative, restricting the sum to $\mathcal J$ gives
\begin{equation}
\begin{aligned}
\chi_Q(Z:R)
&=
\sum_{\alpha\in\mathcal I_*}
A_Q(\phi_\alpha(Z):R)\\
&\geq
\sum_{\alpha\in\mathcal J}
A_Q(\phi_\alpha(Z):R)\\
&\geq
\frac{(1-\sqrt{\epsilon})^2}{d_RW^2}
\,|\mathcal J|.
\end{aligned}
\end{equation}

This inequality holds for every finite collection of targets counted by $\mathcal N_{\epsilon,W}$.
Since $0\leq \chi_Q(Z:R) \leq 1$ is finite and
\begin{equation}
\frac{(1-\sqrt{\epsilon})^2}{d_RW^2}>0,
\end{equation}
there can be only finitely many such targets.
Otherwise, choosing collections of arbitrarily large
size would contradict the preceding inequality.

Therefore, we have
\begin{equation}
\chi_Q(Z:R)
\geq
\frac{(1-\sqrt{\epsilon})^2}{d_RW^2}
\mathcal N_{\epsilon,W},
\end{equation}
as claimed.
\end{proof}

\section{Quadratic Information Hierarchy, Memory and Information Storage Profile}\label{app:hierarchy}
Beyond bounding the number of simultaneously learnable targets, the monotonic behaviour of $\chi_Q(Z:R)$ under coarse-graining of the input variable $Z$ reveals how input information is retained in the readout state. We formalise the hierarchy relating target alignment, recent-window information, and full-history information to characterize the processor's information storage profile and effective memory length. 

The total alignment decomposition (Lemma~\ref{lem:quadratic_holevo_decomposition}) bounds the alignment of an individual target $A_Q(\phi_\alpha(Z):R)$ by the total quadratic information $\chi_Q(Z:R)$. Since the target $Y = f(M)$ is determined by the recent input window $M = X_{k-\tau+1:k}$, which is itself part of the full input history $X_{1:k}$, conditional averaging establishes the following quadratic information hierarchy.

\begin{corollary}[Hierarchy of target, recent input window, and entire history information]
\label{cor:qh_binary_alignment}
Let the $d_R$-dimensional readout states be as in Definition~\ref{def:quadra_holevo}, let $M = X_{k-\tau+1:k}$ be a selected recent input window, and let $Y = f(M)$ be a standardised target satisfying Eq.~\eqref{eq:standardised_target}. The quantities defined in Eqs.~\eqref{eq:target_state_alignment} and \eqref{eq:qh_definition} satisfy
\begin{equation}
\label{eq:qh_target_hierarchy}
    A_Q(Y:R)
    \le
    \chi_Q(Y:R)
    \le
    \chi_Q(M:R)
    \le
    \chi_Q(X_{1:k}:R).
\end{equation}
\end{corollary}

\begin{proof}
Since $Y$ is standardised ($\mathbb{E}[Y]=0$, $\mathbb{E}[Y^2]=1$), we can choose an orthonormal basis $\Phi = \{\phi_\alpha\}_{\alpha \in \mathcal{I}}$ with $\phi_0(Y) = 1$ and $\phi_1(Y) = Y$. Applying Lemma~\ref{lem:quadratic_holevo_decomposition} with $Z = Y$ gives
\begin{equation}
\label{eq:AQ_chiQ_decomp}
    \chi_Q(Y:R) = A_Q(Y:R) + \sum_{\alpha \in \mathcal{I}_* \setminus \{1\}} A_Q(\phi_\alpha(Y):R) \ge A_Q(Y:R),
\end{equation}
where the inequality follows from $A_Q(\phi_\alpha(Y):R) = \|F_\alpha\|_{HS}^2 \ge 0$.

For the remaining two inequalities, consider any random variables $V, Z$ determined by $X_{1:k}$ such that $V = g(Z)$. By the law of total expectation, $\mathbb{E}_{Z|V}[\bar{\rho}_{R|Z}] = \bar{\rho}_{R|V}$. Expanding the expected squared Hilbert--Schmidt distance and applying Lemma~\ref{lem:quadratic_holevo_features} gives the exact gap identity:
\begin{align}
    \chi_Q(Z:R) - \chi_Q(V:R) 
    &= \mathbb{E}_Z[\mathrm{Tr}(\bar{\rho}_{R|Z}^2)] - \mathbb{E}_V[\mathrm{Tr}(\bar{\rho}_{R|V}^2)] \nonumber \\
    &= \mathbb{E}_V \mathbb{E}_{Z|V} \left[ \left\| \bar{\rho}_{R|Z} - \bar{\rho}_{R|V} \right\|_{HS}^2 \right] 
    = \frac{1}{d_R} \mathbb{E}_V \mathbb{E}_{Z|V} \left[ \left\| \bar{\mathbf{r}}_{R|Z} - \bar{\mathbf{r}}_{R|V} \right\|_2^2 \right] \ge 0. \label{eq:general_gap}
\end{align}
Setting $(V,Z) = (Y,M)$ and $(V,Z) = (M,X_{1:k})$ in Eq.~\eqref{eq:general_gap} proves $\chi_Q(Y:R) \le \chi_Q(M:R) \le \chi_Q(X_{1:k}:R)$.
\end{proof}

The three inequalities in Eq.~\eqref{eq:qh_target_hierarchy} have distinct operational and geometric interpretations:

\paragraph{Binary Classification ($A_Q(Y:R) \le \chi_Q(Y:R)$).}
By Eq.~\eqref{eq:AQ_chiQ_decomp}, the gap $\chi_Q(Y:R) - A_Q(Y:R)$ captures quadratic information stored in nonlinear functions of $Y$ orthogonal to $Y$ itself. For standardised binary classification targets, $\phi_1(Y) = Y$ is the only non-constant function, so the sum over $\alpha \neq 1$ vanishes and the inequality is saturated: $A_Q(Y:R) = \chi_Q(Y:R)$. In particular, for balanced binary classification $Y \in \{-1, +1\}$, both quantities are proportional to the squared Hilbert--Schmidt separation between the class-conditional mean states:
\begin{equation}
    A_Q(Y:R) = \chi_Q(Y:R) = \frac{1}{4}\left\|\bar{\rho}_{R|Y=+1} - \bar{\rho}_{R|Y=-1}\right\|_{HS}^2,
\end{equation}
a metric previously used to optimise static quantum kernels via quantum metric learning~\cite{lloyd2020quantumembeddingsmachinelearning}.

\paragraph{Information Storage Profile ($\chi_Q(Y:R) \le \chi_Q(M:R)$).}
Comparing $\chi_Q(Y:R)$ across different candidate targets $Y = f(M)$ against the total recent-input window capacity $\chi_Q(M:R)$ characterizes the processor's information storage profile, i.e., how processor's encoded quadratic information about the recent input window $M$ is distributed across distinct basis functions. By Eq.~\eqref{eq:general_gap} with $(V,Z) = (Y,M)$, the gap 
\begin{equation}
    \chi_Q(M:R) - \chi_Q(Y:R) = \frac{1}{d_R} \mathbb{E}_Y \mathbb{E}_{M|Y} \left[ \left\| \bar{\mathbf{r}}_{R|M} - \bar{\mathbf{r}}_{R|Y} \right\|_2^2 \right]
\end{equation}
quantifies the quadratic information allocated to variations within $M$ that are orthogonal to the target $Y$. Saturation $\chi_Q(Y:R) = \chi_Q(M:R)$ occurs if and only if $\bar{\rho}_{R|M} = \bar{\rho}_{R|Y}$, indicating an information storage profile concentrated entirely on $Y = f(M)$.

\paragraph{Effective Memory Length ($\chi_Q(M:R) \le \chi_Q(X_{1:k}:R)$).}
Setting $(V,Z) = (M, X_{1:k})$ in Eq.~\eqref{eq:general_gap} shows that the gap between the full history and the recent window measures the feature variance induced by the distant past $X_{1:k-\tau}$:
\begin{equation}
\label{eq:X_M_diff}
    \chi_Q(X_{1:k}:R) - \chi_Q(M:R) = \frac{1}{d_R}\mathbb{E}_M \mathbb{E}_{X_{1:k}|M} \left[ \left\| \mathbf{r}_{R|X_{1:k}} - \bar{\mathbf{r}}_{R|M} \right\|_2^2 \right].
\end{equation}
This gap quantifies the retained historical information prior to $M$ and characterizes the processor's memory. Equality $\chi_Q(M:R) = \chi_Q(X_{1:k}:R)$ implies $\rho_{R|X_{1:k}} = \bar{\rho}_{R|M}$, establishing an effective memory length of at most $\tau$. When this gap approaches zero ($\chi_Q(M:R) \simeq \chi_Q(X_{1:k}:R)$), the contractive dynamics of the quantum temporal processor erase feature variations caused by independent historical inputs beyond $M$.

\section{Computational Complexity of $A_Q$, $\chi_Q$ and Baseline Quantities} 
\label{app:computational_complexity}
This appendix analyses the computational cost for estimating the target-state alignment \(A_Q\) and quadratic Holevo quantity \(\chi_Q\) using destructive SWAP tests \cite{cincio2018learning} without state tomography. We derive sample complexity, runtime, and memory bounds for both tomographically complete and disjoint \(q\)-body readouts, with relative precision set by the necessary alignment thresholds for learning. We also quantify the overhead of correcting noisy SWAP outcomes and develop a classical binning protocol for estimating \(\chi_Q\) from a finite dataset. Finally, we compare these resource requirements with direct-observable implementations of MC \cite{ballarin2025memory}, IPC \cite{dambre2012information}, and REC\cite{hu2023tackling}.
\subsection{Destructive SWAP Tests}
\begin{figure}[H]
    \centering
    \includegraphics[width=0.35\linewidth]{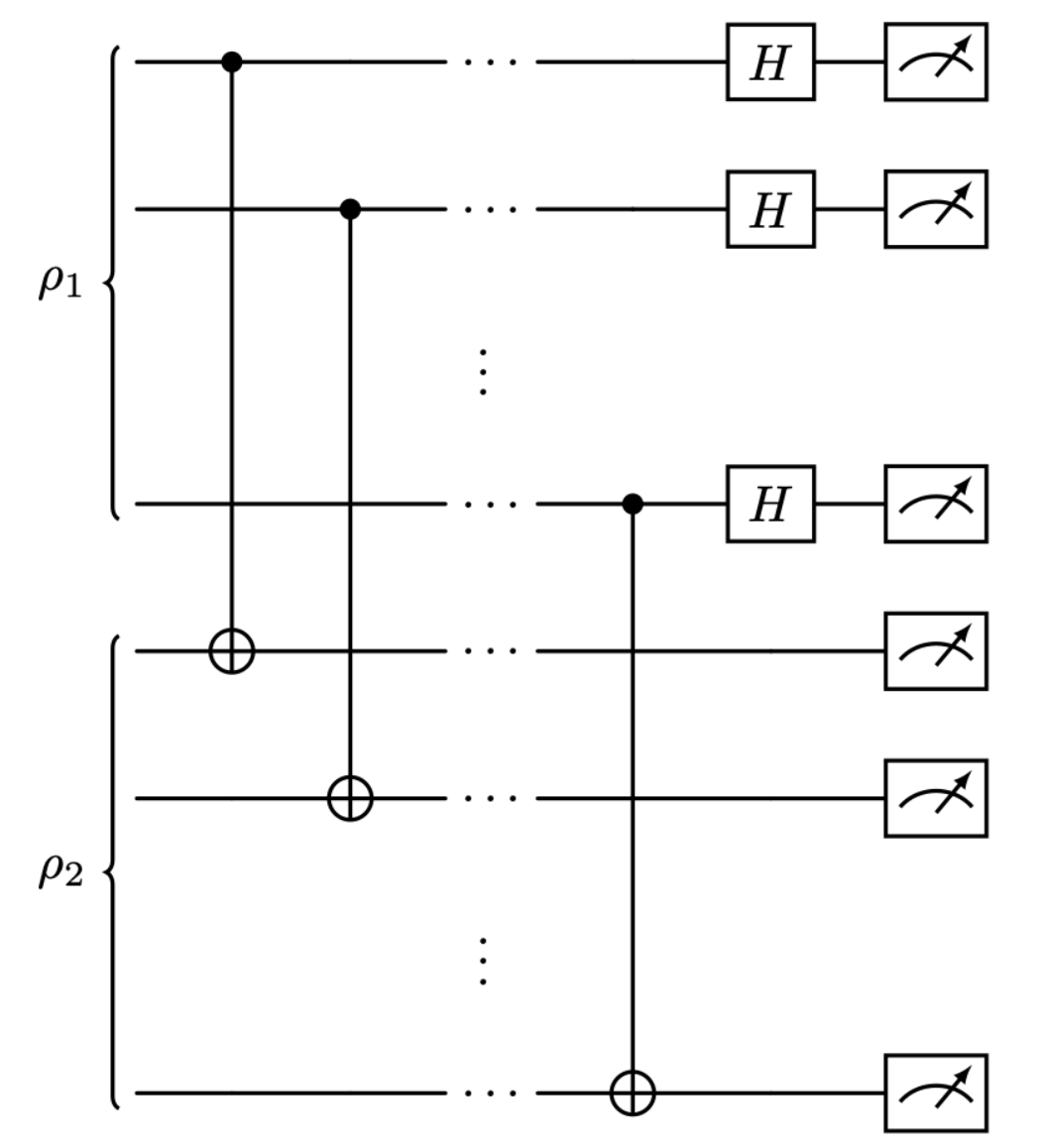}
    \caption{Circuit of Destructive SWAP Test}
    \label{fig:destructive_swap_test}
\end{figure}

To physically compute the Hilbert-Schmidt inner product $\Tr(\rho_1\rho_2)$ without state tomography, we use the Destructive SWAP test \cite{cincio2018learning} shown in Fig \ref{fig:destructive_swap_test}.

Specifically, given two $n$-qubit states $\rho_1$ and $\rho_2$ prepared in separate registers, the destructive SWAP test operates as follows: First, it applies CNOT gates across the two registers using the $i$-th qubit of $\rho_1$ as the control and the $i$-th qubit of $\rho_2$ as the target, for all $i \in \{1, ..., n\}$. Next, a layer of Hadamard gates is applied to qubits of $\rho_1$. At the end of the circuit, we measure all qubits in the computational basis, obtaining classical bit strings $b_1, b_2 \in \{0, 1\}^n$. Lastly, we post-process the bit-strings from repeated measurements by 
\begin{align}\label{eq:swap_test}
    \mathcal{B} &\coloneq \prod_{i=1}^n \mathcal{B}_i, \qquad \mathcal{B}_i \coloneq  (-1)^{b_{1, i}b_{2, i}},  \nonumber \\
    \Tr(\rho_1\rho_2) &= \mathbb{E}_{\mathcal{B}} [\mathcal{B}|\rho_1, \rho_2]
\end{align}
where $\mathcal{B} \coloneq (-1)^{b_1 \cdot b_2}$ is the SWAP test outcome.

The destructive SWAP test requires no ancillary qubits and the quantum circuit consists of exactly $n$ CNOT gates and 
$n$ Hadamard gates. Since these gates are applied to disjoint pairs of qubits, the quantum circuit depth is exactly constant at 2, completely independent of the number of qubits. 

\subsection{Computational Cost of $A_Q$ and $\chi_Q$}
We now quantify the resources required to estimate \(A_Q\) and \(\chi_Q\) using destructive SWAP tests. We first establish bounds at prescribed additive accuracy and confidence, then relate the estimation precision to the necessary alignment conditions for learning in the tomographically complete and disjoint \(q\)-body settings. We also derive necessary and  sufficient alignment conditions for disjoint readout.

\begin{prop}[Sample and computational complexity of estimating $A_Q$ and $\chi_Q$ via destructive SWAP tests]
\label{prop:complexity_overlap}
Let $\rho_{R|X_{1:k}}$ be the $n_R$-qubit readout state defined in Eq.~\eqref{eq: readout_state}, let $Y = f(M)$ be a standardised target satisfying $\mathbb{E}[Y]=0$ and $\mathbb{E}[Y^2]=1$, and let $Z$ be a classical random variable determined by $X_{1:k}$. In the disjoint $q$-body setting, let the $n_R$ readout qubits be partitioned into $L = n_R/q$ disjoint $q$-qubit blocks $R_1, \dots, R_L$. For the estimation of $\chi_Q$, we assume access to a conditional sampling oracle capable of generating independent inputs exactly from $\Pr[X_{1:k}| Z=z]$. 

For any additive error $\beta > 0$ and failure probability $\delta \in (0,1)$, a median-of-means estimator constructed from destructive SWAP measurements produces an estimate $\hat{\theta}$ of $\theta \in \{A_Q(Y:R), \chi_Q(Z:R)\}$ in the tomographically complete setting, or $\theta \in \{A_Q^{(q)}(Y:R), \chi_Q^{(q)}(Z:R)\}$ in the disjoint $q$-body setting, satisfying $\Pr(|\hat{\theta} - \theta| \le \beta) \ge 1 - \delta$ using a total number of state preparations
\begin{align}
N_{\mathrm{state}}^{\mathrm{com}}
&=
O\!\left[
\left(1+\beta^{-2}\right)\log\frac{2}{\delta}
\right],\\
N_{\mathrm{state}}^{q\text{-}\mathrm{body}}
&=
O\!\left[
\left(1+L^2\beta^{-2}\right)\log\frac{2}{\delta}
\right],
\end{align}
respectively. Moreover, by measuring a single uniformly sampled $q$-qubit block per trial in the disjoint $q$-body setting, the corresponding classical post-processing runtimes are
\begin{equation}
T_{\mathrm{classical}}^{\mathrm{com}} = O(n_R N_{\mathrm{state}}^{\mathrm{com}})
\quad\text{and}\quad
T_{\mathrm{classical}}^{q\text{-}\mathrm{body}} = O(q N_{\mathrm{state}}^{q\text{-}\mathrm{body}}),
\end{equation}
and both protocols require $O(\log(2/\delta))$ classical working memory.
\end{prop}

\begin{proof}
The proof proceeds in three steps: (a) constructing unbiased single-trial estimators with bounded second moments from destructive SWAP tests, (b) bounding the sample complexity via a median-of-means estimator, and (c) accounting for the classical post-processing time and memory costs.

\paragraph{Step 1: Unbiased single-trial estimators and variance bounds.}
Given two $n_R$-qubit quantum states $\rho_1$ and $\rho_2$, a destructive SWAP test has measurements across the $n_R$ corresponding qubit pairs and classical parity post-processing in $O(n_R)$ operations, returning a binary random variable $\mathcal{B} \in \{-1, +1\}$ satisfying
\begin{equation}
\label{eq:swap_expectation}
\mathbb{E}[\mathcal{B} \mid \rho_1, \rho_2] = \Tr(\rho_1 \rho_2), \qquad \mathcal{B}^2 = 1.
\end{equation}

\begin{enumerate}
    \item \emph{Tomographically complete alignment $A_Q(Y:R)$:} In each trial, draw two independent input-target pairs $(X_{1:k}, Y)$ and $(X'_{1:k}, Y')$ from the joint task distribution, prepare the corresponding $n_R$-qubit readout states $\rho_{R|X_{1:k}}$ and $\rho_{R|X'_{1:k}}$ and perform a destructive SWAP test across all $n_R$ qubit pairs to obtain $\mathcal{B} \in \{-1,+1\}$. Define the single-trial estimator
    \begin{equation}
    Q = Y Y' \mathcal{B}.
    \end{equation}
    By the law of total expectation and the state-overlap representation in Definition~\ref{def: target-state-alignment},
    \begin{equation}
    \mathbb{E}[Q] = \mathbb{E}\!\left[Y Y' \Tr(\rho_{R|X_{1:k}}\rho_{R|X'_{1:k}})\right] = A_Q(Y:R).
    \end{equation}
    Since $\mathcal{B}^2 = 1$ and $Y, Y'$ are independent with $\mathbb{E}[Y^2] = \mathbb{E}[(Y')^2] = 1$, the second moment is bounded by
    \begin{equation}
    \mathrm{Var}(Q) \le \mathbb{E}[Q^2] = \mathbb{E}[Y^2] \mathbb{E}[(Y')^2] = 1.
    \end{equation}

    \item \emph{Disjoint $q$-body alignment $A_Q^{(q)}(Y:R)$:} For each trial, draw two independent pairs $(X_{1:k}, Y)$ and $(X'_{1:k}, Y')$, sample a block index $J \in \{1, \dots, L\}$ uniformly at random ($\Pr(J=j) = 1/L$), and perform a destructive SWAP test restricted to the $q$-qubit subsystem $R_J$ to obtain outcome $\mathcal{B}_J \in \{-1, +1\}$. Define
    \begin{equation}
    Q = L \, Y Y' \mathcal{B}_J.
    \end{equation}
    Conditioning first on $J$ and then taking the expectation over $J$ yields
    \begin{equation}
    \mathbb{E}[Q] = \frac{1}{L}\sum_{j=1}^L L \, \mathbb{E}\!\left[Y Y' \Tr(\rho_{R_j|X_{1:k}}\rho_{R_j|X'_{1:k}})\right] = \sum_{j=1}^L A_Q(Y:R_j) = A_Q^{(q)}(Y:R),
    \end{equation}
    with second moment $\mathrm{Var}(Q) \le \mathbb{E}[Q^2] = L^2 \mathbb{E}[Y^2 (Y')^2] = L^2$.

    \item \emph{Tomographically complete Holevo quantity $\chi_Q(Z:R)$:} In each trial, prepare two pairs of readout states (four state preparations total): 
    (a) sample $Z$ and draw two histories $X_{1:k}, X'_{1:k}$ conditionally independently given $Z$, and perform a destructive SWAP test on $\rho_{R|X_{1:k}}$ and $\rho_{R|X'_{1:k}}$ to obtain $\mathcal{B}_{\mathrm{cond}} \in \{-1,+1\}$; 
    (b) draw two histories $\tilde{X}_{1:k}, \tilde{X}'_{1:k}$ independently from the unconditional input history distribution and perform a destructive SWAP test to obtain $\mathcal{B}_{\mathrm{ind}} \in \{-1,+1\}$. 
    Since $\mathbb{E}[\rho_{R|X_{1:k}} \mid Z] = \bar{\rho}_{R|Z}$ and $\mathbb{E}[\rho_{R|\tilde{X}_{1:k}}] = \bar{\rho}_R$ (Definition~\ref{def:quadra_holevo}), conditional independence implies $\mathbb{E}[\mathcal{B}_{\mathrm{cond}}] = \mathbb{E}_Z[\Tr(\bar{\rho}_{R|Z}^2)]$ and $\mathbb{E}[\mathcal{B}_{\mathrm{ind}}] = \Tr(\bar{\rho}_R^2)$. Defining
    \begin{equation}
    Q = \mathcal{B}_{\mathrm{cond}} - \mathcal{B}_{\mathrm{ind}},
    \end{equation}
    we have $\mathbb{E}[Q] = \mathbb{E}_Z[\Tr(\bar{\rho}_{R|Z}^2)] - \Tr(\bar{\rho}_R^2) = \chi_Q(Z:R)$. Since $|\mathcal{B}_{\mathrm{cond}} - \mathcal{B}_{\mathrm{ind}}| \le 2$, the variance obeys $\mathrm{Var}(Q) \le \mathbb{E}[Q^2] \le 4$.

    \item \emph{Disjoint $q$-body Holevo quantity $\chi_Q^{(q)}(Z:R)$:} Sample a block index $J \in \{1, \dots, L\}$ uniformly at random and apply the conditional and unconditional destructive SWAP tests to subsystem $R_J$ to obtain outcomes $\mathcal{B}_{J,\mathrm{cond}}, \mathcal{B}_{J,\mathrm{ind}} \in \{-1,+1\}$. Defining
    \begin{equation}
    Q^{(q)} = L(\mathcal{B}_{J,\mathrm{cond}} - \mathcal{B}_{J,\mathrm{ind}})
    \end{equation}
    gives $\mathbb{E}[Q^{(q)}] = \sum_{j=1}^L \chi_Q(Z:R_j) = \chi_Q^{(q)}(Z:R)$ and $\mathrm{Var}(Q^{(q)}) \le \mathbb{E}[(Q^{(q)})^2] \le 4L^2$. 
\end{enumerate}

\paragraph{Step 2: Median-of-means concentration and state complexity.}
In all four cases above, a single trial produces an unbiased estimator $Q$ (and $Q^{(q)}$) of the target quantity $ \mathbb{E}[Q]$ with $\Var(Q) \le \gamma$. 

Partition $N_{\mathrm{state}} = V n$ independent trials into $V$ groups of size $n$ each and let us have
\begin{equation}
n = \max\!\left\{1, \left\lceil \frac{8\gamma}{\beta^2} \right\rceil\right\} < 1 + \frac{8\gamma}{\beta^2}, \qquad V = 2\left\lceil \log_2\frac{2}{\delta} \right\rceil + 1.
\end{equation}
Let $\bar{Q}_v = \frac{1}{n}\sum_{i=1}^n Q_{v,i}$ denote the sample mean of the $v$-th group ($v = 1, \dots, V$). Since the trials are independent, $\mathbb{E}[\bar{Q}_v] = \theta \in \{A_Q(Y:R), \chi_Q(Z:R)\}$, and similarly for $\bar{Q}_{v}^{(q)}$, with $\mathrm{Var}(\bar{Q}_v) \le \gamma/n$. By Chebyshev's inequality, the probability that any individual group mean deviates from $\theta$ by more than $\beta$ is bounded by
\begin{equation}
p_{\mathrm{fail}} := \Pr\!\left(|\bar{Q}_v - \theta| > \beta\right) \le \frac{\mathrm{Var}(\bar{Q}_v)}{\beta^2} \le \frac{\gamma}{n\beta^2} \le \frac{1}{8}.
\end{equation}
Define the final estimator as the sample median of the group means, $\hat{\theta} := \mathrm{median}(\bar{Q}_1, \dots, \bar{Q}_V)$. Since $V$ is odd, the event $\{|\hat{\theta} - \theta| > \beta\}$ occurs only if at least $(V+1)/2$ of the independent group means fail. The number of failed groups follows a Binomial distribution with $V$ trials and success probability $p_{\mathrm{fail}}$. Thus, the failure probability of the median is bounded by:
\begin{equation}
\Pr\!\left(|\hat{\theta} - \theta| > \beta\right) 
\le \sum_{j = (V+1)/2}^V \binom{V}{j} p_{\mathrm{fail}}^j (1 - p_{\mathrm{fail}})^{V-j}.
\end{equation}
Since $p_{\mathrm{fail}} \le 1/8$, we can upper-bound the terms in the sum by noting that $p_{\mathrm{fail}}^j (1 - p_{\mathrm{fail}})^{V-j} \le p_{\mathrm{fail}}^j \le p_{\mathrm{fail}}^{V/2}$ for all $j \ge V/2$. Bounding the sum of the binomial coefficients by $\sum_{j=0}^V \binom{V}{j} = 2^V$, we obtain
\begin{equation}
\Pr\!\left(|\hat{\theta} - \theta| > \beta\right) \le 2^V \left(\frac{1}{8}\right)^{V/2} = 2^{-V/2} \le \delta,
\end{equation}
where the final inequality follows from the choice of $V \ge 2\log_2(2/\delta)$. Consequently, the total number of trials required is
\begin{equation}
N_{\mathrm{state}} = Vn = O\!\left[\left(1 + \frac{\gamma}{\beta^2}\right)\log_2\frac{2}{\delta}\right].
\end{equation}
Since each trial requires a constant number of state preparations (two for $A_Q$ and four for $\chi_Q$), substituting $\gamma = O(1)$ and $\gamma = O(L^2)$ yields the stated bounds for $N_{\mathrm{state}}^{\mathrm{com}}$ and $N_{\mathrm{state}}^{q\text{-}\mathrm{body}}$, respectively.

\paragraph{Step 3: Classical post-processing runtime and working memory.}
In each trial, classical parity evaluation of the destructive SWAP outcome requires $O(n_R)$ bit operations in the complete setting and $O(q)$ bit operations on the selected $q$-qubit block $R_J$ in the disjoint $q$-body setting. Multiplying by the number of trials gives $O(n_R N_{\mathrm{state}}^{\mathrm{com}})$ and $O(q N_{\mathrm{state}}^{q\text{-}\mathrm{body}})$ classical runtime, respectively. 

Furthermore, each group mean $\bar{Q}_v$ can be accumulated online in $O(1)$ memory using a single running sum over its $n$ trials. Thus, only the $V = O(\log(2/\delta))$ scalar group averages $\{\bar{Q}_1, \dots, \bar{Q}_V\}$ need to be stored in memory, and computing their median via a linear-time selection algorithm requires $O(V) = O(\log(2/\delta))$ time.
\end{proof}

To express these additive-error estimation costs at a relative precision to the necessary alignment threshold, we first extend the necessary alignment bound of Theorem \ref{thm:necessary} to disjoint \(q\)-body readout.

\begin{corollary}[Necessary alignment for disjoint $q$-body readout]
\label{cor:necessary_qbody}
Let $Y$ be the standardised target as in Eq.~\eqref{eq:standardised_target}. Partition the $n_R$-qubit readout subsystem $R$ into $L = n_R/q$ disjoint $q$-qubit blocks $R_1, \dots, R_L$ (each of Hilbert-space dimension $d_q = 2^q$). On each block $R_j$, let the local features be obtained from the reduced readout state $\rho_{R_j|X_{1:k}} = \Tr_{R\setminus R_j}[\rho_{R|X_{1:k}}]$ using a locally complete traceless Hermitian observable basis $\{O_{j,i}\}_{i=1}^{4^q-1}$ satisfying $\Tr(O_{j,i}) = 0$ and $\Tr(O_{j,i}O_{j,i'}) = 2^q\delta_{ii'}$, for a total of $N_{\mathrm{obs}} = (4^q-1)L$ observables. 

For the disjoint $q$-body alignment $A_Q^{(q)}(Y:R) = \sum_{j=1}^L A_Q(Y:R_j)$ and the corresponding bounded-norm ideal error $\epsilon_{\mathrm{ideal}}^{*}(W)$ defined in Eq~\ref{eq:bounded_norm_error}, every $W > 0$ obeys
\begin{equation}
\label{eq:qbody_error_lower_bound}
\epsilon_{\mathrm{ideal}}^{*}(W) \ge \left[\max\!\left\{0, \, 1 - W\sqrt{2^q A_Q^{(q)}(Y:R)}\right\}\right]^2.
\end{equation}
Consequently, for $0 \le \epsilon < 1$, achieving $\epsilon_{\mathrm{ideal}}^{*}(W) \le \epsilon$ requires
\begin{equation}
\label{eq:qbody_necessary_threshold}
A_Q^{(q)}(Y:R) \ge \frac{(1-\sqrt{\epsilon})^2}{2^q W^2} =: \beta_q,
\end{equation}
and, for a complete orthonormal target basis $\Phi$ of $Z$, the number of targets $\mathcal{N}_{\epsilon,W}^{(q)}$ achieving ideal error at most $\epsilon$ under the disjoint $q$-body readout satisfies $\chi_Q^{(q)}(Z:R) \ge \beta_q \mathcal{N}_{\epsilon,W}^{(q)}$.
\end{corollary}

\begin{proof}
Let $\mathbf{r}_{R|X_{1:k}} = \bigl(\mathbf{r}_{R_1|X_{1:k}}^T, \dots, \mathbf{r}_{R_L|X_{1:k}}^T\bigr)^T \in \mathbb{R}^{N_{\mathrm{obs}}}$ denote the concatenated feature vector across all $L$ blocks, and let $\mathbf{c}_Y = \mathbb{E}[Y(\mathbf{r}_{R|X_{1:k}} - \bar{\mathbf{r}}_R)] = (\mathbf{c}_{Y,1}^T, \dots, \mathbf{c}_{Y,L}^T)^T$ be the corresponding target-feature covariance vector. 

Applying Lemma~\ref{lem:alginment_cy_relation} separately to each $q$-qubit block $R_j$ ($j = 1, \dots, L$) with block Hilbert-space dimension $d_{R_j} = 2^q$ gives
\begin{equation}
\|\mathbf{c}_{Y,j}\|_2^2 = 2^q A_Q(Y:R_j).
\end{equation}
Summing over all $L$ disjoint blocks yields the total squared Euclidean norm of the covariance vector:
\begin{equation}
\label{eq:qbody_cov_norm}
\|\mathbf{c}_Y\|_2^2 = \sum_{j=1}^L \|\mathbf{c}_{Y,j}\|_2^2 = 2^q \sum_{j=1}^L A_Q(Y:R_j) = 2^q A_Q^{(q)}(Y:R).
\end{equation}

Following the proof of Theorem~\ref{thm:necessary}, any linear regression readout $(w_0, \w) \in \mathbb{R} \times \mathbb{R}^{N_{\mathrm{obs}}}$ with $\|\w\|_2 \le W$ satisfies
\begin{equation}
\sqrt{\epsilon_{\mathrm{ideal}}(w_0, \w)} \ge \max\!\left\{0, \, 1 - \|\w\|_2 \|\mathbf{c}_Y\|_2\right\} \ge \max\!\left\{0, \, 1 - W\sqrt{2^q A_Q^{(q)}(Y:R)}\right\}.
\end{equation}
Squaring both sides and minimising over $w_0 \in \mathbb{R}$ and $\|\w\|_2 \le W$ establishes Eq.~\eqref{eq:qbody_error_lower_bound}. Rearranging $\epsilon_{\mathrm{ideal}}^{*}(W) \le \epsilon$ for $0 \le \epsilon < 1$ immediately gives Eq.~\eqref{eq:qbody_necessary_threshold}. Finally, summing Eq.~\eqref{eq:qbody_necessary_threshold} over the $\mathcal{N}_{\epsilon,W}^{(q)}$ learnable targets in an orthonormal basis $\Phi$ and applying Lemma~\ref{lem:quadratic_holevo_decomposition} blockwise ($\sum_{\alpha \in \mathcal{I}_*} A_Q^{(q)}(\phi_\alpha(Z):R) = \sum_{j=1}^L \chi_Q(Z:R_j) = \chi_Q^{(q)}(Z:R)$) yields $\chi_Q^{(q)}(Z:R) \ge \beta_q \mathcal{N}_{\epsilon,W}^{(q)}$.
\end{proof}

Together with the complete-readout threshold in Theorem \ref{thm:necessary}, applying Corollary \ref{cor:necessary_qbody}  at a fixed fraction of the respective alignment thresholds yields the following resource bounds.

\begin{corollary}[End-to-end resource complexity at relative threshold error]
\label{cor:complexity_relative_threshold}
Assume the destructive SWAP tests are ideal. Let $W > 0$ be a prescribed regression norm constraint and $\epsilon \in [0,1)$ be a target estimation error threshold. According to Theorem \ref{thm:necessary} and Corollary \ref{cor:necessary_qbody}, we have the necessary alignment thresholds for the tomographically complete ($d_R = 2^{n_R}$) and disjoint $q$-body ($L = n_R/q$ blocks of dimension $2^q$) readout settings as
\begin{align}
\label{eq:necessary_thresholds_def}
\beta_{\mathrm{com}} := \frac{(1-\sqrt{\epsilon})^2}{2^{n_R}W^2}\mathcal{N}_{\epsilon, W},
&\qquad
\beta_q := \frac{(1-\sqrt{\epsilon})^2}{2^qW^2}\mathcal{N}_{\epsilon, W},
\end{align}
where $\mathcal{N}_{\epsilon, W} = 1$ for $A_Q$ and $A_Q^{(q)}$. 
For any relative tolerance $\epsilon_r \in (0,1)$ and failure probability $\delta \in (0,1)$, estimating $\theta \in \{A_Q(Y:R), \chi_Q(Z:R)\}$ to within additive error $\beta = \epsilon_r\beta_{\mathrm{com}}$ or $\theta_q \in \{A_Q^{(q)}(Y:R), \chi_Q^{(q)}(Z:R)\}$ to within $\beta = \epsilon_r\beta_q$ with probability at least $1-\delta$ requires a total number of quantum state preparations
\begin{align}
N_{\mathrm{state}}^{\mathrm{com}}
&=
O\!\left[
\left(
1+\frac{4^{n_R}W^4}
{\epsilon_r^2(1-\sqrt{\epsilon})^4\mathcal{N}_{\epsilon,W}^2}
\right)\log\frac{2}{\delta}
\right],\\
N_{\mathrm{state}}^{q\text{-}\mathrm{body}}
&=
O\!\left[
\left(
1+\frac{L^2 4^qW^4}
{\epsilon_r^2(1-\sqrt{\epsilon})^4\mathcal{N}_{\epsilon,W}^2}
\right)\log\frac{2}{\delta}
\right].
\end{align}

In particular, for fixed $W, \epsilon, \epsilon_r, \delta$ (and fixed block size $q$ in the disjoint $q$-body setting), let $N_{\mathrm{obs}}$ denote the number of readout observables ($N_{\mathrm{obs}} = 4^{n_R}-1$ for the complete setting and $N_{\mathrm{obs}} = (4^q-1)L$ for the disjoint $q$-body setting) and let $T_{\mathrm{prep}}$ denote the single-state preparation time. Assuming direct hardware access to perform two-qubit destructive SWAP measurements across corresponding qubit pairs, the state complexities simplify to
\begin{equation}
\label{eq:state_scaling_Nobs}
N_{\mathrm{state}}^{\mathrm{com}} = O(N_{\mathrm{obs}}),
\qquad
N_{\mathrm{state}}^{q\text{-}\mathrm{body}} = O(N_{\mathrm{obs}}^2),
\end{equation}
with end-to-end runtimes (combining quantum state preparation, destructive SWAP test and classical post-processing)
\begin{align}
T_{\mathrm{com}}
&=
O\!\left[
\left(
1+\frac{N_{\mathrm{obs}}}{\mathcal{N}_{\epsilon,W}^2}
\right)
\left(T_{\mathrm{prep}}+\log N_{\mathrm{obs}}\right)
\right],\\
T_{q\text{-}\mathrm{body}}
&=
O\!\left[
\left(
1+\frac{N_{\mathrm{obs}}^2}{\mathcal{N}_{\epsilon,W}^2}
\right)
\left(T_{\mathrm{prep}}+1\right)
\right].
\end{align}
and $O(1)$ classical working memory.
\end{corollary}

\begin{proof}
Assume $\mathcal{N}_{\epsilon,W}\ge 1$. Substituting
$\beta=\epsilon_r\beta_{\mathrm{com}}$ and
$\beta=\epsilon_r\beta_q$ from
Eq.~\eqref{eq:necessary_thresholds_def} into the general
additive-error bounds of Proposition~\ref{prop:complexity_overlap}
yields
\begin{equation}
(\epsilon_r\beta_{\mathrm{com}})^{-2}
=
\frac{4^{n_R}W^4}
{\epsilon_r^2(1-\sqrt{\epsilon})^4\mathcal{N}_{\epsilon,W}^2},
\qquad
L^2(\epsilon_r\beta_q)^{-2}
=
\frac{L^2 4^q W^4}
{\epsilon_r^2(1-\sqrt{\epsilon})^4\mathcal{N}_{\epsilon,W}^2},
\end{equation}
establishing the stated bounds on
$N_{\mathrm{state}}^{\mathrm{com}}$ and
$N_{\mathrm{state}}^{q\text{-}\mathrm{body}}$.

Now hold $W,\epsilon,\epsilon_r,\delta$ fixed, and also hold $q$
fixed in the disjoint $q$-body setting, while retaining the explicit
dependence on $\mathcal{N}_{\epsilon,W}$.
For tomographically complete readout,
$4^{n_R}=N_{\mathrm{obs}}+1=\Theta(N_{\mathrm{obs}})$.
For disjoint $q$-body readout, $4^q$ is constant and
$L=N_{\mathrm{obs}}/(4^q-1)=\Theta(N_{\mathrm{obs}})$.
Consequently,
\begin{equation}
N_{\mathrm{state}}^{\mathrm{com}}
=
O\!\left(
1+\frac{N_{\mathrm{obs}}}{\mathcal{N}_{\epsilon,W}^2}
\right),
\qquad
N_{\mathrm{state}}^{q\text{-}\mathrm{body}}
=
O\!\left(
1+\frac{N_{\mathrm{obs}}^2}{\mathcal{N}_{\epsilon,W}^2}
\right).
\end{equation}

To obtain the end-to-end runtime, let $T_{\mathrm{prep}}$ denote
the time required to prepare each state. Under the assumed direct
access to gates between corresponding qubit pairs, the
destructive SWAP circuit has constant depth, whose contribution
is absorbed into $T_{\mathrm{prep}}$.
By Proposition~\ref{prop:complexity_overlap}, classical parity
post-processing requires $O(n_R)$ operations per trial for complete
readout and $O(q)$ operations per trial for disjoint $q$-body readout.
Since $n_R=\Theta(\log N_{\mathrm{obs}})$, this gives
\begin{align}
T_{\mathrm{classical}}^{\mathrm{com}}
&=
O\!\left[
\left(
1+\frac{N_{\mathrm{obs}}}{\mathcal{N}_{\epsilon,W}^2}
\right)\log N_{\mathrm{obs}}
\right],\\
T_{\mathrm{classical}}^{q\text{-}\mathrm{body}}
&=
O\!\left(
1+\frac{N_{\mathrm{obs}}^2}{\mathcal{N}_{\epsilon,W}^2}
\right).
\end{align}
Combining state preparation and classical post-processing yields
\begin{align}
T_{\mathrm{com}}
&=
O\!\left[
\left(
1+\frac{N_{\mathrm{obs}}}{\mathcal{N}_{\epsilon,W}^2}
\right)
\left(T_{\mathrm{prep}}+\log N_{\mathrm{obs}}\right)
\right],\\
T_{q\text{-}\mathrm{body}}
&=
O\!\left[
\left(
1+\frac{N_{\mathrm{obs}}^2}{\mathcal{N}_{\epsilon,W}^2}
\right)
\left(T_{\mathrm{prep}}+1\right)
\right].
\end{align}
For fixed confidence $1-\delta$, the classical working memory
remains $O(\log(2/\delta))=O(1)$ scalar registers.
\end{proof}

We next complement the necessary alignment condition with a sufficient criterion for disjoint \(q\)-body readout. Similar to Theorem \ref{thm:sufficient}, this requires an upper bound on the largest eigenvalue of the full feature covariance matrix.

\begin{corollary}[Sufficient alignment for disjoint \(q\)-body readout]
\label{cor:sufficient-alignment-q-body}
Let \(Y\) be a real-valued target satisfying
\(\mathbb{E}[Y]=0\) and \(\mathbb{E}[Y^2]=1\).
Let \(q\) divide \(n_R\), and partition the \(n_R\)-qubit readout
subsystem \(R\) into \(L=n_R/q\) disjoint \(q\)-qubit blocks
\(R_1,\ldots,R_L\).
For each input history \(X_{1:k}\), define
\begin{equation}
\rho_{R_j|X_{1:k}}
:=
\operatorname{Tr}_{R\setminus R_j}
\bigl[\rho_{R|X_{1:k}}\bigr],
\qquad
\bar{\rho}_{R_j}
:=
\mathbb{E}\bigl[\rho_{R_j|X_{1:k}}\bigr].
\end{equation}
On each block \(R_j\), let
\(\{O_{j,i}\}_{i=1}^{4^q-1}\) be a complete basis of traceless
Hermitian operators satisfying
\begin{equation}
\operatorname{Tr}(O_{j,i}O_{j,i'})
=
2^q\delta_{ii'}.
\end{equation}
Define the local feature vectors by
\begin{equation}
\bigl(\mathbf{r}_{R_j|X_{1:k}}\bigr)_i
:=
\operatorname{Tr}\!\left(
O_{j,i}\rho_{R_j|X_{1:k}}
\right).
\end{equation}

Let
\begin{equation}
\bar{\mathbf{r}}_R
:=
\mathbb{E}\bigl[\mathbf{r}_{R|X_{1:k}}\bigr],
\qquad
\Sigma_q
:=
\mathbb{E}\!\left[
\bigl(\mathbf{r}_{R|X_{1:k}}-\bar{\mathbf{r}}_R\bigr)
\bigl(\mathbf{r}_{R|X_{1:k}}-\bar{\mathbf{r}}_R\bigr)^{T}
\right].
\end{equation}
The matrix \(\Sigma_q\) includes the covariances between
features on different blocks.
All expectations are taken over the input histories and
their corresponding targets.

Define the disjoint \(q\)-body alignment by
\begin{equation}
A_Q^{(q)}(Y:R)
:=
\sum_{j=1}^{L} A_Q(Y:R_j)
=
\sum_{j=1}^{L}
\left\|
\mathbb{E}\!\left[
Y\bigl(\rho_{R_j|X_{1:k}}-\bar{\rho}_{R_j}\bigr)
\right]
\right\|_{\mathrm{HS}}^2,
\end{equation}
and, for \(W>0\), define the corresponding optimal
bounded-norm linear estimation error by
\begin{equation}
\epsilon_{\mathrm{ideal}}^*(W)
:=
\min_{\substack{
w_0\in\mathbb{R},\;
\mathbf{w}\in\mathbb{R}^{N_{\mathrm{obs}}}\\
\|\mathbf{w}\|_2\le W
}}
\mathbb{E}\!\left[
\bigl(
Y-w_0-\mathbf{w}^{T}\mathbf{r}_{R|X_{1:k}}
\bigr)^2
\right].
\end{equation}
Suppose that
\begin{equation}
\lambda_{\max}(\Sigma_q)\le\Lambda
\end{equation}
for some \(\Lambda>0\), and set
\begin{equation}
\xi_q
:=
\min\!\left\{
W,\,
\frac{\sqrt{2^q A_Q^{(q)}(Y:R)}}{\Lambda}
\right\}.
\end{equation}
Then
\begin{equation}
\label{eq:q-body-sufficient-error-bound}
\epsilon_{\mathrm{ideal}}^*(W)
\le
1
-
2\xi_q\sqrt{2^q A_Q^{(q)}(Y:R)}
+
\Lambda\xi_q^2.
\end{equation}

Consequently, for any \(\epsilon\in[0,1)\), the condition
\begin{equation}
\label{eq:q-body-sufficient-alignment-threshold}
A_Q^{(q)}(Y:R)
\ge
\frac{1}{2^q}
\begin{cases}
\displaystyle
\left(
\frac{1-\epsilon+\Lambda W^2}{2W}
\right)^2,
&
W<W_\epsilon,
\\
\Lambda(1-\epsilon),
&
W\ge W_\epsilon,
\end{cases}
\qquad
W_\epsilon
:=
\sqrt{\frac{1-\epsilon}{\Lambda}},
\end{equation}
is sufficient for
\(\epsilon_{\mathrm{ideal}}^*(W)\le\epsilon\).
\end{corollary}

\begin{proof}
Define the target--feature covariance vector
\begin{equation}
\mathbf{c}_Y
:=
\mathbb{E}\!\left[
Y\bigl(\mathbf{r}_{R|X_{1:k}}-\bar{\mathbf{r}}_R\bigr)
\right]
=
\left(
\mathbf{c}_{Y,1}^{T},
\ldots,
\mathbf{c}_{Y,L}^{T}
\right)^{T}.
\end{equation}
For each block \(R_j\), the operator
\begin{equation}
C_j
:=
\mathbb{E}\!\left[
Y\bigl(\rho_{R_j|X_{1:k}}-\bar{\rho}_{R_j}\bigr)
\right]
\end{equation}
is traceless and Hermitian, and satisfies
\begin{equation}
\operatorname{Tr}(O_{j,i}C_j)
=
(\mathbf{c}_{Y,j})_i.
\end{equation}
Completeness and orthogonality of the local observable basis
therefore imply
\begin{equation}
C_j
=
\frac{1}{2^q}
\sum_{i=1}^{4^q-1}
(\mathbf{c}_{Y,j})_i O_{j,i},
\qquad
\|C_j\|_{\mathrm{HS}}^2
=
\frac{1}{2^q}
\|\mathbf{c}_{Y,j}\|_2^2.
\end{equation}
Summing over the blocks yields
\begin{equation}
\label{eq:q-body-alignment-covariance-identity}
\|\mathbf{c}_Y\|_2^2
=
\sum_{j=1}^{L}\|\mathbf{c}_{Y,j}\|_2^2
=
2^q A_Q^{(q)}(Y:R).
\end{equation}

For any fixed \(\mathbf{w}\), the optimal intercept is
\(w_0=-\mathbf{w}^{T}\bar{\mathbf{r}}_R\).
Using the normalization of \(Y\), the resulting error satisfies
\begin{align}
&\mathbb{E}\!\left[
\left(
Y-\mathbf{w}^{T}
\bigl(\mathbf{r}_{R|X_{1:k}}-\bar{\mathbf{r}}_R\bigr)
\right)^2
\right]
\nonumber\\
&\qquad=
1-2\mathbf{w}^{T}\mathbf{c}_Y
+\mathbf{w}^{T}\Sigma_q\mathbf{w}
\nonumber\\
&\qquad\le
1-2\mathbf{w}^{T}\mathbf{c}_Y
+\Lambda\|\mathbf{w}\|_2^2.
\label{eq:q-body-quadratic-error-bound}
\end{align}
If \(\|\mathbf{c}_Y\|_2^2 = 2^qA_Q^{(q)}(Y:R)=0\), then \(\xi_q=0\), and choosing
\(\mathbf{w}=0\) establishes
\eqref{eq:q-body-sufficient-error-bound}.
If \(\|\mathbf{c}_Y\|_2>0\), then for any \(t\in[0,W]\), the vector
\begin{equation}
\mathbf{w}_t
:=
t\,\frac{\mathbf{c}_Y}{\|\mathbf{c}_Y\|_2}
\end{equation}
is feasible.
Substituting this choice into
\eqref{eq:q-body-quadratic-error-bound} gives
\begin{equation}
\epsilon_{\mathrm{ideal}}^*(W)
\le
1-2t\|\mathbf{c}_Y\|_2+\Lambda t^2.
\end{equation}
The quadratic on the right is minimized over \(t\in[0,W]\) at
\begin{equation}
t=\min\{W,\|\mathbf{c}_Y\|_2/\Lambda\}=\xi_q,
\end{equation}
which proves
\eqref{eq:q-body-sufficient-error-bound}.

To establish the sufficient alignment threshold, suppose
first that \(W < W_\epsilon\).
Condition
\eqref{eq:q-body-sufficient-alignment-threshold} implies
\begin{equation}
\|\mathbf{c}_Y\|_2\ge
\frac{1-\epsilon+\Lambda W^2}{2W}.
\end{equation}
Choosing \(t=W\) therefore yields
\begin{equation}
\epsilon_{\mathrm{ideal}}^*(W)
\le
1-2W\|\mathbf{c}_Y\|_2+\Lambda W^2
\le
\epsilon.
\end{equation}
If \(W\ge W_\epsilon\), the same condition implies
\begin{equation}
\|\mathbf{c}_Y\|_2\ge\sqrt{\Lambda(1-\epsilon)}
=
\Lambda W_\epsilon.
\end{equation}
Choosing \(t=W_\epsilon\le W\) gives
\begin{equation}
\epsilon_{\mathrm{ideal}}^*(W)
\le
1-2W_\epsilon \|\mathbf{c}_Y\|_2+\Lambda W_\epsilon^2
\le
1-\Lambda W_\epsilon^2
=
\epsilon.
\end{equation}
This completes the proof.
\end{proof}

\subsubsection{Error Correction Overhead for Destructive SWAP Tests}\label{app:error_correction}

The preceding resource bounds assume ideal destructive SWAP measurements. Here we consider independent sign flips of the local measurement outcomes with known probability. We construct an unbiased correction and quantify the resulting sampling overhead for both readout settings.

\begin{prop}[Cost of correcting noisy destructive SWAP tests]
\label{prop:noisy-swap-cost}
Let $R$ contain $n_R$ qubits, and let the target satisfy
$\mathbb{E}[Y]=0$ and $\mathbb{E}[Y^2]=1$.
Assume independent state preparations and experimental trials.
For estimating $\chi_Q(Z:R)$, assume access to histories sampled
conditionally independently given $Z$.

Suppose the sign of the local SWAP test outcome of each pair $\mathcal{B}_i$ (Eq.~\eqref{eq:swap_test}) is independently flipped with a known
probability $p\in[0,1/2)$, independently of the input histories and
ideal measurement outcomes.

For any additive error $\beta>0$ and failure probability
$\delta\in(0,1)$, either $A_Q(Y:R)$ or $\chi_Q(Z:R)$ can be estimated
to error at most $\beta$, with probability at least $1-\delta$, using
\begin{equation}
N_{\mathrm{state}}^{\mathrm{com}}
=
O\!\left[
\left(
1+\frac{(1-2p)^{-2n_R}}{\beta^2}
\right)
\log\frac{2}{\delta}
\right].
\end{equation}

For $L=n_R/q$ disjoint $q$-qubit blocks, either block sum
$A_Q^{(q)}(Y:R)$ or $\chi_Q^{(q)}(Z:R)$ can be estimated with the
same accuracy and confidence using
\begin{equation}
N_{\mathrm{state}}^{q}
=
O\!\left[
\left(
1+\frac{L^2(1-2p)^{-2q}}{\beta^2}
\right)
\log\frac{2}{\delta}
\right].
\end{equation}

If $T_{\mathrm{prep}}$ includes obtaining the required input history
and preparing its readout state, the corresponding runtimes are
\begin{equation}
\begin{aligned}
T_{\mathrm{com}}
&=
O\!\left[
N_{\mathrm{state}}^{\mathrm{com}}
(T_{\mathrm{prep}}+n_R)
\right],\\
T_q
&=
O\!\left[
N_{\mathrm{state}}^{q}
(T_{\mathrm{prep}}+q)
\right].
\end{aligned}
\end{equation}
The classical working memory is $O(\log(2/\delta))$ scalar words,
excluding state-preparation workspace.
These costs assume that $p$ is known and exclude its calibration.
\end{prop}

\begin{proof}
Consider a destructive SWAP test outcome on $n$ qubit pairs.
Let $\mathcal{B}\in\{-1,+1\}$ be its ideal outcome and $\widetilde{\mathcal{B}}$ be its observed
outcome in practice with noise. According to Eq.\eqref{eq:swap_test}, we have
\begin{align}
    \mathcal{B} &\coloneq \prod_{i=1}^n \mathcal{B}_i \\
    \E[\mathcal{B}|\rho_1, \rho_2] &= \Tr(\rho_1\rho_2).
\end{align}
Represent the independent local outcome bit flip noise by $\xi_{i}$, with 
\begin{equation}
    \Pr[\xi_i = +1] = 1-p, \quad \Pr[\xi_{i}=-1] = p. 
\end{equation}
The observed global SWAP test outcome is thus 
\begin{align}
    \mathcal{\widetilde{\mathcal{B}}} &= \prod_{i=1}^{n} \widetilde{\mathcal{B}}_i \\
    &=  \prod_{i=1}^n \xi_i \mathcal{B}_i \\
    &= \mathcal{B}\prod_{i=1}^n \mathcal{\xi}_i.
\end{align}
Averaging over the independent noise gives
\begin{align}
    \E[\widetilde{\mathcal{B}}|\rho_1, \rho_2] &= \E\left[\mathcal{B}\prod_{i=1}^n \mathcal{\xi}_i|\rho_1, \rho_2\right] \\
    &= \E[\mathcal{B}|\rho_1, \rho_2] \prod_{i=1}^n \E[\mathcal{\xi}_i] \\
    &= \Tr(\rho_1\rho_2) (1-2p)^n. 
    \end{align}
    
Therefore, the corrected outcome
\begin{equation}
\mathcal{B}_{\mathrm{corr}}
=
\frac{\widetilde{\mathcal{B}}}{(1-2p)^n}
\end{equation}
satisfies
\begin{equation}
\begin{aligned}
\mathbb{E}[\mathcal{B}_{\mathrm{corr}}\mid\rho_1,\rho_2]
&=\operatorname{Tr}(\rho_1\rho_2),\\
\mathbb{E}[\mathcal{B}_{\mathrm{corr}}^2\mid\rho_1,\rho_2]
&=(1-2p)^{-2n}.
\end{aligned}
\end{equation}

For complete-readout alignment $A_Q(Y:R)$, draw two independent input--target
pairs and use $Q_A=YY'\mathcal{B}_{\mathrm{corr}}$, with $n=n_R$.
This estimator is unbiased, and
\begin{equation}
\operatorname{Var}(Q_A)
\le
\mathbb{E}[Q_A^2]
=
(1-2p)^{-2n_R}\mathbb{E}[Y^2(Y')^2]
=
(1-2p)^{-2n_R}.
\end{equation}

For $\chi_Q(Z:R)$, use
\begin{equation}
Q_\chi
=
\mathcal{B}_{\mathrm{corr,cond}}
-
\mathcal{B}_{\mathrm{corr,ind}},
\end{equation}
where the first overlap uses two histories sampled conditionally
independently given the same $Z$, and the second uses two
unconditional independent histories.
Then
\begin{equation}
\begin{aligned}
\mathbb{E}[Q_\chi]
&=
\mathbb{E}_Z\operatorname{Tr}(\bar\rho_{R|Z}^{\,2})
-\operatorname{Tr}(\bar\rho_R^{\,2})
=\chi_Q(Z:R),\\
\operatorname{Var}(Q_\chi)
&\le 4(1-2p)^{-2n_R}.
\end{aligned}
\end{equation}
The variance bound follows from $(a-b)^2\le 2a^2+2b^2$.

For the block sums, choose a block uniformly at random and multiply
its estimator by $L$. This preserves unbiasedness for the sum and
gives
\begin{equation}
\begin{aligned}
\operatorname{Var}(Q_A^{(q)})
&\le L^2(1-2p)^{-2q},\\
\operatorname{Var}(Q_\chi^{(q)})
&\le 4L^2(1-2p)^{-2q}.
\end{aligned}
\end{equation}

Applying median-of-means concentration to these variance bounds gives
the stated sample costs. Each trial uses two state preparations for
alignment or four for the Holevo quantity, changing only constant
factors.

Computing the observed SWAP test outcome requires $O(n)$ operations, and dividing
by the known correction factor requires $O(1)$ additional operations.
Thus each trial costs $O(T_{\mathrm{prep}}+n)$.
The group means can be accumulated sequentially, storing only
$O(\log(2/\delta))$ scalar averages.
\end{proof}

We now evaluate this correction overhead at the relative alignment-threshold precision, allowing direct comparison with the ideal-measurement resource bounds.

\begin{prop}[State Cost at relative threshold error with error correction]
\label{prop:noisy-swap-threshold}
Under the assumptions of Proposition~\ref{prop:noisy-swap-cost},
fix $W>0$, $\epsilon\in[0,1)$, $\epsilon_r\in(0,1)$, and $\delta\in(0,1)$.
To estimate the complete-readout and block-sum quantities to relative
errors
\begin{equation}
\epsilon_{r}\beta_{\mathrm{com}}
=
\frac{\epsilon_r(1-\sqrt{\epsilon})^2}{2^{n_R}W^2}\mathcal{N}_{\epsilon,W},
\qquad
\epsilon_{r}\beta_q
=
\frac{\epsilon_r(1-\sqrt{\epsilon})^2}{2^qW^2}\mathcal{N}_{\epsilon,W},
\end{equation}
respectively, where $\mathcal{N}_{\epsilon,W}=1$ for $A_Q$ and $A_Q^{(q)}$,
the state-preparation costs are
\begin{equation}
\begin{aligned}
N_{\mathrm{state}}^{\mathrm{com}}
&=
O\!\left[
\left(
1+
\frac{4^{n_R}(1-2p)^{-2n_R}W^4}
{\epsilon_r^2(1-\sqrt{\epsilon})^4\mathcal{N}_{\epsilon,W}^2}
\right)
\log\frac{2}{\delta}
\right],\\
N_{\mathrm{state}}^q
&=
O\!\left[
\left(
1+
\frac{L^2 4^q(1-2p)^{-2q}W^4}
{\epsilon_r^2(1-\sqrt{\epsilon})^4\mathcal{N}_{\epsilon,W}^2}
\right)
\log\frac{2}{\delta}
\right].
\end{aligned}
\end{equation}
For fixed $p$, the additional sampling factors are
$(1-2p)^{-2n_R}$ and $(1-2p)^{-2q}$, respectively.
Consequently, for fixed $q$ and $\mathcal{N}_{\epsilon,W}$, the block-sum protocol retains its
$O(N_{\mathrm{obs}}^2)$ state-preparation scaling.
\end{prop}

\begin{proof}
Substitute $\epsilon_{r}\beta_{\mathrm{com}}$ and $\epsilon_{r}\beta_q$ into the bounds of
Proposition~\ref{prop:noisy-swap-cost}.
For fixed $q$, $p$, and $\mathcal{N}_{\epsilon,W}$, both $4^q$ and $(1-2p)^{-2q}$ are constants,
while $L=N_{\mathrm{obs}}/(4^q-1)=\Theta(N_{\mathrm{obs}})$.
\end{proof}

\subsubsection{Empirical Estimation of $\chi_Q$}
\label{app:empirical_chi_Q}

We next consider estimating the population quadratic Holevo quantity $\chi_Q(Z:R)$ (Definition~\ref{def:quadra_holevo}) and its disjoint $q$-body counterpart $\chi_Q^{(q)}(Z:R)$ (Eq.~\eqref{eq:q-body_holevo}) from a finite dataset when a conditional sampling oracle for $\Pr[X_{1:k}\mid Z=z]$ is unavailable. The protocol partitions the domain of $Z$ into fixed classical bins, samples distinct pairs of stored input histories within bins, and estimates state overlaps via destructive SWAP tests.

Let the available dataset consist of $N_{\mathrm{data}}\ge 2$ independent and identically distributed samples from the joint task distribution:
\begin{equation}
\label{eq:empirical_dataset}
    \mathcal D
    :=\left\{\left(X_{1:k}^{(i)},Y^{(i)}\right)\right\}_{i=1}^{N_{\mathrm{data}}},
\end{equation}
and let $Z^{(i)}\in\mathcal Z\subseteq\mathbb R^{d_Z}$ denote the value of $Z$ associated with the $i$-th sample (with $d_Z=1$ for a scalar target $Z=Y$, or $d_Z=\tau$ for a recent input window $Z=M$). Write $\rho_i:=\rho_{R|X_{1:k}^{(i)}}$ for the corresponding $n_R$-qubit readout state in Eq.~(6).

Fix a deterministic partition of $\mathcal Z$ into $\Xi$ bins $I_1,\ldots,I_\Xi$, chosen independently of $\mathcal D$. Define the discretized variable $V_\Delta:=b(Z)$ with $b(z)=\xi$ for $z\in I_\xi$, and let $p_\xi:=\Pr(Z\in I_\xi)$. For every bin with $p_\xi>0$, define the population bin-conditional mean state
\begin{equation}
\label{eq:bin_cond_state}
    \bar\rho_{R|V_\Delta=\xi}
    :=\mathbb E\!\left[\rho_{R|X_{1:k}}\mid Z\in I_\xi\right].
\end{equation}
The population binned quadratic Holevo quantity and population binning error are
\begin{equation}
\label{eq:pop_binned_chi_Q}
\begin{aligned}
    \chi_Q(V_\Delta:R)
    &:=\sum_{\xi:\,p_\xi>0} p_\xi
       \operatorname{Tr}\!\left(\bar\rho_{R|V_\Delta=\xi}^2\right)
       -\operatorname{Tr}\!\left(\bar\rho_R^2\right),\\
    \Delta_{\mathrm{bin}}
    &:=\mathbb E_Z\!\left[
       \left\|\bar\rho_{R|Z}-\bar\rho_{R|V_\Delta}\right\|_{\mathrm{HS}}^2
       \right].
\end{aligned}
\end{equation}
For the disjoint $q$-body partition of $R$ into $L=n_R/q$ blocks $R_1,\ldots,R_L$, define analogously
\begin{equation}
\label{eq:pop_binned_chi_Q_qbody}
\begin{aligned}
    \chi_Q^{(q)}(V_\Delta:R)
    &:=\sum_{i=1}^L \chi_Q(V_\Delta:R_i),\\
    \Delta_{\mathrm{bin}}^{(q)}
    &:=\sum_{i=1}^L \mathbb E_Z\!\left[
       \left\|\bar\rho_{R_i|Z}-\bar\rho_{R_i|V_\Delta}\right\|_{\mathrm{HS}}^2
       \right].
\end{aligned}
\end{equation}

Given $\mathcal D$, let
\begin{equation}
\label{eq:bin_index_set}
    \mathcal J_\xi:=\{i\in\{1,\ldots,N_{\mathrm{data}}\}:Z^{(i)}\in I_\xi\},
    \qquad
    n_\xi:=|\mathcal J_\xi|,
\end{equation}
be the index set and number of samples in bin $\xi$. Define the empirical estimator of $\chi_Q(V_\Delta:R)$ by
\begin{equation}
\label{eq:ustat_chi_Q}
    \widehat\chi_Q^{\mathcal D}(V_\Delta:R)
    :=\widehat T_{\mathrm{cond}}^{\mathcal D}
      -\widehat T_{\mathrm{ind}}^{\mathcal D},
\end{equation}
where
\begin{equation}
\label{eq:T_cond_ind}
\begin{aligned}
    \widehat T_{\mathrm{cond}}^{\mathcal D}
    &:=\sum_{\xi:\,n_\xi\ge 2}\frac{n_\xi}{N_{\mathrm{data}}}
       \cdot\frac{1}{n_\xi(n_\xi-1)}
       \sum_{\substack{i,j\in\mathcal J_\xi\\ i\neq j}}
       \operatorname{Tr}(\rho_i\rho_j),\\
    \widehat T_{\mathrm{ind}}^{\mathcal D}
    &:=\frac{1}{N_{\mathrm{data}}(N_{\mathrm{data}}-1)}
       \sum_{\substack{i',j'=1\\ i'\neq j'}}^{N_{\mathrm{data}}}
       \operatorname{Tr}(\rho_{i'}\rho_{j'}),
\end{aligned}
\end{equation}
and define $\widehat\chi_Q^{(q),\mathcal D}(V_\Delta:R):=\sum_{i=1}^L \widehat\chi_Q^{\mathcal D}(V_\Delta:R_i)$ for disjoint $q$-body readout.

Assume independent preparation of the readout state for every stored input history and ideal destructive SWAP measurements. In each independent trial $\ell$:
\begin{enumerate}
    \item Draw an index $i$ uniformly from $\{1,\ldots,N_{\mathrm{data}}\}$ and identify its bin $\xi=b(Z^{(i)})$. If $n_\xi\ge 2$, draw $j$ uniformly from $\mathcal J_\xi\setminus\{i\}$, prepare fresh independent copies of $\rho_i$ and $\rho_j$, and perform a destructive SWAP test to obtain $\mathcal B_{\mathrm{cond}}^{(\ell)}\in\{-1,+1\}$. If $n_\xi=1$, set $\mathcal B_{\mathrm{cond}}^{(\ell)}:=0$ (requiring no state preparations).
    \item Independently draw a pair of distinct indices $(i',j')$ uniformly from $\{(i',j')\in\{1,\ldots,N_{\mathrm{data}}\}^2:i'\neq j'\}$, prepare fresh independent copies of $\rho_{i'}$ and $\rho_{j'}$, and perform a destructive SWAP test to obtain $\mathcal B_{\mathrm{ind}}^{(\ell)}\in\{-1,+1\}$.
\end{enumerate}
All trials are drawn with replacement across $\ell$, and every occurrence of an index uses a freshly prepared state. For $N$ trials, return
\begin{equation}
\label{eq:empirical_estimator_chi_Q}
    Z_\ell:=\mathcal B_{\mathrm{cond}}^{(\ell)}
          -\mathcal B_{\mathrm{ind}}^{(\ell)},
    \qquad
    \widehat\theta:=\frac1N\sum_{\ell=1}^N Z_\ell.
\end{equation}
For disjoint $q$-body readout, independently choose $J_\ell$ uniformly from $\{1,\ldots,L\}$ in each trial and restrict both SWAP tests to $R_{J_\ell}$. For $N_q$ trials, return
\begin{equation}
\label{eq:empirical_estimator_chi_Q_disjoint}
    Z_\ell^{(q)}
    :=L\left(\mathcal B_{J_\ell,\mathrm{cond}}^{(\ell)}
            -\mathcal B_{J_\ell,\mathrm{ind}}^{(\ell)}\right),
    \qquad
    \widehat\theta^{(q)}
    :=\frac1{N_q}\sum_{\ell=1}^{N_q}Z_\ell^{(q)}.
\end{equation}

\begin{lemma}[Population binning bias]
\label{prop:empirical_binning_bias}
Let $\chi_Q(Z:R)$ and $\chi_Q^{(q)}(Z:R)$ be as in Definition~\ref{def:quadra_holevo} and Eq.~\eqref{eq:q-body_holevo}, and let $V_\Delta=b(Z)$, $\chi_Q(V_\Delta:R)$, $\Delta_{\mathrm{bin}}$, $\chi_Q^{(q)}(V_\Delta:R)$, and $\Delta_{\mathrm{bin}}^{(q)}$ be defined by Eqs.~\eqref{eq:bin_cond_state}--\eqref{eq:pop_binned_chi_Q_qbody} for a fixed partition $\{I_\xi\}_{\xi=1}^\Xi$ of $\mathcal Z\subseteq\mathbb R^{d_Z}$ and $L=n_R/q$ disjoint $q$-qubit blocks $R_1,\ldots,R_L$. Then
\begin{equation}
\begin{aligned}
    \chi_Q(Z:R)-\chi_Q(V_\Delta:R)&=\Delta_{\mathrm{bin}}\ge 0,\\
    \chi_Q^{(q)}(Z:R)-\chi_Q^{(q)}(V_\Delta:R)&=\Delta_{\mathrm{bin}}^{(q)}\ge 0.
\end{aligned}
\end{equation}
Moreover, if every bin $I_\xi$ has Euclidean diameter at most $h$ (that is, $\|z-z'\|_2\le h$ for all $z,z'\in I_\xi$) and the conditional mean state satisfies
\begin{equation}\label{eq:C-Lipschitz}
    \left\|\bar\rho_{R|z}-\bar\rho_{R|z'}\right\|_{\mathrm{HS}}
    \le C\|z-z'\|_2
    \qquad\text{for all }z,z'\in\mathcal Z
\end{equation}
for some $C>0$, then $\Delta_{\mathrm{bin}}\le C^2h^2$. Likewise, if each reduced block state $\bar\rho_{R_i|z}$ satisfies $\|\bar\rho_{R_i|z}-\bar\rho_{R_i|z'}\|_{\mathrm{HS}}\le C_i\|z-z'\|_2$ for some $C_i>0$, then $\Delta_{\mathrm{bin}}^{(q)}\le \left(\sum_{i=1}^L C_i^2\right)h^2$.
\end{lemma}

\begin{proof}
Since $V_\Delta=b(Z)$, the law of total expectation gives $\mathbb E[\bar\rho_{R|Z}\mid V_\Delta]=\bar\rho_{R|V_\Delta}$, so expanding the squared Hilbert--Schmidt norm yields
\begin{equation}
    \Delta_{\mathrm{bin}}
    =\mathbb E_Z\!\left[\operatorname{Tr}(\bar\rho_{R|Z}^2)-\operatorname{Tr}(\bar\rho_{R|V_\Delta}^2)\right]
    =\chi_Q(Z:R)-\chi_Q(V_\Delta:R)\ge 0.
\end{equation}
Summing this identity over $R_1,\ldots,R_L$ gives $\chi_Q^{(q)}(Z:R)-\chi_Q^{(q)}(V_\Delta:R)=\Delta_{\mathrm{bin}}^{(q)}\ge 0$.

Under Eq.~\eqref{eq:C-Lipschitz} and bin diameter at most $h$, for any $z\in I_\xi$ with $p_\xi>0$, letting $Z'$ follow the conditional distribution of $Z$ given $Z\in I_\xi$, Jensen's inequality gives
\begin{equation}
    \left\|\bar\rho_{R|z}-\bar\rho_{R|V_\Delta=\xi}\right\|_{\mathrm{HS}}
    \le \mathbb E\!\left[\left\|\bar\rho_{R|z}-\bar\rho_{R|Z'}\right\|_{\mathrm{HS}}\mid Z'\in I_\xi\right]
    \le C\,\mathbb E\!\left[\|z-Z'\|_2\mid Z'\in I_\xi\right]
    \le Ch.
\end{equation}
Squaring and taking expectation over $Z$ yields $\Delta_{\mathrm{bin}}\le C^2h^2$. Applying the same bound to each block $R_i$ and summing over $i=1,\ldots,L$ yields $\Delta_{\mathrm{bin}}^{(q)}\le (\sum_{i=1}^L C_i^2)h^2$.
\end{proof}

\begin{prop}[Convergence of empirical binning to population $\chi_Q$]
\label{prop:empirical_binning}
Let $\mathcal D$ in Eq.~\eqref{eq:empirical_dataset} consist of $N_{\mathrm{data}}\ge 2$ independent and identically distributed samples, and let $\{I_\xi\}_{\xi=1}^\Xi$ be a fixed partition of $\mathcal Z$ with $V_\Delta=b(Z)$. Let $\chi_Q(Z:R)$ and $\chi_Q^{(q)}(Z:R)$ be as in Definition~\ref{def:quadra_holevo} and Eq.~\eqref{eq:q-body_holevo}, let $\Delta_{\mathrm{bin}}$ and $\Delta_{\mathrm{bin}}^{(q)}$ be as in Eqs.~\eqref{eq:pop_binned_chi_Q}--\eqref{eq:pop_binned_chi_Q_qbody}, let $\widehat\chi_Q^{\mathcal D}(V_\Delta:R)$ and $\widehat\chi_Q^{(q),\mathcal D}(V_\Delta:R)$ be as in Eq.~\eqref{eq:ustat_chi_Q}, and let $\widehat\theta$ (using $N$ trials) and $\widehat\theta^{(q)}$ (using $N_q$ trials across $L=n_R/q$ blocks) be the estimators in Eqs.~\eqref{eq:empirical_estimator_chi_Q} and~\eqref{eq:empirical_estimator_chi_Q_disjoint}. Then conditioning on $\mathcal D$ gives
\begin{equation}
    \mathbb E[\widehat\theta\mid\mathcal D]=\widehat\chi_Q^{\mathcal D}(V_\Delta:R),
    \qquad
    \mathbb E[\widehat\theta^{(q)}\mid\mathcal D]=\widehat\chi_Q^{(q),\mathcal D}(V_\Delta:R).
\end{equation}
Moreover, unconditionally over $\mathcal D$, index sampling, and SWAP-test outcomes, for every $\delta\in(0,1)$:
\begin{equation}
\label{eq:pop_convergence_bounds}
\begin{aligned}
    \Pr\!\left(
       \left|\widehat\theta-\chi_Q(Z:R)\right|
       \le \Delta_{\mathrm{bin}}
          +\frac{\Xi}{e(N_{\mathrm{data}}-1)}
          +\sqrt{\frac{25}{2N_{\mathrm{data}}}\log\frac4\delta}
          +\sqrt{\frac{8}{N}\log\frac4\delta}
       \right) &\ge 1-\delta,\\
    \Pr\!\left(
       \left|\widehat\theta^{(q)}-\chi_Q^{(q)}(Z:R)\right|
       \le \Delta_{\mathrm{bin}}^{(q)}
          +\frac{L\Xi}{e(N_{\mathrm{data}}-1)}
          +L\sqrt{\frac{25}{2N_{\mathrm{data}}}\log\frac4\delta}
          +L\sqrt{\frac{8}{N_q}\log\frac4\delta}
       \right) &\ge 1-\delta.
\end{aligned}
\end{equation}
In particular, for any $\beta>0$, additive error at most $\beta$ with probability at least $1-\delta$ is guaranteed by:
\begin{itemize}
    \item \textbf{Complete readout:}
    \begin{equation}
    \label{eq:suff_complete_pop}
        \Delta_{\mathrm{bin}}\le\frac{\beta}{4},
        \qquad
        N_{\mathrm{data}}\ge \max\!\left\{
            \left\lceil 1+\frac{4\Xi}{e\beta}\right\rceil,\;
            \left\lceil\frac{200}{\beta^2}\log\frac4\delta\right\rceil
        \right\},
        \qquad
        N\ge\left\lceil\frac{128}{\beta^2}\log\frac4\delta\right\rceil.
    \end{equation}
    \item \textbf{Disjoint $q$-body readout:}
    \begin{equation}
    \label{eq:suff_qbody_pop}
        \Delta_{\mathrm{bin}}^{(q)}\le\frac{\beta}{4},
        \qquad
        N_{\mathrm{data}}\ge \max\!\left\{
            \left\lceil 1+\frac{4L\Xi}{e\beta}\right\rceil,\;
            \left\lceil\frac{200L^2}{\beta^2}\log\frac4\delta\right\rceil
        \right\},
        \qquad
        N_q\ge\left\lceil\frac{128L^2}{\beta^2}\log\frac4\delta\right\rceil.
    \end{equation}
\end{itemize}
\end{prop}

\begin{proof}
In the complete-readout setting, the triangle inequality gives
\begin{equation}
\label{eq:four_term_decomp}
\begin{aligned}
    \left|\widehat\theta-\chi_Q(Z:R)\right|
    &\le \left|\widehat\theta-\widehat\chi_Q^{\mathcal D}(V_\Delta:R)\right|
        +\left|\widehat\chi_Q^{\mathcal D}(V_\Delta:R)-\mathbb E[\widehat\chi_Q^{\mathcal D}(V_\Delta:R)]\right|\\
    &\quad +\left|\mathbb E[\widehat\chi_Q^{\mathcal D}(V_\Delta:R)]-\chi_Q(V_\Delta:R)\right|
        +\left|\chi_Q(V_\Delta:R)-\chi_Q(Z:R)\right|.
\end{aligned}
\end{equation}
The fourth term equals $\Delta_{\mathrm{bin}}$ by Lemma~\ref{prop:empirical_binning_bias}. We bound the remaining three terms in turn.

\emph{1. SWAP-test sampling error.} Conditional on $\mathcal D$, $\mathbb E[\mathcal B_{\mathrm{cond}}^{(\ell)}\mid\mathcal D]=\widehat T_{\mathrm{cond}}^{\mathcal D}$ and $\mathbb E[\mathcal B_{\mathrm{ind}}^{(\ell)}\mid\mathcal D]=\widehat T_{\mathrm{ind}}^{\mathcal D}$, so $\mathbb E[\widehat\theta\mid\mathcal D]=\widehat\chi_Q^{\mathcal D}(V_\Delta:R)$. Since $Z_1,\ldots,Z_N$ are conditionally independent and take values in $[-2,2]$, Hoeffding's inequality followed by expectation over $\mathcal D$ gives
\begin{equation}
    \Pr\!\left(\left|\widehat\theta-\widehat\chi_Q^{\mathcal D}(V_\Delta:R)\right|>\sqrt{\frac{8}{N}\log\frac4\delta}\right)\le\frac\delta2.
\end{equation}

\emph{2. Single-sample bin bias.} Let $\mathbf b:=(b(Z^{(1)}),\ldots,b(Z^{(N_{\mathrm{data}})}))$. Conditional on $\mathbf b$, the input histories remain independent with $X_{1:k}^{(i)}$ distributed according to $\Pr[X_{1:k}\mid Z\in I_{b(Z^{(i)})}]$, so $\mathbb E[\operatorname{Tr}(\rho_i\rho_j)\mid\mathbf b]=\operatorname{Tr}(\bar\rho_{R|V_\Delta=\xi}^2)$ for  distinct $i,j\in\mathcal J_\xi$. Since $n_\xi\sim\mathrm{Binomial}(N_{\mathrm{data}},p_\xi)$, we have $\mathbb E[n_\xi\mathbf 1_{n_\xi\ge 2}]/N_{\mathrm{data}}=p_\xi-p_\xi(1-p_\xi)^{N_{\mathrm{data}}-1}$, while $\mathbb E[\widehat T_{\mathrm{ind}}^{\mathcal D}]=\operatorname{Tr}(\bar\rho_R^2)$. Using $\operatorname{Tr}(\bar\rho_{R|V_\Delta=\xi}^2)\le 1$ and $x(1-x)^m\le (em)^{-1}$ for $x\in[0,1]$ and $m=N_{\mathrm{data}}-1\ge 1$,
\begin{equation}
    0\le \chi_Q(V_\Delta:R)-\mathbb E\!\left[\widehat\chi_Q^{\mathcal D}(V_\Delta:R)\right]
    =\sum_{\xi:\,p_\xi>0} p_\xi(1-p_\xi)^{N_{\mathrm{data}}-1}\operatorname{Tr}(\bar\rho_{R|V_\Delta=\xi}^2)
    \le \frac{\Xi}{e(N_{\mathrm{data}}-1)},
\end{equation}
where $\Xi$ is the number of bins. 

\emph{3. Finite-dataset concentration.} Write $\widehat T_{\mathrm{cond}}^{\mathcal D}=\frac{1}{N_{\mathrm{data}}}\sum_{\xi=1}^{\Xi} f(\mathcal J_\xi)$, where $f(\mathcal J):=0$ for $|\mathcal J|\le 1$ and $f(\mathcal J):=\frac{1}{|\mathcal J|-1}\sum_{i,j\in\mathcal J,\,i\neq j}\operatorname{Tr}(\rho_i\rho_j)$ for $|\mathcal J|\ge 2$. Since $0\le\operatorname{Tr}(\rho_i\rho_j)\le 1$, removing one element $i_0$ from $\mathcal J$ (with $n:=|\mathcal J|$) changes $f(\mathcal J)$ by $0$ if $n=1$, by $-2\operatorname{Tr}(\rho_{i_0}\rho_{j_0})\in[-2,0]$ if $n=2$ (writing $\mathcal J=\{i_0,j_0\}$), and, if $n\ge 3$, writing $K_1:=\sum_{i,j\in\mathcal J\setminus\{i_0\},\,i\neq j}\operatorname{Tr}(\rho_i\rho_j)\in[0,(n-1)(n-2)]$ and $K_2:=2\sum_{i\in\mathcal J\setminus\{i_0\}}\operatorname{Tr}(\rho_i\rho_{i_0})\in[0,2(n-1)]$, by
\begin{equation}
    f(\mathcal J\setminus\{i_0\})-f(\mathcal J)
    =\frac{K_1}{n-2}-\frac{K_1+K_2}{n-1}
    =\frac{K_1}{(n-1)(n-2)}-\frac{K_2}{n-1}
    \in[-2,1].
\end{equation} By symmetry, adding one element changes $f(\mathcal J)$ by an amount in $[-1,2]$. Now consider replacing a single sample $i_0$ (with readout state $\rho_{i_0}$ in bin $\xi_1$) by a new sample (with readout state $\tilde\rho_{i_0}$ in bin $\xi_2$):
\begin{itemize}
    \item If $\xi_1\neq\xi_2$, removing $i_0$ from $\mathcal J_{\xi_1}$ changes $f(\mathcal J_{\xi_1})$ by an amount in $[-2,1]$, and adding the new sample to $\mathcal J_{\xi_2}$ changes $f(\mathcal J_{\xi_2})$ by an amount in $[-1,2]$, so $\sum_\xi f(\mathcal J_\xi)$ changes by an amount in $[-3,3]$.
    \item If $\xi_1=\xi_2=:\xi$, the change in $f(\mathcal J_\xi)$ is $0$ when $n_\xi=1$, and equals $\frac{2}{n_\xi-1}\sum_{i\in\mathcal J_\xi\setminus\{i_0\}}[\operatorname{Tr}(\rho_i\tilde\rho_{i_0})-\operatorname{Tr}(\rho_i\rho_{i_0})]\in[-2,2]$ when $n_\xi\ge 2$.
\end{itemize}
In both cases, $\sum_\xi f(\mathcal J_\xi)$ changes by at most $3$, so $\widehat T_{\mathrm{cond}}^{\mathcal D}=\frac{1}{N_{\mathrm{data}}}\sum_{\xi=1}^{\Xi} f(\mathcal J_\xi)$ changes by at most $3/N_{\mathrm{data}}$. Similarly, replacing one sample alters $2(N_{\mathrm{data}}-1)$ ordered pairs in $\widehat T_{\mathrm{ind}}^{\mathcal D}$, changing it by at most $2/N_{\mathrm{data}}$. Thus $\widehat\chi_Q^{\mathcal D}(V_\Delta:R)$ has bounded differences at most $5/N_{\mathrm{data}}$, and McDiarmid's inequality gives
\begin{equation}
    \Pr\!\left(\left|\widehat\chi_Q^{\mathcal D}(V_\Delta:R)-\mathbb E[\widehat\chi_Q^{\mathcal D}(V_\Delta:R)]\right|>\sqrt{\frac{25}{2N_{\mathrm{data}}}\log\frac4\delta}\right)\le\frac\delta2.
\end{equation}
Combining Steps 1--3 with a union bound proves the first inequality in Eq.~\eqref{eq:pop_convergence_bounds}. For disjoint $q$-body readout, $Z_\ell^{(q)}\in[-2L,2L]$ with conditional mean $\widehat\chi_Q^{(q),\mathcal D}(V_\Delta:R)$, while summing the single-sample bin bias and bounded differences over the $L$ blocks scales all three stochastic and bias terms by $L$, yielding the second inequality. Bounding each of the four terms by $\beta/4$ gives Eqs.~\eqref{eq:suff_complete_pop} and~\eqref{eq:suff_qbody_pop}.
\end{proof}

\begin{prop}[Computational resources of empirical binning]
\label{prop:empirical_binning_resources}
Consider the complete-readout estimator $\widehat\theta$ ($N$ trials on $n_R$ qubits) in Eq.~\eqref{eq:empirical_estimator_chi_Q} and the disjoint $q$-body estimator $\widehat\theta^{(q)}$ ($N_q$ trials on $L=n_R/q$ blocks of $q$ qubits) in Eq.~\eqref{eq:empirical_estimator_chi_Q_disjoint}, evaluated on a dataset $\mathcal D$ of $N_{\mathrm{data}}\ge 2$ samples (Eq.~\eqref{eq:empirical_dataset}). Assume the $\Xi$ bins form a $d_Z$-dimensional grid defined by ordered bin boundaries along each component of $Z\in\mathbb R^{d_Z}$ (with $d_Z=O(1)$), constant-time sampling and access to stored indices, and direct gates between corresponding qubit pairs. Let $T_{\mathrm{prep}}$ bound the time to prepare one readout state, including reading its stored input history. Then the complete-readout protocol uses $N_{\mathrm{state}}$ state preparations, classical post-processing time $T_{\mathrm{classical}}$, and end-to-end runtime $T_{\mathrm{total}}$ satisfying
\begin{equation}
\label{eq:empirical_binning_resources}
\begin{aligned}
    N_{\mathrm{state}}&\le 4N,\\
    T_{\mathrm{classical}}
    &=O\!\left(N_{\mathrm{data}}\log(\Xi+1)+\Xi+n_RN\right),\\
    T_{\mathrm{total}}
    &=O\!\left(N_{\mathrm{data}}\log(\Xi+1)+\Xi+N(T_{\mathrm{prep}}+n_R)\right).
\end{aligned}
\end{equation}
For disjoint $q$-body readout, the same bounds hold with $(N,n_R)$ replaced by $(N_q,q)$. Both protocols require $O(N_{\mathrm{data}}+\Xi)$ scalar registers of classical working memory.
\end{prop}

\begin{proof}
Let $\Xi=\prod_{\mu=1}^{d_Z}\Xi_\mu$, where $\Xi_\mu$ is the number of intervals partitioning the $\mu$-th component of $Z\in\mathbb R^{d_Z}$. Preprocessing proceeds in two stages:
\begin{enumerate}
    \item \emph{Bin assignment:} For each sample $i\in\{1,\ldots,N_{\mathrm{data}}\}$, binary search along each of the $d_Z$ components locates its bin label $b(Z^{(i)})\in\{1,\ldots,\Xi\}$ in $O(\sum_{\mu=1}^{d_Z}\log(\Xi_\mu+1))=O(\log(\Xi+1))$ operations for fixed $d_Z$, totaling $O(N_{\mathrm{data}}\log(\Xi+1))$ operations.
    \item \emph{Indexing for $O(1)$-time sampling:} To group all samples from the same bin contiguously inside a single array $P$ of length $N_{\mathrm{data}}$ (indexed from $0$ to $N_{\mathrm{data}}-1$), perform four linear passes:
\begin{enumerate}
    \item[(a)] Initialize the bin-count array $n_\xi:=0$ for all $\xi\in\{1,\ldots,\Xi\}$ ($O(\Xi)$ operations).
    \item[(b)] Loop once over $i=1,\ldots,N_{\mathrm{data}}$: let $\xi=b(Z^{(i)})$, assign sample $i$ its local slot $\mathrm{pos}(i):=n_\xi\in\{0,\ldots,n_\xi-1\}$ within bin $\xi$, and increment $n_\xi\leftarrow n_\xi+1$ ($O(N_{\mathrm{data}})$ operations). After this pass, $n_\xi=|\mathcal J_\xi|$ is the final size of bin $\xi$, and $\mathrm{pos}(i)$ records where sample $i$ sits within bin $\xi$.
    \item[(c)] Compute the starting index $a_\xi:=\sum_{\xi'<\xi}n_{\xi'}$ of each bin's slice in $P$ via a single cumulative sum over $\xi=1,\ldots,\Xi$ ($O(\Xi)$ operations).
    \item[(d)] Loop once over $i=1,\ldots,N_{\mathrm{data}}$ and write $i$ into entry $P[a_{b(Z^{(i)})}+\mathrm{pos}(i)]$ ($O(N_{\mathrm{data}})$ operations).
\end{enumerate}
After these four passes, the index set $\mathcal J_\xi$ occupies the contiguous slice $P[a_\xi],\ldots,P[a_\xi+n_\xi-1]$, and sample $i$ is located at $P[a_{b(Z^{(i)})}+\mathrm{pos}(i)]$.
\end{enumerate}

In total, preprocessing requires $O(N_{\mathrm{data}}\log(\Xi+1)+N_{\mathrm{data}}+\Xi)=O(N_{\mathrm{data}}\log(\Xi+1)+\Xi)$ operations, where the $N_{\mathrm{data}}$ term is absorbed because $\log(\Xi+1)\ge\log 2$ for all $\Xi\ge 1$. The stored quantities consist of three arrays of length $N_{\mathrm{data}}$---namely $\{b(Z^{(i)})\}_{i=1}^{N_{\mathrm{data}}}$, $\{\mathrm{pos}(i)\}_{i=1}^{N_{\mathrm{data}}}$, and $P$---and two arrays of length $\Xi$---namely $\{n_\xi\}_{\xi=1}^\Xi$ and $\{a_\xi\}_{\xi=1}^\Xi$---requiring $O(N_{\mathrm{data}}+\Xi)$ scalar registers of classical working memory.

In each trial, drawing $i$ uniformly from $\{1,\ldots,N_{\mathrm{data}}\}$ and looking up $\xi=b(Z^{(i)})$, $n_\xi$, $a_\xi$, and $\mathrm{pos}(i)$ take $O(1)$ operations. When $n_\xi\ge 2$, drawing $j$ uniformly from $\mathcal J_\xi\setminus\{i\}$ takes $O(1)$ operations by sampling $u\in\{0,\ldots,n_\xi-2\}$ uniformly and setting $j:=P[a_\xi+u+\mathbf 1_{u\ge \mathrm{pos}(i)}]$; this skips sample $i$ itself because $u+\mathbf 1_{u\ge \mathrm{pos}(i)}$ maps $\{0,\ldots,n_\xi-2\}$ bijectively onto $\{0,\ldots,n_\xi-1\}\setminus\{\mathrm{pos}(i)\}$. Drawing a distinct ordered pair $(i',j')$ uniformly from $\{1,\ldots,N_{\mathrm{data}}\}^2$ similarly takes $O(1)$ operations by sampling $i'\in\{1,\ldots,N_{\mathrm{data}}\}$ and $u\in\{1,\ldots,N_{\mathrm{data}}-1\}$ uniformly and setting $j':=u+\mathbf 1_{u\ge i'}$. Each trial prepares two readout states for the unconditional SWAP test, plus two readout states for the bin-conditional SWAP test when $n_\xi\ge 2$ (and zero when $n_\xi=1$), for at most four state preparations and two destructive SWAP tests per trial; hence $N_{\mathrm{state}}\le 4N$ (and $N_{\mathrm{state}}\le 4N_q$ in the disjoint $q$-body setting). Each trial therefore costs $O(n_R)$ classical parity operations and $O(T_{\mathrm{prep}}+n_R)$ time in the complete-readout setting, and $O(q)$ classical parity operations and $O(T_{\mathrm{prep}}+q)$ time in the disjoint $q$-body setting. Accumulating the running sum of trial outcomes requires $O(1)$ additional scalar registers. Summing over all trials and adding the preprocessing cost yields Eq.~\eqref{eq:empirical_binning_resources}.
\end{proof}

\begin{prop}[Complexity of empirical binning in terms of $N_{\mathrm{obs}}$, $\mathcal N_{\epsilon,W}$, and $\Xi$]
\label{prop:empirical_binning_Nobs}
Under the assumptions of Propositions~\ref{prop:empirical_binning} and~\ref{prop:empirical_binning_resources}, fix $W>0$, $\epsilon\in[0,1)$, and $\epsilon_r,\delta\in(0,1)$ independently of the number of observables $N_{\mathrm{obs}}$. Let $\mathcal N_{\epsilon,W}$ and $\mathcal N_{\epsilon,W}^{(q)}$ be the multi-target capacity counts in Theorem~\ref{thm:qh_bounded_norm_capacity} and Corollary~\ref{cor:necessary_qbody}, let $\Delta_{\mathrm{bin}}$ and $\Delta_{\mathrm{bin}}^{(q)}$ be the population binning errors in Eqs.~\eqref{eq:pop_binned_chi_Q} and~\eqref{eq:pop_binned_chi_Q_qbody} for a partition of $\mathcal Z\subseteq\mathbb R^{d_Z}$ into $\Xi$ bins, and let $\widehat\theta$ and $\widehat\theta^{(q)}$ be the estimators in Eqs.~\eqref{eq:empirical_estimator_chi_Q} and~\eqref{eq:empirical_estimator_chi_Q_disjoint}. Define the necessary capacity thresholds
\begin{equation}
\label{eq:chi_thresholds_empirical}
    \beta_{\mathrm{com}}^{(\chi)}
    :=\frac{(1-\sqrt\epsilon)^2}{2^{n_R}W^2}\mathcal N_{\epsilon,W},
    \qquad
    \beta_q^{(\chi)}
    :=\frac{(1-\sqrt\epsilon)^2}{2^qW^2}\mathcal N_{\epsilon,W}^{(q)},
\end{equation}
and assume $\beta_{\mathrm{com}}^{(\chi)}\le 1$ and $\beta_q^{(\chi)}\le L$ (since $\chi_Q(Z:R)\le 1$ and $\chi_Q^{(q)}(Z:R)\le L$).
\begin{enumerate}
    \item \textbf{Complete readout ($N_{\mathrm{obs}}=4^{n_R}-1$):} Choose a partition with $\Xi$ bins such that $\Delta_{\mathrm{bin}}\le \epsilon_r\beta_{\mathrm{com}}^{(\chi)}/4$. Choosing $N_{\mathrm{data}}$ and $N$ as the minimal integers satisfying Eq.~\eqref{eq:suff_complete_pop} with $\beta=\epsilon_r\beta_{\mathrm{com}}^{(\chi)}$ achieves $|\widehat\theta-\chi_Q(Z:R)|\le \epsilon_r\beta_{\mathrm{com}}^{(\chi)}$ with probability at least $1-\delta$, using
    \begin{equation}
    \label{eq:empirical_complete_Nobs}
    \begin{aligned}
        N_{\mathrm{data}}^{\mathrm{com}}
        &=\Theta\!\left(\max\!\left\{
            \frac{\Xi\sqrt{N_{\mathrm{obs}}}}{\mathcal N_{\epsilon,W}},\;
            \frac{N_{\mathrm{obs}}}{\mathcal N_{\epsilon,W}^2}
        \right\}\right),\\
        N_{\mathrm{state}}^{\mathrm{com}}
        &=O\!\left(\frac{N_{\mathrm{obs}}}{\mathcal N_{\epsilon,W}^2}\right),\\
        T_{\mathrm{classical}}^{\mathrm{com}}
        &=O\!\left(
            N_{\mathrm{data}}^{\mathrm{com}}\log(\Xi+1)
            +\frac{N_{\mathrm{obs}}}{\mathcal N_{\epsilon,W}^2}\log N_{\mathrm{obs}}
        \right),\\
        T_{\mathrm{total}}^{\mathrm{com}}
        &=O\!\left(
            N_{\mathrm{data}}^{\mathrm{com}}\log(\Xi+1)
            +\frac{N_{\mathrm{obs}}}{\mathcal N_{\epsilon,W}^2}\left(T_{\mathrm{prep}}+\log N_{\mathrm{obs}}\right)
        \right),
    \end{aligned}
    \end{equation}
    with $O(N_{\mathrm{data}}^{\mathrm{com}})$ scalar registers of classical working memory.

    \item \textbf{Disjoint $q$-body readout ($N_{\mathrm{obs}}=(4^q-1)L$, fixed $q$):} Choose a partition with $\Xi$ bins such that $\Delta_{\mathrm{bin}}^{(q)}\le \epsilon_r\beta_q^{(\chi)}/4$. Choosing $N_{\mathrm{data}}$ and $N_q$ as the minimal integers satisfying Eq.~\eqref{eq:suff_qbody_pop} with $\beta=\epsilon_r\beta_q^{(\chi)}$ achieves $|\widehat\theta^{(q)}-\chi_Q^{(q)}(Z:R)|\le \epsilon_r\beta_q^{(\chi)}$ with probability at least $1-\delta$, using
    \begin{equation}
    \label{eq:empirical_local_Nobs}
    \begin{aligned}
        N_{\mathrm{data}}^{q\text{-}\mathrm{body}}
        &=\Theta\!\left(\max\!\left\{
            \frac{\Xi N_{\mathrm{obs}}}{\mathcal N_{\epsilon,W}^{(q)}},\;
            \frac{N_{\mathrm{obs}}^2}{(\mathcal N_{\epsilon,W}^{(q)})^2}
        \right\}\right),\\
        N_{\mathrm{state}}^{q\text{-}\mathrm{body}}
        &=O\!\left(\frac{N_{\mathrm{obs}}^2}{(\mathcal N_{\epsilon,W}^{(q)})^2}\right),\\
        T_{\mathrm{classical}}^{q\text{-}\mathrm{body}}
        &=O\!\left(N_{\mathrm{data}}^{q\text{-}\mathrm{body}}\log(\Xi+1)\right),\\
        T_{\mathrm{total}}^{q\text{-}\mathrm{body}}
        &=O\!\left(
            N_{\mathrm{data}}^{q\text{-}\mathrm{body}}\log(\Xi+1)
            +\frac{N_{\mathrm{obs}}^2}{(\mathcal N_{\epsilon,W}^{(q)})^2}\,T_{\mathrm{prep}}
        \right),
    \end{aligned}
    \end{equation}
    with $O(N_{\mathrm{data}}^{q\text{-}\mathrm{body}})$ scalar registers of classical working memory.
\end{enumerate}
\end{prop}

\begin{proof}
In both settings, the accuracy guarantees follow directly from Proposition~\ref{prop:empirical_binning} with $\beta=\epsilon_r\beta_{\mathrm{com}}^{(\chi)}$ and $\beta=\epsilon_r\beta_q^{(\chi)}$, respectively, where the total error budget $\beta$ is split equally among the four error terms in Eq.~\eqref{eq:pop_convergence_bounds} so that each term is bounded by $\beta/4$.

\emph{1. Complete readout.} Since $N_{\mathrm{obs}}=4^{n_R}-1$, we have $2^{n_R}=\sqrt{N_{\mathrm{obs}}+1}=\Theta(\sqrt{N_{\mathrm{obs}}})$ and $n_R=\frac12\log_2(N_{\mathrm{obs}}+1)=\Theta(\log N_{\mathrm{obs}})$. For fixed $W,\epsilon,\epsilon_r,\delta$,
\begin{equation}
    \frac{1}{\beta}
    =\frac{1}{\epsilon_r\beta_{\mathrm{com}}^{(\chi)}}
    =\frac{2^{n_R}W^2}{\epsilon_r(1-\sqrt\epsilon)^2\mathcal N_{\epsilon,W}}
    =\Theta\!\left(\frac{\sqrt{N_{\mathrm{obs}}}}{\mathcal N_{\epsilon,W}}\right).
\end{equation}
Because $\beta_{\mathrm{com}}^{(\chi)}\le 1$ and $\epsilon_r\in(0,1)$, we have $1/\beta>1$. Substituting $1/\beta$ into Eq.~\eqref{eq:suff_complete_pop} gives
\begin{equation}
    N_{\mathrm{data}}^{\mathrm{com}}
    =\Theta\!\left(\max\!\left\{\frac{\Xi}{\beta},\;\frac{1}{\beta^2}\right\}\right)
    =\Theta\!\left(\max\!\left\{\frac{\Xi\sqrt{N_{\mathrm{obs}}}}{\mathcal N_{\epsilon,W}},\;\frac{N_{\mathrm{obs}}}{\mathcal N_{\epsilon,W}^2}\right\}\right),
    \qquad
    N=\Theta\!\left(\frac{1}{\beta^2}\right)=\Theta\!\left(\frac{N_{\mathrm{obs}}}{\mathcal N_{\epsilon,W}^2}\right),
\end{equation}
and $N_{\mathrm{state}}^{\mathrm{com}}\le 4N=O(N_{\mathrm{obs}}/\mathcal N_{\epsilon,W}^2)$. Moreover, since $1/\beta>1$, we have $\Xi=O(\Xi/\beta)=O(N_{\mathrm{data}}^{\mathrm{com}})$, so $\Xi$ is absorbed into $N_{\mathrm{data}}^{\mathrm{com}}$ in both the preprocessing cost and the classical working memory $O(N_{\mathrm{data}}^{\mathrm{com}}+\Xi)=O(N_{\mathrm{data}}^{\mathrm{com}})$. Substituting $N_{\mathrm{data}}^{\mathrm{com}}$, $N$, and $n_R=\Theta(\log N_{\mathrm{obs}})$ into Proposition~\ref{prop:empirical_binning_resources} yields Eq.~\eqref{eq:empirical_complete_Nobs}.

\emph{2. Disjoint $q$-body readout.} For fixed $q$, we have $L=N_{\mathrm{obs}}/(4^q-1)=\Theta(N_{\mathrm{obs}})$, so
\begin{equation}
    \frac{L}{\beta}
    =\frac{L}{\epsilon_r\beta_q^{(\chi)}}
    =\frac{L\cdot 2^q W^2}{\epsilon_r(1-\sqrt\epsilon)^2\mathcal N_{\epsilon,W}^{(q)}}
    =\Theta\!\left(\frac{N_{\mathrm{obs}}}{\mathcal N_{\epsilon,W}^{(q)}}\right).
\end{equation}
Because $\beta_q^{(\chi)}\le L$ and $\epsilon_r\in(0,1)$, we have $L/\beta>1$. Substituting $L/\beta$ into Eq.~\eqref{eq:suff_qbody_pop} gives
\begin{equation}
    N_{\mathrm{data}}^{q\text{-}\mathrm{body}}
    =\Theta\!\left(\max\!\left\{\frac{L\Xi}{\beta},\;\frac{L^2}{\beta^2}\right\}\right)
    =\Theta\!\left(\max\!\left\{\frac{\Xi N_{\mathrm{obs}}}{\mathcal N_{\epsilon,W}^{(q)}},\;\frac{N_{\mathrm{obs}}^2}{(\mathcal N_{\epsilon,W}^{(q)})^2}\right\}\right),
    \qquad
    N_q=\Theta\!\left(\frac{L^2}{\beta^2}\right)=\Theta\!\left(\frac{N_{\mathrm{obs}}^2}{(\mathcal N_{\epsilon,W}^{(q)})^2}\right),
\end{equation}
and $N_{\mathrm{state}}^{q\text{-}\mathrm{body}}\le 4N_q=O(N_{\mathrm{obs}}^2/(\mathcal N_{\epsilon,W}^{(q)})^2)$. Since $L/\beta>1$, we have $\Xi=O(L\Xi/\beta)=O(N_{\mathrm{data}}^{q\text{-}\mathrm{body}})$, so the working memory is $O(N_{\mathrm{data}}^{q\text{-}\mathrm{body}}+\Xi)=O(N_{\mathrm{data}}^{q\text{-}\mathrm{body}})$. Furthermore, $qN_q=O(L^2/\beta^2)=O(N_{\mathrm{data}}^{q\text{-}\mathrm{body}}\log(\Xi+1))$ because $q=O(1)$ and $\log(\Xi+1)\ge\log 2$. Substituting these bounds into Proposition~\ref{prop:empirical_binning_resources} yields Eq.~\eqref{eq:empirical_local_Nobs}.
\end{proof}

\subsection{Computational Cost of Baseline Quantities}

To provide a reference for the preceding resource bounds, we analyse direct-observable implementations of memory capacity (MC) \cite{ballarin2025memory}, information processing capacity (IPC) \cite{dambre2012information}, and resolvable expressive capacity (REC) \cite{hu2023tackling}. We first determine the measurement shots required to control the total feature estimation error, then account for feature construction, matrix factorisation, and target evaluation. The resulting bounds describe state-preparation costs, classical runtime, and memory requirements.

\begin{prop}[Resource complexity of direct observable measurement
and dense classical post-processing]
\label{prop:complexity_features}
Let $\mathcal F=\{O_i\}_{i=1}^{N_{\mathrm{obs}}}$ be either
the complete family of non-identity $n_R$-qubit Pauli strings,
with $N_{\mathrm{obs}}=4^{n_R}-1$, or the union of the complete
non-identity Pauli families on $L=n_R/q$ disjoint $q$-qubit
blocks, with $N_{\mathrm{obs}}=L(4^q-1)$ and fixed $q$.

For each input history $X_{1:k}$, estimate every feature
\begin{equation}
r_i(X_{1:k})
=
\Tr\!\left(O_i\rho_{R|X_{1:k}}\right)
\end{equation}
by averaging $N_{\mathrm{shot}}$ conditionally independent
measurement outcomes in $\{-1,+1\}$. Outcomes for different
observables may be correlated.

The following statements hold.

\begin{enumerate}
\item \emph{Shot complexity for total feature error.}
Let
$\boldsymbol\zeta=\hat{\mathbf r}_{R|X_{1:k}}
-\mathbf r_{R|X_{1:k}}$.
In either readout setting,
\begin{equation}
\label{eq:feature_error_bounds}
\frac{2N_{\mathrm{obs}}}{3N_{\mathrm{shot}}}
\le
\mathbb E\|\boldsymbol\zeta\|_2^2
\le
\frac{N_{\mathrm{obs}}}{N_{\mathrm{shot}}}.
\end{equation}
Consequently, for a fixed tolerance $\eta_{\mathrm{fea}}^2>0$,
the number of shots required for each observable estimation satisfying
$\mathbb E\|\boldsymbol\zeta\|_2^2\le\eta_{\mathrm{fea}}^2$ scales as
\begin{equation}
\label{eq:shot_scaling}
N_{\mathrm{shot}}
=
\Theta(N_{\mathrm{obs}}).
\end{equation}

\item \emph{Cost of the specified dense implementation.}
Assume that the dataset contains \(N_{\mathrm{data}}=\Theta(N_{\mathrm{obs}})\) input–target pairs \((X_{1:k},Y)\), where $Y$ is a standardised target. We analyse the arithmetic complexity for the following procedure. For each input history, estimate every observable expectation by averaging its \(N_{\mathrm{shot}}\) measurement outcomes. Next, calculate each entry of the \(N_{\mathrm{obs}}\times N_{\mathrm{obs}}\) empirical covariance or Gram matrix by summing over the \(N_{\mathrm{data}}\) histories. For regression required for MC \cite{ballarin2025memory} and IPC\cite{dambre2012information}, factorise the covariance matrix once and reuse that factorisation to solve for the readout coefficients of each target. For REC \cite{hu2023tackling}, solve the corresponding matrix eigenvalue problem and its estimation cost is accounted for separately.

This implementation has classical runtime
\begin{equation}
\label{eq:baseline_classical_time}
T_{\mathrm{classical}}^{\mathrm{baseline}}
=
\Theta\!\left(
N_{\mathrm{obs}}^2N_{\mathrm{shot}}
+
N_{\mathrm{obs}}^3
+
N_{\mathrm{target}}N_{\mathrm{obs}}^2
\right)
\end{equation}
for $N_{\mathrm{target}}$ evaluated targets, with the covariance-matrix
factorization reused across targets. Processing targets sequentially
requires $\Theta(N_{\mathrm{obs}}^2)$ classical working memory.
\end{enumerate}
\end{prop}

\begin{proof}
\emph{Shot complexity.}
Fix an input history $X_{1:k}$ and abbreviate
$r_i=\Tr(O_i \rho_{R|X_{1:k}})$.
A single-shot measurement of $O_i$ takes values in $\{-1, +1\}$, and thus has mean $r_i$ and variance
$1-r_i^2$. Let us denote the finite-shot feature estimation error for observable $O_i$ as $\zeta_i$. Averaging $N_{\mathrm{shot}}$ conditionally independent single-shot measurement outcomes therefore gives an unbiased
estimate $\hat r_i$, with
\begin{equation}
\mathbb E[\zeta_i^2\mid X_{1:k}]
=
\frac{1-r_i^2}{N_{\mathrm{shot}}}.
\end{equation}
With $\bm{\zeta} \coloneq (\zeta_1, ..., \zeta_{N_{\mathrm{obs}}})^T$ and $\rv \coloneq (r_1, ..., r_{N_{\mathrm{obs}}})^T$, summing over the observables gives
\begin{equation}
\label{eq:conditional_zeta_norm}
\mathbb E\!\left[
\|\boldsymbol\zeta\|_2^2
\,\middle|\,
X_{1:k}
\right]
=
\frac{
N_{\mathrm{obs}}
-
\|\mathbf r_{R|X_{1:k}}\|_2^2
}{
N_{\mathrm{shot}}
}.
\end{equation}

To bound the numerator, consider a density matrix $\rho$
on a $\nu$-dimensional subsystem with a complete
non-identity Pauli family $\{P_a\}_{a=1}^{\nu^2-1}$.
Writing $u_a=\Tr(P_a\rho)$, orthogonality of Pauli operators gives
\begin{equation}
\rho
=
\frac{1}{\nu}
\left(
\mathbb I+\sum_{a=1}^{\nu^2-1}u_aP_a
\right),
\qquad
\sum_{a=1}^{\nu^2-1}u_a^2
=
\nu\Tr(\rho^2)-1
\le \nu-1.
\end{equation}

Both readout settings consist of $B$ such complete
families, where
\begin{equation}
(B,\nu)
=
\begin{cases}
(1,2^{n_R}),
& \text{complete readout},\\
(L,2^q),
& \text{disjoint $q$-body readout}.
\end{cases}
\end{equation}
Therefore,
\begin{equation}
N_{\mathrm{obs}}=B(\nu^2-1),
\qquad
\|\mathbf r_{R|X_{1:k}}\|_2^2
\le B(\nu-1).
\end{equation}
It follows that
\begin{equation}
\frac{\nu}{\nu+1}N_{\mathrm{obs}}
=
B(\nu^2-\nu)
\le
N_{\mathrm{obs}}
-
\|\mathbf r_{R|X_{1:k}}\|_2^2
\le
N_{\mathrm{obs}}.
\end{equation}
Since $\nu\ge2$, the lower prefactor is at least $2/3$.
Substituting into
Eq.~\eqref{eq:conditional_zeta_norm}
and averaging over the input history proves
Eq.~\eqref{eq:feature_error_bounds}.

Thus,
$N_{\mathrm{shot}}\ge
2N_{\mathrm{obs}}/(3\eta_{\mathrm{fea}}^2)$
is necessary, while
$N_{\mathrm{shot}}\ge
N_{\mathrm{obs}}/\eta_{\mathrm{fea}}^2$
is sufficient, up to integer rounding.
For fixed $\eta_{\mathrm{fea}}^2$, these bounds establish
Eq.~\eqref{eq:shot_scaling}.

\emph{Classical post-processing and memory complexity.}
We evaluate the classical arithmetic and storage costs in five sequential stages, retaining the explicit parameters $N_{\mathrm{data}}$ (number of training input histories), $N_{\mathrm{obs}}$ (number of readout observables), $N_{\mathrm{shot}}$ (number of measurement shots per observable and history), and $N_{\mathrm{target}}$ (number of evaluated target functions).

\begin{enumerate}
    \item \emph{Feature averaging and empirical feature matrix construction:}
    For each input history $X_{1:k}^{(n)}$ ($n \in \{1, \ldots, N_{\mathrm{data}}\}$) and each observable $O_i$ ($i \in \{1, \ldots, N_{\mathrm{obs}}\}$), let $s_{n,i}^{(\ell)} \in \{-1, +1\}$ denote the outcome of the $\ell$-th single-shot measurement ($\ell \in \{1, \ldots, N_{\mathrm{shot}}\}$). The empirical estimate of the $i$-th feature for the $n$-th input history is obtained by computing the sample mean over all $N_{\mathrm{shot}}$ outcomes:
    \begin{equation}
        \bigl(\hat{\mathbf{r}}_{R|X_{1:k}^{(n)}}\bigr)_i := \frac{1}{N_{\mathrm{shot}}} \sum_{\ell=1}^{N_{\mathrm{shot}}} s_{n,i}^{(\ell)}.
    \end{equation}
    Computing a single feature estimate requires $N_{\mathrm{shot}} - 1$ additions and one division, which is $\Theta(N_{\mathrm{shot}})$ arithmetic operations. Repeating this averaging for all $N_{\mathrm{obs}}$ observables across all $N_{\mathrm{data}}$ input histories requires
    \begin{equation}
        T_{\mathrm{features}} = \Theta(N_{\mathrm{data}} N_{\mathrm{obs}} N_{\mathrm{shot}})
    \end{equation}
    arithmetic operations. We arrange these empirical feature vectors into the empirical feature matrix $F \in \mathbb{R}^{N_{\mathrm{data}} \times N_{\mathrm{obs}}}$, whose $n$-th row is the transposed feature vector $\hat{\mathbf{r}}_{R|X_{1:k}^{(n)}}^T$, so that its $(n,i)$-th entry is
    \begin{equation}
        F_{n,i} := \bigl(\hat{\mathbf{r}}_{R|X_{1:k}^{(n)}}\bigr)_i, \qquad n = 1, \ldots, N_{\mathrm{data}}, \quad i = 1, \ldots, N_{\mathrm{obs}}.
    \end{equation}

    \item \emph{Feature centring (column-centring of $F$):}
    To form the empirical covariance matrix, each observable feature must be centred by subtracting its sample mean across the $N_{\mathrm{data}}$ input histories. The empirical mean feature vector $\hat{\overline{\mathbf{r}}}_R \in \mathbb{R}^{N_{\mathrm{obs}}}$ has $i$-th component (corresponding to the mean of the $i$-th column of $F$):
    \begin{equation}
        \bigl(\hat{\overline{\mathbf{r}}}_R\bigr)_i := \frac{1}{N_{\mathrm{data}}} \sum_{n=1}^{N_{\mathrm{data}}} F_{n,i}, \qquad i = 1, \ldots, N_{\mathrm{obs}}.
    \end{equation}
    Computing all $N_{\mathrm{obs}}$ column means requires $\Theta(N_{\mathrm{data}} N_{\mathrm{obs}})$ additions and $N_{\mathrm{obs}}$ divisions. We then define the column-centred empirical feature matrix $F_c \in \mathbb{R}^{N_{\mathrm{data}} \times N_{\mathrm{obs}}}$ by subtracting the $i$-th column mean from every entry in the $i$-th column of $F$:
    \begin{equation}
        (F_c)_{n,i} := F_{n,i} - \bigl(\hat{\overline{\mathbf{r}}}_R\bigr)_i = \bigl(\hat{\mathbf{r}}_{R|X_{1:k}^{(n)}} - \hat{\overline{\mathbf{r}}}_R\bigr)_i.
    \end{equation}
    Using the all-ones vector $\mathbf{1}_{N_{\mathrm{data}}} = (1, \ldots, 1)^T \in \mathbb{R}^{N_{\mathrm{data}}}$, this operation can be written compactly as $F_c = F - \mathbf{1}_{N_{\mathrm{data}}} \hat{\overline{\mathbf{r}}}_R^T$ and requires an additional $\Theta(N_{\mathrm{data}} N_{\mathrm{obs}})$ subtractions. Thus, computing the empirical feature means and forming $F_c$ takes $\Theta(N_{\mathrm{data}} N_{\mathrm{obs}})$ arithmetic operations in total.

    \item \emph{Empirical feature covariance and Gram matrix construction:}
    The empirical feature covariance matrix $\hat{\Sigma} \in \mathbb{R}^{N_{\mathrm{obs}} \times N_{\mathrm{obs}}}$ is the sample covariance of the centred feature vectors across the $N_{\mathrm{data}}$ histories:
    \begin{equation}\label{eq:hat_sigma}
        \hat{\Sigma} := \frac{1}{N_{\mathrm{data}}} \sum_{n=1}^{N_{\mathrm{data}}} \bigl(\hat{\mathbf{r}}_{R|X_{1:k}^{(n)}} - \hat{\overline{\mathbf{r}}}_R\bigr)\bigl(\hat{\mathbf{r}}_{R|X_{1:k}^{(n)}} - \hat{\overline{\mathbf{r}}}_R\bigr)^T = \frac{1}{N_{\mathrm{data}}} F_c^T F_c,
    \end{equation}
    whose $(i,j)$-th entry is given by the inner product between the $i$-th and $j$-th columns of $F_c$:
    \begin{equation}
        \hat{\Sigma}_{i,j} = \frac{1}{N_{\mathrm{data}}} \sum_{n=1}^{N_{\mathrm{data}}} (F_c)_{n,i} (F_c)_{n,j}, \qquad i, j = 1, \ldots, N_{\mathrm{obs}}.
    \end{equation}
    Evaluating all $N_{\mathrm{obs}} \times N_{\mathrm{obs}}$ entries of $\hat{\Sigma}$ (or its $N_{\mathrm{obs}}(N_{\mathrm{obs}}+1)/2$ upper-triangular entries by symmetry) via standard dense matrix multiplication requires $\Theta(N_{\mathrm{data}} N_{\mathrm{obs}}^2)$ arithmetic operations. Similarly, for benchmarks such as REC that use the uncentred empirical second-moment (Gram) matrix
    \begin{equation}
        \hat{G} := \frac{1}{N_{\mathrm{data}}} \sum_{n=1}^{N_{\mathrm{data}}} \hat{\mathbf{r}}_{R|X_{1:k}^{(n)}} \hat{\mathbf{r}}_{R|X_{1:k}^{(n)}}^T = \frac{1}{N_{\mathrm{data}}} F^T F \in \mathbb{R}^{N_{\mathrm{obs}} \times N_{\mathrm{obs}}},
    \end{equation}
    computing $\hat{G}$ via conventional dense matrix multiplication likewise costs $\Theta(N_{\mathrm{data}} N_{\mathrm{obs}}^2)$ arithmetic operations.

    \item \emph{Empirical target-feature covariance vectors:}
Suppose the readout is evaluated across $N_{\mathrm{target}}\ge1$ target
functions. For target $a$, let
$\mathbf y_a=(y_{1,a},\ldots,y_{N_{\mathrm{data}},a})^T$
denote its training target values, and define their sample mean by
\begin{equation}
\bar y_a
=
\frac{1}{N_{\mathrm{data}}}
\sum_{n=1}^{N_{\mathrm{data}}}y_{n,a}.
\end{equation}
Even when the target is standardised in the population,
$\bar y_a$ need not be zero. Nevertheless, because the
feature columns have been centred using their sample
means, $F_c^T\mathbf1=\mathbf0$. Therefore, the
empirical target-feature covariance vector satisfies
\begin{equation}
\begin{aligned}
\hat{\mathbf c}_a
&:=
\frac{1}{N_{\mathrm{data}}}
\sum_{n=1}^{N_{\mathrm{data}}}
(y_{n,a}-\bar y_a)
\left(
\hat{\mathbf r}_{R|X_{1:k}^{(n)}}
-
\hat{\overline{\mathbf r}}_R
\right)\\
&=
\frac{1}{N_{\mathrm{data}}}
F_c^T(\mathbf y_a-\bar y_a\mathbf1)
=
\frac{1}{N_{\mathrm{data}}}
F_c^T\mathbf y_a \label{eq:c_a}.
\end{aligned}
\end{equation}

Computing this matrix-vector product requires
$\Theta(N_{\mathrm{data}}N_{\mathrm{obs}})$ arithmetic
operations per target, giving a total cost of
$O(N_{\mathrm{target}}N_{\mathrm{data}}N_{\mathrm{obs}})$ for $N_{\mathrm{target}}$ targets.

    \item \emph{Dense matrix factorisation, regression solve, and spectral evaluation:}
    For each target $Y_a$, consider the unconstrained empirical
least-squares problem
\begin{equation}
\min_{w_0,\mathbf{w}}
\mathcal L_a(w_0,\mathbf{w}),
\qquad
\mathcal L_a(w_0,\mathbf{w})
:=
\frac{1}{N_{\mathrm{data}}}
\sum_{i=1}^{N_{\mathrm{data}}}
\left(y_{i,a}-w_0-\mathbf{w}^T\mathbf r_i\right)^2,
\end{equation}
where $\mathbf r_i$ is the measured feature vector for
the $i$-th input history and $y_{i,a}$ is its target value.

Let $\bar{\mathbf r}_R$ and $\bar y_a$ denote the sample
means. For fixed $\mathbf{w}$, minimising over the
intercept gives
\begin{equation}
w_0^*(\mathbf{w})
=
\bar y_a-\mathbf{w}^T\bar{\mathbf r}_R.
\end{equation}
Substituting the optimal intercept and expanding the
square yields with $\tilde y_{n,a} \coloneq (y_{n, a}- \bar{y}_a)$ 
\begin{equation}
\min_{w_0}\mathcal L_a(w_0,\mathbf{w})
=
\frac{1}{N_{\mathrm{data}}}
\sum_{n=1}^{N_{\mathrm{data}}}\tilde y_{n,a}^2
-
2\mathbf{w}^T\hat{\mathbf c}_a
+
\mathbf{w}^T\hat\Sigma\mathbf{w}.
\end{equation}
The first term is independent of $\mathbf{w}$.
Differentiating with respect to $\mathbf{w}$ therefore
gives the normal equations
\begin{equation}
-2\hat{\mathbf c}_a+2\hat\Sigma\mathbf{w}=0,
\qquad\text{equivalently}\qquad
\hat\Sigma\mathbf{w}=\hat{\mathbf c}_a.
\end{equation}
Since $\hat\Sigma$ is positive semidefinite, the objective
is convex, and any solution of these equations is a
global minimiser. The equations are consistent because
$\hat{\mathbf c}_a$ lies in the range of $\hat\Sigma$. Let us denote $\hat{\tilde{\mathbf{r}}}_{R|X_{1:k}} \coloneq \hat{\mathbf{r}}_{R|X_{1:k}} - \hat{\bar{\mathbf{r}}}_{R}$:
From Eq.\eqref{eq:c_a}, we have
\begin{align}
    \hat{\mathbf{c}}_a \in \mathrm{span}\left( \hat{\tilde{\mathbf{r}}}_{R|X_{1:k}^{(1)}}, ...,\hat{\tilde{\mathbf{r}}}_{R|X_{1:k}^{(N_{\mathrm{data}})}}  \right). 
\end{align}
For any null space vector $\bm Z$ and from Eq.~\eqref{eq:hat_sigma}, we have 
\begin{equation}\label{eq:null_space_perp}
    \bm Z^T \hat{\Sigma} \bm Z  = 0 \iff \bm Z^T\hat{\tilde{\mathbf{r}}}_{R|X_{1:k}^{(n)}}=0 \quad \forall n\in\{1, ..., N_{\mathrm{data}}\}.   
\end{equation}
Moreover, for any null space vector $\bm Z$ and for any vector $\bm u$ within the range of $\hat{\Sigma}$, i.e., $\bm u = \hat{\Sigma} \mathbf{w}$ for some $\mathbf{w}$, we have:
\begin{equation}
    \bm Z^T \bm u = \bm Z^T \hat{\Sigma}\mathbf{w} =( \hat{\Sigma}\bm Z)^T \mathbf{w} = \bm 0
\end{equation}
where the middle equality uses the symmetric property $\hat{\Sigma}^T = \hat{\Sigma}$. 

Thus, any vector in the range is perpendicular to every vector in the null space. Hence, from Eq~\eqref{eq:null_space_perp}, we have
\begin{equation}
    \mathrm{range}(\hat{\Sigma}) = \mathrm{ker}(\hat{\Sigma})^{\perp} = \mathrm{span}\left( \hat{\tilde{\mathbf{r}}}_{R|X_{1:k}^{(1)}}, ...,\hat{\tilde{\mathbf{r}}}_{R|X_{1:k}^{(N_{\mathrm{data}})}}  \right). 
\end{equation}

Therefore, 
\begin{equation}
    \hat{\mathbf{c}}_a \in \mathrm{range}(\hat{\Sigma}),
\end{equation}
and the equation $\hat{\Sigma}\mathbf{w} =\hat{\bm c}_a$ is consistent and has solutions. 

Thus, the minimum-norm empirical least-squares solution is
    \begin{equation}
        \hat{\mathbf{w}}_a = \hat{\Sigma}^+ \hat{\mathbf{c}}_a, \qquad \hat{w}_{0,a} = \overline{y}_a - \hat{\mathbf{w}}_a^T \hat{\overline{\mathbf{r}}}_R,
    \end{equation}
    where $\hat{\Sigma}^+$ denotes the Moore--Penrose pseudoinverse.

    \emph{Definitions and empirical estimation of MC and IPC from $\hat{\mathbf{w}}_a$:}
    For a standardised target $Y_a$ ($\mathbb{E}[Y_a] = 0$, $\mathbb{E}[Y_a^2] = 1$), the population task capacity $C(Y_a) \in [0,1]$ is defined as:
    \begin{equation}
        C(Y_a) := 1 - \min_{w_0 \in \mathbb{R},\, \mathbf{w} \in \mathbb{R}^{N_{\mathrm{obs}}}} \mathbb{E}\!\left[\bigl(Y_a - w_0 - \mathbf{w}^T \mathbf{r}_{R|X_{1:k}}\bigr)^2\right] / \Var(Y_a). 
    \end{equation}
    Empirically, let $\hat{\sigma}_{y,a}^2 := \frac{1}{N_{\mathrm{data}}} \sum_{n=1}^{N_{\mathrm{data}}} \tilde{y}_{n,a}^2$ denote the sample variance of target $Y_a$. Substituting the optimal empirical regression weights $\hat{\mathbf{w}}_a = \hat{\Sigma}^+ \hat{\mathbf{c}}_a$ and using the pseudoinverse identity $\hat{\Sigma}^+ \hat{\Sigma} \hat{\Sigma}^+ = \hat{\Sigma}^+$ yields the minimum empirical mean-squared error:
    \begin{equation}
        \min_{w_0, \mathbf{w}} \mathcal{L}_a(w_0, \mathbf{w}) = \hat{\sigma}_{y,a}^2 - 2\hat{\mathbf{c}}_a^T \hat{\Sigma}^+ \hat{\mathbf{c}}_a + \hat{\mathbf{c}}_a^T \hat{\Sigma}^+ \hat{\Sigma} \hat{\Sigma}^+ \hat{\mathbf{c}}_a = \hat{\sigma}_{y,a}^2 - \hat{\mathbf{c}}_a^T \hat{\Sigma}^+ \hat{\mathbf{c}}_a.
    \end{equation}
    Accordingly, the empirical single-target capacity estimate $\hat{C}(Y_a)$ is obtained directly from the fitted regression vector $\hat{\mathbf{w}}_a$ via the inner product with $\hat{\sigma}_{y,a}^2 > 0$
    \begin{equation}
        \hat{C}(Y_a) := 1 - \mathcal{L}_a(\hat{w}_{0,a}, \hat{\mathbf{w}}_a)/\hat{\sigma}_{y,a}^2 = \hat{\mathbf{c}}_a^T \hat{\Sigma}^+ \hat{\mathbf{c}}_a/\hat{\sigma}_{y,a}^2 = \hat{\mathbf{c}}_a^T \hat{\mathbf{w}}_a/\hat{\sigma}_{y,a}^2.
    \end{equation}

    Both memory capacity (MC)~\cite{ballarin2025memory} and information processing capacity (IPC)~\cite{dambre2012information} are defined by summing these individual task capacities across specified families of standardised targets:
    \begin{itemize}
        \item \emph{Memory Capacity (MC):} Evaluates how accurately the processor reconstructs past inputs across delays $k-1 \ge \tau \ge 0$. For standardised delayed-input targets
        \begin{equation}
            Y_\tau := \frac{X_{k-\tau} - \mathbb{E}[X_{k-\tau}]}{\sqrt{\operatorname{Var}(X_{k-\tau})}},
        \end{equation}
        the population memory capacity and its empirical estimator over a truncated set of $N_{\mathrm{target}}$ delays ($\tau = 0, \ldots, N_{\mathrm{target}}-1$) are
        \begin{equation}
            \mathrm{MC} := \sum_{\tau \ge 0} C(Y_\tau), \qquad \widehat{\mathrm{MC}}_{N_{\mathrm{target}}} := \sum_{\tau=0}^{N_{\mathrm{target}}-1} \hat{C}(Y_\tau) = \sum_{\tau=0}^{N_{\mathrm{target}}-1} \hat{\mathbf{c}}_\tau^T \hat{\mathbf{w}}_\tau /\hat{\sigma}_{y,\tau}^2.
        \end{equation}
        \item \emph{Information Processing Capacity (IPC):} Evaluates how accurately the processor reconstructs a complete orthonormal basis of non-constant (linear and nonlinear) functions $\Phi_* = \{\phi_\alpha(Z)\}_{\alpha \in \mathcal{I}_*}$ of the input history, satisfying $\mathbb{E}[\phi_\alpha(Z)] = 0$ and $\mathbb{E}[\phi_\alpha(Z)\phi_\beta(Z)] = \delta_{\alpha\beta}$. The population IPC and its empirical estimator over a finite evaluated family of $N_{\mathrm{target}}$ basis targets ($\mathcal{J}_{N_{\mathrm{target}}} \subseteq \mathcal{I}_*$, $|\mathcal{J}_{N_{\mathrm{target}}}| = N_{\mathrm{target}}$) are
        \begin{equation}
            \mathrm{IPC} := \sum_{\alpha \in \mathcal{I}_*} C(\phi_\alpha), \qquad \widehat{\mathrm{IPC}}_{N_{\mathrm{target}}} := \sum_{a=1}^{N_{\mathrm{target}}} \hat{C}(\phi_a) = \sum_{a=1}^{N_{\mathrm{target}}} \hat{\mathbf{c}}_a^T \hat{\mathbf{w}}_a/\hat{\sigma}_{y,a}^2.
        \end{equation}
    \end{itemize}

    \emph{Arithmetic cost of solving for $\{\hat{\mathbf{w}}_a\}_{a=1}^{N_{\mathrm{target}}}$ and evaluating $\widehat{\mathrm{MC}}_{N_{\mathrm{target}}}$ or $\widehat{\mathrm{IPC}}_{N_{\mathrm{target}}}$:}
    To compute $\hat{\mathbf{w}}_a = \hat{\Sigma}^+ \hat{\mathbf{c}}_a$ and $\hat{C}(Y_a) = \hat{\mathbf{c}}_a^T \hat{\mathbf{w}}_a/\hat{\sigma}_{y,a}^2$ for all $a \in \{1, \ldots, N_{\mathrm{target}}\}$, we perform a conventional dense symmetric eigendecomposition (or singular-value decomposition) of the $N_{\mathrm{obs}} \times N_{\mathrm{obs}}$ empirical covariance matrix $\hat{\Sigma} = Q \Lambda Q^T$, where $Q \in \mathbb{R}^{N_{\mathrm{obs}} \times N_{\mathrm{obs}}}$ is orthogonal and $\Lambda = \operatorname{diag}(\lambda_1, \ldots, \lambda_{N_{\mathrm{obs}}})$. Computing this factorisation requires $\Theta(N_{\mathrm{obs}}^3)$ arithmetic operations at fixed numerical precision. The Moore--Penrose pseudoinverse is then given by $\hat{\Sigma}^+ = Q \Lambda^+ Q^T$, where $\Lambda^+ = \operatorname{diag}(\lambda_1^+, \ldots, \lambda_{N_{\mathrm{obs}}}^+)$ with $\lambda_i^+ = \lambda_i^{-1}$ if $\lambda_i > \tau_{\mathrm{tol}}$ (for a prescribed numerical rank tolerance $\tau_{\mathrm{tol}} > 0$) and $\lambda_i^+ = 0$ otherwise.

    Crucially, because $Q$ and $\Lambda^+$ depend only on the readout features and not on the target, this $\Theta(N_{\mathrm{obs}}^3)$ factorisation is computed once and reused across all $N_{\mathrm{target}}$ targets. For each target $a \in \{1, \ldots, N_{\mathrm{target}}\}$, obtaining the regression weights $\hat{\mathbf{w}}_a = Q\bigl(\Lambda^+(Q^T \hat{\mathbf{c}}_a)\bigr)$ and the single-target capacity $\hat{C}(Y_a)= \hat{\mathbf{c}}_a^T \hat{\mathbf{w}}_a/\hat{\sigma}_{y,a}^2$ proceeds in four elementary steps:
    \begin{enumerate}
        \item Multiplying the $N_{\mathrm{obs}} \times N_{\mathrm{obs}}$ matrix $Q^T$ by $\hat{\mathbf{c}}_a \in \mathbb{R}^{N_{\mathrm{obs}}}$ to form $\mathbf{u}_a := Q^T \hat{\mathbf{c}}_a$, which costs $\Theta(N_{\mathrm{obs}}^2)$ arithmetic operations;
        \item Scaling each component diagonally via $(\mathbf{Z}_a)_i := \lambda_i^+ (\mathbf{u}_a)_i$ to form $\mathbf{Z}_a := \Lambda^+ \mathbf{u}_a$, which costs $\Theta(N_{\mathrm{obs}})$ operations;
        \item Multiplying the $N_{\mathrm{obs}} \times N_{\mathrm{obs}}$ matrix $Q$ by $\mathbf{Z}_a$ to obtain the explicit regression vector $\hat{\mathbf{w}}_a = Q \mathbf{Z}_a$, which costs $\Theta(N_{\mathrm{obs}}^2)$ operations; and
        \item Evaluating the inner product $\hat{C}(Y_a) = \hat{\mathbf{c}}_a^T \hat{\mathbf{w}}_a/ \hat{\sigma}_{y,a}^2$ in $\Theta(N_{\mathrm{obs}})$ operations.
    \end{enumerate}
    Finally, summing the resulting scalar capacities $\sum_{a=1}^{N_{\mathrm{target}}} \hat{C}(Y_a)$ to form $\widehat{\mathrm{MC}}_{N_{\mathrm{target}}}$ or $\widehat{\mathrm{IPC}}_{N_{\mathrm{target}}}$ requires $N_{\mathrm{target}} - 1 = \Theta(N_{\mathrm{target}})$ additions. Across all $N_{\mathrm{target}}$ targets, the linear regression and capacity evaluation stage therefore requires
    \begin{equation}
        T_{\mathrm{solve}} = \Theta(N_{\mathrm{obs}}^3 + N_{\mathrm{target}} N_{\mathrm{obs}}^2)
    \end{equation}
    arithmetic operations.

    For REC \cite{hu2023tackling}, let $\hat{\mathbf{r}}_{R|X_{1:k}^{(n)}} = \frac{1}{N_{\mathrm{shot}}} \sum_{j=1}^{N_{\mathrm{shot}}} \mathbf{s}_n^{(j)}$ and $N_{\mathrm{shot}} \ge 2$. 
    \begin{equation}
        \hat{\Gamma}_{\mathrm{avg}} = \frac{1}{N_{\mathrm{data}}(N_{\mathrm{shot}}-1)} \sum_{n=1}^{N_{\mathrm{data}}} \sum_{j=1}^{N_{\mathrm{shot}}} (\mathbf{s}_{n}^{(j)} - \hat{\mathbf{r}}_{R|X_{1:k}^{(n)}})(\mathbf{s}_{n}^{(j)} - \hat{\mathbf{r}}_{R|X_{1:k}^{(n)}})^T
    \end{equation}
    estimates the average single-shot noise covariance. Since the empirical Gram matrix $\hat{G}=F^T F/N_{\mathrm{data}}$ is formed from finite-shot feature estimates, define the noise-corrected Gram matrix $\hat{G}_{\mathrm{ideal}}:=\hat{G}-\hat{\Gamma}_{\mathrm{avg}}/N_{\mathrm{shot}}$. Evaluating the estimate
\begin{equation}
\widehat{\mathrm{REC}}(N_{\mathrm{shot}})
= \operatorname{Tr}\left[
\left(\hat{G}_{\mathrm{ideal}}+\frac{\hat{\Gamma}_{\mathrm{avg}}}{N_{\mathrm{shot}}}\right)^+
\hat{G}_{\mathrm{ideal}}
\right]
\end{equation}
via dense eigendecomposition requires $\Theta(N_{\mathrm{obs}}^3)$ arithmetic operations at fixed numerical precision. For independent per-observable Pauli measurements, estimating the diagonal $\hat{\Gamma}_{\mathrm{avg}}$ from the already-computed feature means costs an additional $\Theta(N_{\mathrm{data}}N_{\mathrm{obs}})$ operations.
\end{enumerate}
\end{proof}

The corresponding state-preparation cost depends on
the measurement schedule. For complete readout, we use \(3^{n_R}\) measurement settings, corresponding to all combinations of the \(X\), \(Y\), and \(Z\) measurement bases across the \(n_R\) qubits. These settings suffice to estimate all \(4^{n_R}-1\) non-identity Pauli observables.   Thus, we have
\begin{equation}
N_{\mathrm{state}}
=
\Theta(
N_{\mathrm{data}}
3^{n_R}
N_{\mathrm{shot}}
).
\end{equation}
For disjoint $q$-body readout, the complete local Pauli
family can be covered by $3^q$ local measurement settings.
Applying each setting to all blocks in parallel and
assigning each observable to a compatible setting gives,
for fixed $q$,
\begin{equation}
N_{\mathrm{state}}
=
\Theta(
N_{\mathrm{data}}
N_{\mathrm{shot}}
).
\end{equation}
Thus, within the stated measurement and processing model,
the end-to-end runtime is
\begin{equation}
T_{\mathrm{total}}
=
N_{\mathrm{state}}T_{\mathrm{prep}}
+ \Theta\!\left(
N_{\mathrm{obs}}^3 + N_{\mathrm{target}}N_{\mathrm{obs}}^2
\right).
\end{equation}

\section{Numerics}\label{app:numerics}
This appendix describes the simulations in Figs.  \ref{fig:QTP}(c) and \ref{fig:numerical_result}. We compare a five-qubit quantum temporal processor under four conditions: noiseless evolution with exact expectation-value readout, noiseless evolution with finite-shot readout, amplitude damping with exact expectation-value readout, and depolarising noise with exact expectation-value readout. The linear regression vector $\w$ and intercept $w_0$ are optimised separately for each condition at the same norm constraint $\|\w\|_2 \le W$.

\subsection{Direct Simulation} 

All numerical results in Figs .~\ref{fig:QTP}(c) and ~\ref{fig:numerical_result} are based on direct density-matrix evolution. At each of the 144 five-qubit Heisenberg Hamiltonian settings, we simulate $N_{\mathrm{data}}=2048$ independent input histories $X_{1:k}^{(n)}$, each of length $k=16$, with all inputs drawn independently from the uniform distribution on $[0,1]$. We compare four conditions: ideal evolution with exact expectation-value readout, ideal evolution with finite-shot readout, amplitude damping with $\gamma=0.10$ and exact expectation-value readout, and depolarising noise with $p=0.10$ and exact expectation-value readout. The amplitude damping and depolarising noises are applied locally on every qubit after every unitary evolution before the next input injection.

For each Hamiltonian setting and each of the three evolution settings (ideal, amplitude damping and depolarising), the five-qubit system (with qubits indexed by 0, 1, 2, 3, 4) is initialised in the maximally mixed state $\mathbb{I}_{32}/32$ and evolved through a fixed washout sequence of 100 i.i.d. uniform inputs. The same washout input sequence is used for all Hamiltonian settings and evolution settings, while the resulting quantum state is computed separately for each setting. In the amplitude-damping and depolarising conditions, the corresponding local noise channel is applied independently to every qubit after each unitary step, including all washout steps. Each of the $N_{\mathrm{data}}$ input histories is then propagated independently from  the identical post-washout state. 

At the final step, we retain the readout subsystem $R$ containing qubits indexed with $0,1,2$ and trace out qubits $3$ and $4$. Let
\begin{align}
\rho_{R|X_{1:k}^{(n)}}
:=
\Tr_{3,4}
\left[\rho_{k}\mid{X_{1:k}^{(n)}}\right],
\end{align}
denote the resulting $8\times8$ reduced density matrix. Its exact feature vector consists of the expectation values of all $4^3-1=63$ nonidentity Pauli strings $\{O_i\}_{i=1}^{63}$ on $R$:
\begin{align}
r^{(i)}_{R|X_{1:k}^{(n)}}
:=
\Tr
\left[O_i\rho_{R|X_{1:k}^{(n)}}\right],
\qquad
\mathbf r_{R|X_{1:k}^{(n)}}
:=
\bigl(r^{(1)}_{R|X_{1:k}^{(n)}},\ldots,r^{(63)}_{R|X_{1:k}^{(n)}}\bigr)^{T}.
\end{align}
We denote the feature vectors and their components with circuit noises including local depolarising and amplitude damping  noises, and finite-shot sampling noise respectively as 
\begin{align}
\hat{\mathbf{r}}_{R|X_{1:k}^{(n)}, \mathrm{dp}}, \quad &\hat{r}^{(i)}_{R|X_{1:k}^{(n)}, \mathrm{dp}}, \\
\hat{\mathbf{r}}_{R|X_{1:k}^{(n)}, \mathrm{ad}}, \quad  &\hat{r}^{(i)}_{R|X_{1:k}^{(n)}, \mathrm{ad}}, \quad \\
\hat{\mathbf{r}}_{R|X_{1:k}^{(n)}, \mathrm{shot}}, \quad &\hat{r}^{(i)}_{R|X_{1:k}^{(n)}, \mathrm{shot}}. 
\end{align}

The finite-shot condition uses the same quantum states as the ideal condition, but estimates each Pauli expectation value $\Tr[O_i \rho_{R|X_{1:k}^{(n)}}]$ from $N_{\mathrm{shot}}=16$ explicitly sampled measurement outcomes $s_{i, l} \in \{+1, -1\}$. Specifically,
\begin{align}
\hat r_{R|X_{1:k}^{(n)}, \mathrm{shot}}^{(i)}
&=
\frac{1}{N_{\mathrm{shot}}}
\sum_{\ell=1}^{N_{\mathrm{shot}}}
s_{i,\ell}^{(n)}, \\
\Pr\left(
s_{i,\ell}^{(n)}=\pm1
\mid
X_{1:k}^{(n)}
\right)
&=
\frac{1\pm r_i^{(n)}}{2},
\end{align}
where the outcomes for each observable are sampled independently conditional on the input history.

At each Hamiltonian setting, all four conditions use exactly the same input histories and corresponding target values. Let the target $\tilde{Y}_n$ be standardised over the finite sample of inputs. The empirical optimal errors are
\begin{align}
\hat{\epsilon}_{\mathrm{ideal}}^{*}(W)
&:=
\min_{\substack{
w_0\in\mathbb{R}, \mathbf w\in\mathbb{R}^{63}\\
\|\mathbf w\|_2\le W
}}
\frac{1}{N_{\mathrm{data}}}
\sum_{n=1}^{N_{\mathrm{data}}}
\left(
\tilde{Y}_n-w_0
-\mathbf w^{T}\mathbf r^{(n)}
\right)^2, \\
\hat{\epsilon}_{\mathrm{prac}}^{*}(W)
&:=
\min_{\substack{
w_0\in\mathbb{R},\mathbf w\in\mathbb{R}^{63}\\
\|\mathbf w\|_2\le W
}}
\frac{1}{N_{\mathrm{data}}}
\sum_{n=1}^{N_{\mathrm{data}}}
\left(
\tilde{Y}_n-w_0
-\mathbf w^{T}\hat{\mathbf r}^{(n)}
\right)^2.
\end{align}
The intercept and regression vector are re-optimised independently for every Hamiltonian setting, readout condition, and norm constraint
\begin{equation}
W\in\{0.50, 0.625, 0.75, 0.875, 1.00, 
1.125, 1.25, 1.375 ,1.50\}.
\end{equation}

Using identical histories and targets provides a paired comparison between the practical (the ones with circuit noises or finite-shot sampling noise) and ideal empirical errors.
The markers in Fig.~\ref{fig:QTP}(c) show the mean of these paired differences over the 144 Hamiltonian settings, and the shaded bands show the mean plus or minus one standard deviation across those settings.

\subsection{Reservoir Dynamics and Input Preparation}

We consider a chain of five qubits, labelled $0,\ldots,4$, with Hamiltonian
\begin{equation}
 H=J\sum_{j=0}^{3}\left(
 \sigma_j^{(x)}\sigma_{j+1}^{(x)}+
 \sigma_j^{(y)}\sigma_{j+1}^{(y)}+
 \sigma_j^{(z)}\sigma_{j+1}^{(z)}\right)
 +B_x\sum_{j=0}^{4}\sigma_j^{(x)}
 +B_z\sum_{j=0}^{4}\sigma_j^{(z)},
 \label{eq:num-hamiltonian}
\end{equation}
where $\sigma_j^\alpha$ are Pauli operators. We set $J=-1$, and the evolution time between inputs to $\Delta t=1$. Both fields independently take the values $B_x,B_z\in\{5n/11:n=0,\ldots,11\}$, giving 144 Hamiltonian settings tested in total. The unitary $U=\exp(-iH\Delta t)$ is evaluated by diagonalising the full $32\times32$ Hamiltonian.

At each time step \(t\), the input \(x_t \in [0,1]\) is encoded by
resetting qubit \(0\) and preparing it in the state
\begin{equation}
    \lvert \psi(x_t) \rangle
    = R_y(\pi x_t)\lvert 0 \rangle
    = \cos\!\left(\frac{\pi x_t}{2}\right)\lvert 0 \rangle
    + \sin\!\left(\frac{\pi x_t}{2}\right)\lvert 1 \rangle .
    \label{eq:input-encoding}
\end{equation}
Let \(\mathcal{N}\) denote the noise channel applied after the unitary
\(U\). The full update is
\begin{equation}
    \rho_t
    = \mathcal{N}\!\left(
        U \left[
            \lvert \psi(x_t) \rangle\langle \psi(x_t) \rvert
            \otimes \operatorname{Tr}_{0}(\rho_{t-1})
        \right] U^\dagger
    \right).
    \label{eq:reservoir-update}
\end{equation}
The reset and input preparation are ideal.

The readout subsystem \(R\) consists of qubits \(0\), \(1\), and \(2\)
and has Hilbert-space dimension \(d_R = 8\). We measure all
\(4^3 - 1 = 63\) nonidentity Pauli strings \(\{O_i\}_{i=1}^{63}\) on
\(R\). They satisfy \(\operatorname{Tr}(O_i O_j) = 8\delta_{ij}\).
For the reduced readout state \(\rho_R\), the corresponding features
are \(r_i = \operatorname{Tr}(O_i \rho_R)\). 

\subsection{Benchmark Target}

The 16 inputs after washout in each history are independent and uniformly distributed on $[0,1]$. With $x_k$ being the final input, the target is
\begin{equation}
 Y=\sqrt{2}\sum_{j=0}^{15}a_j\cos(\pi x_{k-j}),
 \qquad \boldsymbol a= (a_0, ..., a_{15})^T = \frac{\boldsymbol\alpha}{\|\boldsymbol\alpha\|_2},
 \label{eq:num-target}
\end{equation}
where, in increasing order of $j$,
\begin{equation}
\begin{split}
 \boldsymbol\alpha=(&0.442,0.098,0.257,0.591,\allowbreak
 0.405,0.332,0.230,0.147,\\
 &0.115,0.094,0.068,0.055,
 0.037,0.022,0.015,0.002)^{T}.
\end{split}
\end{equation}
The rounded coefficients are normalised before use. Since $\mathbb E[\cos(\pi X)]=0$ and $\mathbb E[\cos^2(\pi X)]=1/2$, independence gives $\mathbb E[Y]=0$ and $\mathbb E[Y^2]=1$ exactly.

\subsection{Bounding Curves}

To test Theorems~\ref{thm:necessary} and~\ref{thm:sufficient} numerically in Fig.~\ref{fig:numerical_result}, we apply them directly to the empirical distribution defined by our dataset $\mathcal{D}$ of $N_{\mathrm{data}} = 2048$ simulated input histories. We give every history equal weight and standardize the target values $\tilde{Y}_n$ over this training data sample so that
\begin{equation}
\frac{1}{N_{\mathrm{data}}}\sum_{n=1}^{N_{\mathrm{data}}}\tilde{Y}_n = 0,
\qquad
\frac{1}{N_{\mathrm{data}}}\sum_{n=1}^{N_{\mathrm{data}}}\tilde{Y}_n^2 = 1.
\end{equation}
All empirical moments below are evaluated over this same dataset.

For each Hamiltonian setting and each exact-readout condition (noiseless evolution, amplitude damping, and depolarizing noise), let $\mathbf{r}_n := \mathbf{r}_{R|X_{1:k}^{(n)}}$ denote the vector of exact Pauli expectation values for history $n$. From these feature vectors, we compute the sample mean $\bar{\mathbf{r}}$, the target--feature covariance $\hat{\mathbf{c}}_Y$, and the feature covariance matrix $\hat{\Sigma}$:
\begin{equation}
\bar{\mathbf{r}} = \frac{1}{N_{\mathrm{data}}}\sum_{n=1}^{N_{\mathrm{data}}} \mathbf{r}_n,
\qquad
\hat{\mathbf{c}}_Y = \frac{1}{N_{\mathrm{data}}}\sum_{n=1}^{N_{\mathrm{data}}} \tilde{Y}_n (\mathbf{r}_n - \bar{\mathbf{r}}),
\qquad
\hat{\Sigma} = \frac{1}{N_{\mathrm{data}}}\sum_{n=1}^{N_{\mathrm{data}}} (\mathbf{r}_n - \bar{\mathbf{r}})(\mathbf{r}_n - \bar{\mathbf{r}})^T.
\end{equation}
With readout dimension $d_R = 8$, the empirical target--state alignment is $\hat{A}_Q(Y:R) = \|\hat{\mathbf{c}}_Y\|_2^2 / 8$. After optimizing the intercept $w_0$, the minimum achievable error for exact readout under the norm bound $\|\mathbf{w}\|_2 \le W$ is
\begin{equation}
\hat{\epsilon}_{\mathrm{exact}}^*(W)
=
\min_{\|\mathbf{w}\|_2 \le W}
\left[1 - 2\mathbf{w}^T \hat{\mathbf{c}}_Y + \mathbf{w}^T \hat{\Sigma}\mathbf{w}\right].
\end{equation}

In the finite-shot condition, the underlying quantum states—and therefore $\hat{A}_Q(Y:R)$—are the same as in the noiseless case, but each of the 63 Pauli expectation values is estimated from $N_{\mathrm{shot}} = 16$ independent measurements. Writing the finite-shot induced feature perturbation vector for history $n$ as $\hat{\mathbf{r}}_n = \mathbf{r}_n + \boldsymbol{\zeta}_{n, \mathrm{shot}}$, the sampling error $\boldsymbol{\zeta}_n$ is conditionally unbiased with covariance
\begin{equation}
\mathbb{E}_{\boldsymbol{\zeta}_{n, \mathrm{shot}}}[\boldsymbol{\zeta}_{n, \mathrm{shot}}] = \mathbf{0},
\qquad
\mathbb{E}_{\boldsymbol{\zeta}_{n, \mathrm{shot}}}[\boldsymbol{\zeta}_{n, \mathrm{shot}}\boldsymbol{\zeta}_{n, \mathrm{shot}}^T] = \frac{\Gamma_n}{16},
\qquad
\Gamma_n = \operatorname{diag}\!\bigl(1 - r_{n,1}^2, \ldots, 1 - r_{n,63}^2\bigr),
\end{equation}
where $\Gamma_n$ is diagonal because observables are measured independently. Averaging $\Gamma_n$ over all histories in $\mathcal{D}$ using the exact simulated expectation values gives the sample-averaged single-shot noise covariance:
\begin{equation}
\hat{\Gamma}_{\mathrm{avg}}
=
\frac{1}{N_{\mathrm{data}}}\sum_{n=1}^{N_{\mathrm{data}}} \Gamma_n.
\end{equation}
If we hold the dataset $\mathcal{D}$ fixed, average the squared error over all measurement outcomes, and then optimize the readout, then we have:
\begin{align}
\hat{\epsilon}_{\mathrm{shot\text{-}avg}}^*(W)
&:=
\min_{\substack{w_0 \in \mathbb{R} \\ \|\mathbf{w}\|_2 \le W}}
\frac{1}{N_{\mathrm{data}}}\sum_{n=1}^{N_{\mathrm{data}}}
\mathbb{E}_{\boldsymbol{\zeta}_{n, \mathrm{shot}}}\!\left[
\left(\tilde{Y}_n - w_0 - \mathbf{w}^T \hat{\mathbf{r}}_n\right)^2
\,\middle|\, \mathcal{D}
\right]
\\
&=
\min_{\|\mathbf{w}\|_2 \le W}
\left[
1 - 2\mathbf{w}^T \hat{\mathbf{c}}_{Y,\mathrm{ideal}}
+ \mathbf{w}^T \left(
\hat{\Sigma}_{\mathrm{ideal}}
+ \frac{\hat{\Gamma}_{\mathrm{avg}}}{16}
\right)\mathbf{w}
\right],
\end{align}
where $\hat{\mathbf{c}}_{Y,\mathrm{ideal}}$ is the target--feature covariance from the noiseless condition.

Because Theorems~\ref{thm:necessary} and~\ref{thm:sufficient} hold for any input--target distribution with a standardized target, they apply directly to the empirical distribution $\mathcal{D}$. They bound $\hat{\epsilon}_{\mathrm{exact}}^*(W)$ in the three exact-readout conditions and $\hat{\epsilon}_{\mathrm{shot\text{-}avg}}^*(W)$ in the finite-shot condition. Writing $\hat{\epsilon}^*(W)$ for either optimal error, Eqs.~\eqref{eq:necessary-risk} and~\eqref{eq:sufficient-risk} give
\begin{equation}
\left[\max\!\left\{0, 1 - W\sqrt{8\hat{A}_Q(Y:R)}\right\}\right]^2
\le \hat{\epsilon}^*(W)
\le
1 - 2\xi\sqrt{8\hat{A}_Q(Y:R)} + \Lambda\xi^2,
\qquad
\xi = \min\!\left\{
W, \frac{\sqrt{8\hat{A}_Q(Y:R)}}{\Lambda}
\right\}.
\end{equation}
In Fig.~\ref{fig:numerical_result}, these lower and upper bounds appear as the solid and dashed curves, respectively, for $W = 1$. To display a single upper bound across all settings, we set $\Lambda \simeq 0.65752$, just above the largest covariance eigenvalue across all 144 Hamiltonian settings and all four conditions (using $\hat{\Sigma}$ for exact readout and $\hat{\Sigma}_{\mathrm{ideal}} + \hat{\Gamma}_{\mathrm{avg}}/16$ for shot-averaged readout).

Finally, note a practical distinction for the finite-shot markers plotted in Fig.~\ref{fig:numerical_result}. Rather than averaging over all possible measurement outcomes, each marker is obtained from a single simulated draw $\mathcal{S}$ of 16 shots per observable and history, with the readout fitted directly to those noisy features $\hat{\mathbf{r}}_n(\mathcal{S})$:
\begin{equation}
\hat{\epsilon}_{\mathrm{sample}}^*(W)
=
\min_{\substack{w_0 \in \mathbb{R} \\ \|\mathbf{w}\|_2 \le W}}
\frac{1}{N_{\mathrm{data}}}\sum_{n=1}^{N_{\mathrm{data}}}
\left(\tilde{Y}_n - w_0 - \mathbf{w}^T \hat{\mathbf{r}}_n(\mathcal{S})\right)^2.
\end{equation}

Remark that finite-shot fluctuations can, in principle, place an individual marker below the lower bound or above the upper bound for the shot-averaged optimal error, even though all finite-shot markers in Fig.~\ref{fig:numerical_result} lie cleanly between the two bounds.

\end{document}